\documentclass[utf8]{FrontiersinHarvard}
\usepackage{url,hyperref,lineno,microtype,subcaption}
\usepackage[singlespacing]{setspace}
\usepackage{amsmath}
\usepackage{xspace}
\usepackage{booktabs}

\usepackage{aas_macros}
\DeclareUnicodeCharacter{03A3}{\ensuremath{\Sigma}}  % BANYAN Sigma
\DeclareUnicodeCharacter{2217}{\ensuremath{*}}       % Garraffo et al. (2018) title
\usepackage{CJKutf8}
\DeclareUnicodeCharacter{738B}{\begin{CJK}{UTF8}{gbsn}\Unicode{"73}{"8B}\end{CJK}}  % wang
\DeclareUnicodeCharacter{52A0}{\begin{CJK}{UTF8}{gbsn}\Unicode{"52}{"A0}\end{CJK}}  % jia
\DeclareUnicodeCharacter{5195}{\begin{CJK}{UTF8}{gbsn}\Unicode{"51}{"95}\end{CJK}}  % mian
\DeclareUnicodeCharacter{6C88}{\begin{CJK}{UTF8}{gbsn}\Unicode{"6C}{"88}\end{CJK}}  % shen
\DeclareUnicodeCharacter{4F73}{\begin{CJK}{UTF8}{gbsn}\Unicode{"4F}{"73}\end{CJK}}  % jia
\DeclareUnicodeCharacter{58EB}{\begin{CJK}{UTF8}{gbsn}\Unicode{"58}{"EB}\end{CJK}}  % shi
\providecommand{\arcsec}{\mbox{$^{\prime\prime}$}}

\newcommand{\ef}{\texttt{EmberFlow}\xspace}
\newcommand{\prot}{$P_{\rm rot}$}
\newcommand{\cf}{\texttt{ChronoFlow}\xspace}

\makeatletter
\AtBeginDocument{%
  \def\NAT@sort{1}%
  \let\chronocites@sort\NAT@sort@cites@
  \def\NAT@sort@cites@#1{%
    \let\chronocites@parse\NAT@parse
    \def\NAT@parse##1{%
      \chronocites@parse{##1}%
      \ifNAT@numbers\else
        \ifx\NAT@year\@empty\def\NAT@year{9999}\fi
        \edef\NAT@num{\number\numexpr
          \NAT@year*100000+\NAT@num\relax}%
      \fi
    }%
    \chronocites@sort{#1}%
    \let\NAT@parse\chronocites@parse
  }%
}
\makeatother

\defcitealias{VanLane2025ChronoFlow}{V25}

\def\keyFont{\fontsize{8}{11}\helveticabold }
\def\firstAuthorLast{Xia {et~al.}} %use et al only if is more than 1 author
\def\Authors{Alan Xia\,$^{1,*}$, Phil R. Van-Lane\,$^{2,3,4}$, Christopher A. Theissen\,$^{4}$, Ryan Cloutier\,$^{5}$, Jonathan Gagné\,$^{6,7}$, and Joshua S. Speagle (沈佳士)\,$^{2,3,8,9,10}$}
\def\Address{$^{1}$Hal{\i}c{\i}o\u{g}lu Data Science Institute, University of California San Diego, San Diego, CA, USA \\
$^{2}$David A. Dunlap Department of Astronomy \& Astrophysics, University of Toronto, Toronto, ON, Canada \\
$^{3}$Dunlap Institute of Astronomy \& Astrophysics, University of Toronto, Toronto, ON, Canada \\
$^{4}$Department of Astronomy \& Astrophysics, University of California San Diego, San Diego, CA, USA \\
$^{5}$Department of Physics \& Astronomy, McMaster University, Hamilton, ON, Canada \\
$^{6}$Plan\'etarium de Montr\'eal, Espace pour la Vie, Montr\'eal, QC, Canada \\
$^{7}$Trottier Institute for Research on Exoplanets, D\'epartement de Physique, Universit\'e de Montr\'eal, Montr\'eal, QC, Canada \\
$^{8}$Department of Statistical Sciences, University of Toronto, Toronto, ON, Canada \\
$^{9}$Department of Computer Science, University of Toronto, Toronto, ON, Canada \\
$^{10}$Data Sciences Institute, University of Toronto, Toronto, ON, Canada}
\def\corrAuthor{Alan Xia}
\def\corrEmail{alxia@ucsd.edu}

\begin{document}
\onecolumn
\firstpage{1}

% TODO: running title is a placeholder; Frontiers uses it in the page header.
\title[EmberFlow: M Dwarf Gyrochronology]{\texttt{EmberFlow}: Extending ChronoFlow for M Dwarf Gyrochronology}

\author[\firstAuthorLast ]{\Authors} %This field will be automatically populated
\address{} %This field will be automatically populated
\correspondance{} %This field will be automatically populated

\extraAuth{}% If there are more than 1 corresponding author, comment this line and uncomment the next one.
%\extraAuth{corresponding Author2 \\ Laboratory X2, Institute X2, Department X2, Organization X2, Street X2, City X2 , State XX2 (only USA, Canada and Australia), Zip Code2, X2 Country X2, email2@uni2.edu}

\maketitle

\begin{abstract}

\section{}
% Frontiers: "References should not be cited in the abstract." The citation
% \citep[][]{VanLane2025ChronoFlow} after "\cf" has been removed here (it remains in OLD_DONOTEDIT.tex).
Stars with convective envelopes lose angular momentum over time, which allows their rotation periods ($P_{\rm rot}$) to be used as an age estimator via gyrochronology. For FGK stars $\gtrsim100$ Myr, this method is relatively precise. However, for M dwarfs there is excessive scatter and distinct bimodal behavior, which makes reliable gyrochronological ages challenging. In this work, we adopt the framework used by the data-driven gyrochronology model \cf, and optimize it to empirically constrain gyrochronology for M dwarfs in a model we call \ef. We assemble 5,083 M dwarfs for training ($\approx$2.4x the size of the \cf catalog), and include wide binaries that extend calibration to older ages. We also use stellar mass directly instead of Gaia $(BP-RP)_0$ color as a proxy. \ef models the observed bimodality in the M dwarf $P_{\rm rot}$ distribution, which we use to characterize the fraction of fast and slow rotators over stellar age and mass. Our model replicates the finding that partially convective stars $\gtrsim$ 0.35 $M_\odot$ become predominantly slow-rotating ($P_{\rm rot} \gtrsim$ 10 days)  by $\sim1$ Gyr, while fully convective stars retain a large population of fast rotators for several Gyr. For stars near the fully convective boundary ($\sim 0.35\,M_\odot$), $\sim700$ Myr marks the age at which the rotation period mode transitions from the fast to slowly rotating branch. \ef also predicts a field $P_{\rm rot}$ distribution that matches an independent sample of \textit{Kepler} field M dwarfs well. \ef outperforms \cf in age recovery of M dwarfs by $\approx0.05$ dex in accuracy and $\approx0.4$ dex in precision. While age estimates are still imprecise for many individual M dwarfs, the \ef age posteriors as a function of mass and \prot{} are well calibrated at a population level. \ef is the first gyrochronology model that produces age posteriors calibrated specifically for M dwarf populations, and its probabilistic rotational evolution models can be used to directly evaluate theoretical models of stellar spindown. We provide \ef as an installable package, along with the source code and catalog of calibration stars, and as a web tool.

\tiny
 \keyFont{ \section{Keywords:} Stellar astronomy, Solar physics, M dwarf stars, Stellar ages, Stellar rotation, Neural networks, Bayesian statistics} %All article types: you may provide up to 8 keywords; at least 5 are mandatory.

% Frontiers: "Please indicate the number of words and the number of figures and tables
% included in your manuscript on the first page."
% Counted 2026-11-27 per the Frontiers definition: main-text words (texcount, without headings, captions, tables) plus in-text citations as rendered (author label + year); abstract and end statements excluded. Recount after editing.
 \keyFont{ \section{Manuscript length:} 11,662 words; 17 figures; 4 tables.}
\end{abstract}

\section{Introduction} 
\label{introduction}

M dwarfs are the most abundant type of star in the solar neighborhood, comprising nearly 75\% of nearby stars within 10 pc of the Sun, and they host most of the Galaxy's planets, including potentially habitable exoplanets
\citep[e.g.,][]{HenryJao2024, Gillis_2026, Dressing_2015, Bochanski_2010}. 
M dwarfs have long main sequence lifetimes, with stars at the lowest masses expected to continue fusing hydrogen in their cores for trillions of years \citep[][]{Laughlin_endofMS_1997ApJ...482..420L}.
Because M dwarfs are abundant planet hosts, constraining their ages is important for understanding planetary evolution \citep[e.g.,][]{Dressing_2015}.
Characterizing the evolution of exoplanets requires constraining their ages, which is typically done by constraining those of the host star \citep[e.g.,][]{Walkowicz...Kepler_hosts...2013MNRAS.436.1883W}.

Unfortunately, M dwarf ages are notoriously difficult to measure, as their luminosity and temperature barely change over billions of years 
\citep[e.g.,][]{Laughlin_endofMS_1997ApJ...482..420L}.
This is especially problematic for isochrone fitting, which relies on a star's position on the color-magnitude diagram to infer age. Other common age-dating methods are also challenging to apply to M dwarfs: asteroseismology struggles due to weak oscillation signals,
and lithium depletion becomes unreliable beyond $\sim$1 Gyr \citep[e.g.,][]{Jeffries...LiDepAges...2023MNRAS.523..802J, Soderblom_2010}.

Where these methods fall short, gyrochronology, which uses a star's rotation period ($P_{\rm rot}$) to infer its age, remains a potential avenue \citep[e.g.,][]{Barnes2007, Barnes...2003ApJ...586..464B, Skumanich1972}. Like other cool stars, M dwarfs possess deep convective envelopes and 
lose angular momentum through magnetized winds, which causes their rotation to slow down as they age \citep[e.g.,][]{Irwin_2011}. Beyond age estimation, rotation is also important because it influences stellar magnetic activity \citep[e.g.,][]{Wright_2018}.
This, in turn, drives the radiation environment that can influence the atmospheres of any orbiting planets \citep[e.g.,][]{Medina...2022ApJ...935..104M}.

The study of rotation in M dwarfs has advanced rapidly in recent years. This has largely been driven by a surge in time-domain photometric surveys.
Space-based missions such as \textit{Kepler}, \textit{K2}, and the Transiting Exoplanet Survey Satellite (\textit{TESS}) \citep{TESS...2015JATIS...1a4003R, K2...Howell...2014PASP..126..398H, Kepler...2010Sci...327..977B}, and ground-based surveys
such as MEarth \citep{Nutzman_2008}, have been measuring rotation periods for large samples of M dwarfs across a wide range of ages \citep[e.g.,][]{Popinchalk_2021,  Newton...nearbyMdwarfs...2016ApJ...821...93N, McQuillan_2013}.

These $P_{\rm rot}$ measurements have motivated a variety of modeling approaches. Theoretical models attempt to describe how a star loses angular momentum
through magnetized winds, based on its mass and internal structure \citep[e.g.,][]{Spada_2020,Garraffo_2018}.
However, accurately constraining the magnetic field geometry and wind behavior that drive angular momentum loss remains a difficult problem. 
More recently, data-driven models have become increasingly capable and sophisticated, and are frequently used to empirically model the rotation-age relationship \citep[e.g.,][]{Angus_2019,Kounkel_gyro_2022AJ....164..137K}. These models make limited or no assumptions about the underlying physics, which enables them to account for complicating effects that are not yet fully understood. 
Many of these models are also probabilistic, allowing them to describe the scatter in rotation periods and calculate
a complete age posterior probability distribution instead of a single point estimate
 \citep[e.g.,][]{Bouma...gyrointerp...2023ApJ...947L...3B,Lu_2024,VanLane2025ChronoFlow}.

Even with these approaches, rotational evolution in M dwarfs remains especially difficult to model, as they exhibit larger spreads in rotation period at a fixed mass and age compared to FGK stars \citep[e.g.,][]{Popinchalk_2021,Newton...nearbyMdwarfs...2016ApJ...821...93N}. This is particularly true for fully convective M dwarfs \citep[$M_\star \lesssim 0.35\,M_{\odot}$;][]{Pass...2024ApJ...966..231P,Pass_2022}. Furthermore, their spindown behavior appears to abruptly change across and around the boundary between fully and partially convective stars. \citet{Lu...abruptchangespindown...2024NatAs...8..223L} found using kinematic ages that overall, fully convective field stars lose angular momentum faster than partially convective field stars. \citet{Chiti2024} found that stars close to the fully convective boundary can also have rotation periods up to three times longer than slightly cooler stars.

M dwarfs of similar ages and masses also broadly separate into fast and slow rotating populations. This bimodal behavior
has been linked to differences in the geometry of their magnetic fields \citep[][]{Garraffo_2018}, as well as to core--envelope decoupling 
in partially convective stars \citep[][]{Spada_2020,Curtis_2020}. 
Recent studies
involving wide binaries have found that this separation is most prominent in fully convective M dwarfs, where spindown timing is strongly tied to 
stellar mass \citep[][]{Pass_2022,Pass...2024ApJ...966..231P}.

In addition to the aforementioned studies, there are several others which investigate empirical rotation-age relationships for M dwarfs. \citet{Dungee_M67_2022ApJ...938..118D} produced a $\approx4$ Gyr gyrochrone using M dwarfs in the M67 cluster. \citet{Gaidos_TIMETABLE_2023MNRAS.520.5283G} developed an empirical, $T_{\rm eff}$-dependent gyrochronology relation for late K to mid M dwarfs, which interpolates between polynomial fits to open cluster sequences. \citet{engle2023livingreddwarfrotationage} parametric relations in spectral-type bins from M0 to M6.5 calibrated on cluster members, white-dwarf companions, and field stars aged from their Galactic kinematics. Finally, the \texttt{GPgyro} model developed by \citet{Lu_2024} describes M dwarf spindown probabilistically, but only at ages $\gtrsim700$ Myr.

Here, we present \ef, an analog of the \cf framework \citep[][hereafter \citetalias{VanLane2025ChronoFlow}]{VanLane2025ChronoFlow} to constrain rotational evolution for M dwarfs, which is unique as a fully continuous, probabilistic, gyrochronology model for M dwarfs that covers both old and young ages and the bimodality in rotation that they exhibit. \ef is calibrated using 5,083 M dwarfs having measured $P_{\rm rot}$ and ages, assembled from literature catalogs, as calibrators. These calibrators include wide binaries old than any open cluster M dwarfs with measured rotation periods.

A key difference from \cf is that \ef is conditioned on stellar mass instead of Gaia $(BP-RP)_0$ color. For M dwarfs, mass has two main advantages. First, M dwarfs emit very little light in the Gaia $BP$ band so 
$(BP-RP)_0$ can be noisy for these stars, and M dwarfs with similar colors can have different masses \citep[e.g.,][]{HenryJao2024}. Second, the boundary between fully and partially convective stars is more precisely defined in mass than in color \citep[][]{Jao...2018ApJ...861L..11J}. However, this choice also has drawbacks. Our masses are inferred from absolute $K_{s}$ magnitudes using the empirical relation of \citet{Mann_2019}, so they inherit the systematics of that calibration. Using \ef on a new star also requires a parallax, 2MASS $K_s$ photometry, and an extinction estimate from a dust map. A version of \ef conditioned on color would be a natural companion model for stars without these measurements, which we leave to future work.

This work has four main goals. First, to quantify how well we can constrain M dwarf ages using rotation and mass, and identify where these estimates are most reliable.
Second, to forward model the bimodal $P_{\rm rot}$ distribution continuously across age and mass. Third, to quantify and measure the expected fraction of fast versus slow rotators at a given mass and age. Finally, to examine how the rotational behavior changes near the fully/partially convective boundary.

We outline our data catalog in Section~\ref{sec:data}. Section~\ref{sec:model} describes our model architecture and its differences from \cf. We describe the features of our trained model in Section~\ref{sec:rotational_evolution_results}, and investigate rotational evolution for stars at the fully convective boundary in Section~\ref{sec:fully_convective_boundary}. We characterize the observed bimodality in spindown in Section~\ref{sec:spindown_bimodality}. We present \ef's age inference capabilities in Section~\ref{sec:age_inference}, test how \ef generalizes to field ages by comparing it to an independent sample of \textit{Kepler} field M dwarfs in Section~\ref{sec:kepler_field}, examine the effects of binarity in Section~\ref{sec:binarity}, and conclude in Section~\ref{sec:conclusion}.

\section{Data}
\label{sec:data}

We first selected M dwarfs from the \cf rotator catalog with masses between 0.08 and 0.7 $M_{\odot}$, estimated using the mass--$M_{K_s}$ relation from \citet{Mann_2019}.
We refer readers to \cf for more details such as sources of rotation periods, quality cuts, and adopted group ages for that sample. We also use several other sources as summarized in Table~\ref{tab:data_sources}, to maximize the number of M dwarfs in our dataset with measured $P_\mathrm{rot}$ and independently calibrated ages, with as wide a range of masses and ages as possible. 
The \cf catalog contains low-mass rotators in open clusters and associations, which are assigned their group's age. The Montreal Open Clusters and Associations database (MOCAdb) likewise contains M dwarfs that are members of open clusters, associations, and young moving groups, so this membership provides age calibration.
\citet{Feinstein...2024AJ....168...60F} contains young M dwarfs in moving groups, clusters, and associations, and
\citet{Mamonova...2025AA...700A..53M} similarly contains young M dwarfs in moving groups and clusters with group ages.
\citet{2023ApJ...954L..50E} contains older M dwarfs whose ages come from wide companions, their kinematics, or the systems they belong to.
\citet{Pass_2022} contains M dwarfs in wide binaries with FGK or white-dwarf companions, which set the age of the system.
\citet{2007AcA....57..149K} contains thick disk field M dwarfs, which have an approximate age of 10\,Gyr.
\citet{Chiti2024} contains M dwarfs in wide binaries with white dwarfs, which are used for age calibration.

Whenever available, we kept the reported asymmetric age uncertainties from each source. When only a single symmetric age uncertainty was reported, we
assigned it as both the lower and upper age uncertainty for that star. For stars from the \cf catalog with missing
age uncertainties, we assigned age uncertainties in the following order:

\begin{enumerate}
    \item Where available, we assigned group-level uncertainties from MOCAdb \citep{MOCAdb...2026arXiv260215695G}. When multiple MOCAdb associations were available, we adopted the association with the highest BANYAN $\Sigma$ membership probability. This probability measures how consistent a star's position and kinematics are with a given association compared to other associations and the Galactic field \citep{Gagn__2018}.
    \item When MOCAdb did not provide age uncertainties, we used the standard deviation of $\log_{10}\tau$ across the four primary literature age catalogs used in \citetalias{VanLane2025ChronoFlow} for that star's group. We then converted this spread in log age into separate lower and upper uncertainties in linear age.
\end{enumerate}

For the small number of stars without reported age uncertainties, their treatment when training \texttt{EmberFlow} is described in Section~\ref{subsubsec:age_uncertainties}. 
We excluded systems from \citet{Pass_2022} that were likely triples or higher-order multiples. We also provide complete details of additional cuts and duplication handling in Supplementary Section~S1.

\subsection{Crossmatching and De-reddening}
\label{subsec:data_crossmatch_dered}

To combine the literature catalogs, we identified each star by its Gaia Data Release 3 (DR3) source ID \citep[][]{GaiaDR3}.
When a source catalog provided Gaia DR3 identifiers for its stars, we used them directly.
Otherwise, we resolved the catalog identifiers through SIMBAD \citep{Wenger_2000} and retrieved the corresponding Gaia DR3 source IDs. 
For stars that could not be resolved through SIMBAD, we resorted to a $3\arcsec$ cone search around the available catalog coordinates.

For each matched source, we retrieved its right ascension, declination, proper motion, parallax and its uncertainty,
Gaia photometry, and renormalized unit weight error (RUWE).
We adopted the distances of \citet{Bailer_Jones_2021}, who infer distance from Gaia parallax using a direction-dependent prior constructed from a three-dimensional model of the Galaxy. We used these distances for every star in our catalog where possible, and fell back to a parallax-derived distance estimate for stars that are not in the \citet{Bailer_Jones_2021} catalog.

We then crossmatched these Gaia DR3 sources to the Two Micron All Sky Survey (2MASS) source catalog \citep{Skrutskie2006} using \texttt{gaiadr3.tmass\_psc\_xsc\_best\_neighbour}.
For sources without a best-neighbor match, we retrieved 2MASS IDs from SIMBAD or by using a cone search.
From 2MASS, we retrieved $K_s$ magnitudes and uncertainties for each star when available.

For de-reddening, we followed the general procedure outlined in \citetalias{VanLane2025ChronoFlow}. In brief, we used each star's Gaia position and distance
to query the 3D dust maps and estimate both the dust extinction and its uncertainty. 
We used the \citet{Edenhofer...2024AA...685A..82E} map when available and \citet{Bayestar19...dustmap...2019ApJ...887...93G} (Bayestar19) as a fallback. 
We converted the arbitrary reddening units to $E(B-V)$ using Equation~\ref{eq:ebv_edenhofer} for the Edenhofer map and Equation~\ref{eq:ebv_bayestar19} for Bayestar19, where $E_{\rm XP}$ and $E_{\rm B19}$ represent the extinction from each of those maps in their native units, respectively:

\begin{align}
E(B-V) &= 0.829 E_{\rm XP},\label{eq:ebv_edenhofer}\\
E(B-V) &= 0.88 E_{\rm B19}.\label{eq:ebv_bayestar19}
\end{align}

We then converted reddening to extinction values using $A_V = 3.1E(B-V)$ and $A_{K_s}=0.078A_V$ \citep{Wang_2019}. The corrected magnitude is then defined as:

\begin{equation}
K_{s,0}=K_s-A_{K_s}.
\end{equation}

We added the $A_{K_s}$ uncertainty with the reported 2MASS $K_s$ uncertainty in quadrature to get the $K_{s,0}$ uncertainty, which we use
for the mass conversion process described below.

\begin{figure*}
    \centering
    \includegraphics[width=0.75\textwidth]{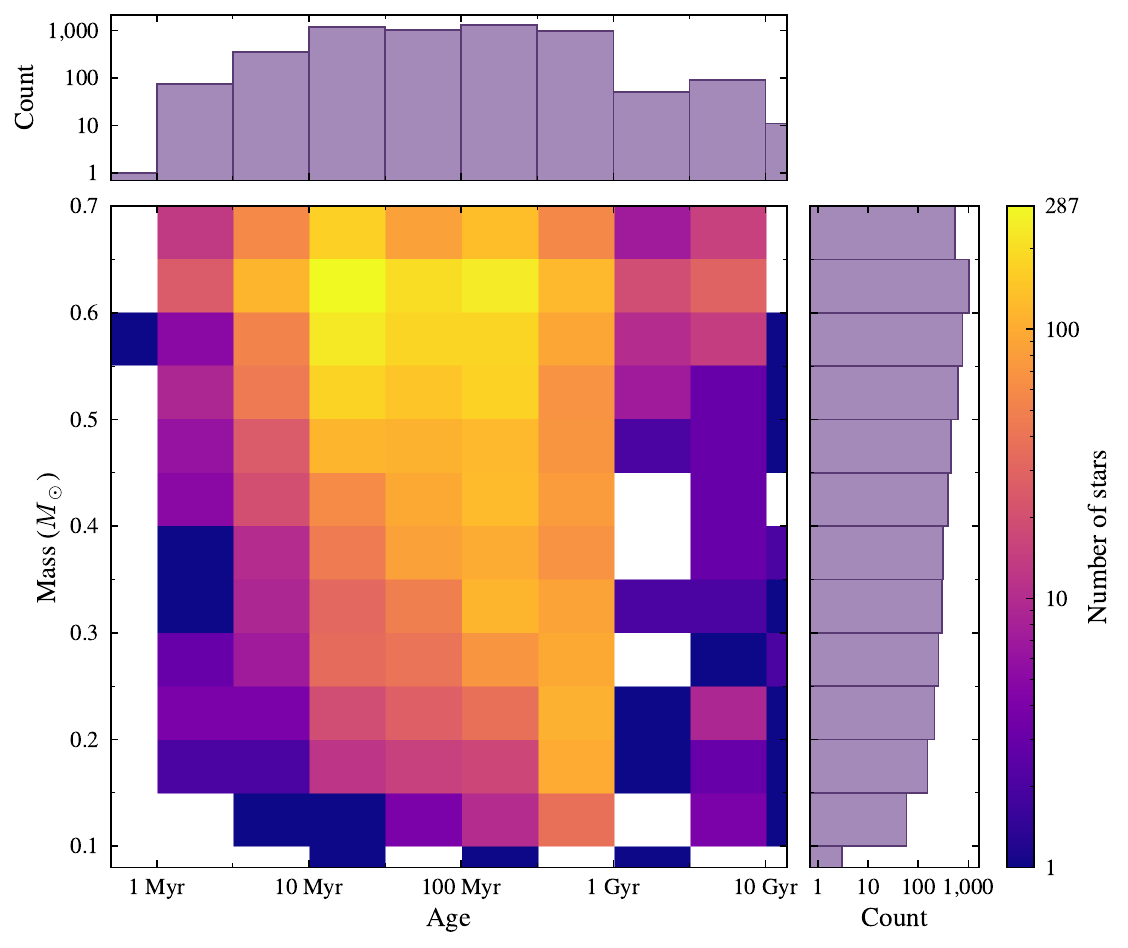}
    \caption{Joint distribution of age and mass in the final training catalog. Cells are colored by the number of stars they contain. White cells contain no catalog stars. The top and right histograms show the marginalized age and mass distributions. The majority of stars fall between 10 Myr and 1 Gyr, with fewer stars at the youngest and oldest ages. }
    \label{fig:data_coverage}
\end{figure*}

\subsection{Stellar Mass Conversion}
\label{subsec:data_mass_conversion}

Since the literature sources do not provide stellar masses on a common scale, we converted the de-reddened 2MASS photometry into 
masses in solar units.
We first computed the absolute $K_s$ magnitude ($M_{K_s}$) using the de-reddened magnitude and the distance $d_{\rm pc}$,

\begin{equation}
M_{K_s}=K_{s,0}+5-5\log_{10}(d_{\rm pc}).
\end{equation}

As noted in \citet{Mann_2019}, the mass--$M_{K_s}$ relation demonstrates worse fit near the edges of the calibration sample.
We used their suggested safe range of $4.5 < M_{K_s} < 10.5$, which corresponds roughly to $0.08\ M_\odot < M_\star < 0.70\ M_\odot$, and excluded stars from our catalog that did not meet this cut.
We then used the empirical mass--$M_{K_s}$ relation derived in \citet{Mann_2019}. This relation calibrates stellar mass as a function
of absolute $K_s$ magnitude, $M_{K_s}$, for low-mass stars over the range of $0.075\ M_\odot < M_\star < 0.70\,M_\odot$, or $4.0 < M_{K_s} < 11.0$.

We obtained distances $d_{\rm pc}$ for every star in our catalog from \citet{Bailer_Jones_2021}. Photogeometric distances were used where available, and geometric distances otherwise. For each star, we sampled $K_{s,0}$ using its measurement uncertainty, and converted each draw
into $M_{K_s}$ while also propagating the distance uncertainties from \citet{Bailer_Jones_2021}. 
We applied the mass--$M_{K_s}$ relation by making 400,000 repeated draws per star
from the Markov chain Monte Carlo (MCMC) posterior coefficients provided by \citet{Mann_2019}. 
Because each draw produces one plausible stellar mass,
we adopted the median of this distribution as $M_\star$
and used the 16th and 84th percentiles to define the lower and upper mass uncertainties.

\subsection{Final Sample Selection}
\label{subsec:data_final}

\begin{figure}
    \centering
    \includegraphics[width=0.8\textwidth]{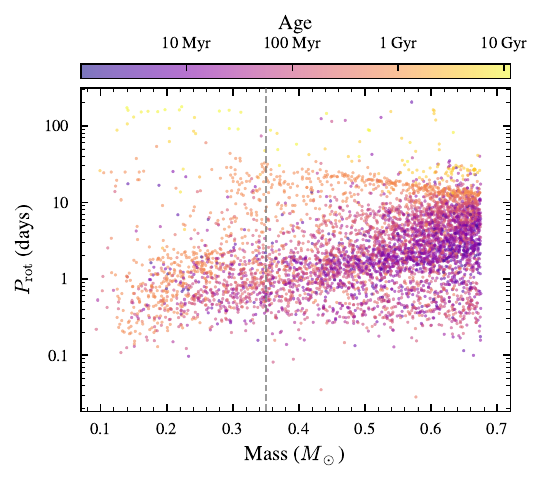}
    \caption{Distribution of catalog stars over stellar mass and rotation period, color-coded by literature age. The vertical dashed line represents the fully convective boundary ($\sim$ 0.35 $M_\odot$). The higher mass stars tend to have longer rotation periods at younger ages, while lower mass stars stay
    rapidly rotating for longer.}
    \label{fig:data_coverage_scatter}
\end{figure} 

Across all literature sources, we kept stars that had a measured rotation period, an age estimate, a matched Gaia DR3 source ID,
retrievable 2MASS $K_s$ photometry, and a valid parallax. We also excluded stars that fell outside the safe range of the mass--$M_{K_s}$ 
relation based on their $M_{K_s}$ values. Because this range corresponds to roughly $0.08\,M_\odot < M_\star < 0.70\,M_\odot$, this cut 
filters the final catalog to the plausible range of masses for M dwarfs. 

For stars that appeared multiple times across the literature sources, we used their Gaia DR3 source IDs to deduplicate them based on the one with the highest BANYAN 
$\Sigma$ membership probability.
After all of these cuts, the final catalog contains 5,083 unique M dwarfs.
Figure~\ref{fig:data_coverage} shows the age and mass distributions of the final catalog.

Figure~\ref{fig:data_coverage_scatter} shows the catalog in mass--rotation space, where each star is colored by its adopted literature age. At the youngest ages, $P_{\rm rot}$ values are short for all masses. By a few hundred Myr, we see a mass dependence begin to emerge. Between 500 and 900 Myr, 85.2\% of stars below 0.2 $M_\odot$ still rotate faster than 2 days, compared to only 2.2\% above 0.6 $M_\odot$. 
This mass-dependent spindown behavior, as well as the spread in $P_{\rm rot}$ at a fixed mass and age, is what we aim to model continuously with \ef.

% It would be good to include here that this non-uniform distribution does not affect the model 
% since we condition on both variables. 
% You don't have to fully explain it here but good to note so readers can get that right away.
We note that the sample is not uniformly distributed across age or mass. Most stars fall between 10 Myr and 1 Gyr, with sparsity
at younger and older ages, as well as lower masses. 
In particular, the lack of old M dwarfs with calibrated ages is a known issue in the field \citep[e.g.,][]{Pass_2022, Kiman...2021AJ....161..277K}. We use wide binaries to add information at older ages where possible.
At ages below 10 Myr, rotation is not expected to be informative because M dwarfs
may not have spun down yet \citep[e.g.,][]{Bouvier_2014}. In fact, low-mass M dwarfs
can remain on the pre-main sequence for hundreds of Myr, and can even still be spinning up as they contract at those ages \citep[e.g.,][]{Jeffries_2014, Baraffe_2015}.

Because our model conditions on both age and mass, this distribution is less likely to introduce bias in regions of parameter space that are densely populated by the training data. However, it does mean the model
is less constrained by observations at the youngest and oldest ages, as well as at the lowest masses.

\section{Model}
\label{sec:model}

We develop \ef following the general architecture of \cf as described in \citetalias{VanLane2025ChronoFlow}, with changes to the inputs and training procedure. Our model differs from \cf in three main ways:

\begin{enumerate}
    \item We use stellar mass as an observable instead of $(BP-RP)_0$ color.
    \item We have more than double the number of M dwarfs used for calibration, importantly including wide binaries that constrain the old, low-mass population.
    \item We build training age uncertainty directly into the framework instead of characterizing it as a systematic. This improves the calibration of age predictions for individual stars.
\end{enumerate}
We briefly summarize the \cf framework from \citetalias{VanLane2025ChronoFlow} before describing how \ef differs in further detail in Section~\ref{subsec:model_emberflow_implementation}.

\subsection{ChronoFlow Framework}
\label{subsec:chronoflow_framework}

Classical gyrochronology relations typically return a single point age estimate from rotation periods and other stellar parameters
\citep[e.g.,][]{Skumanich1972, Barnes2007}.
However, stars of the same age can exhibit a wide spread in rotation periods, which motivates the use of more flexible probabilistic models 
that consider scatter (e.g., \citealp{Lu_2024, Bouma...gyrointerp...2023ApJ...947L...3B}; \citetalias{VanLane2025ChronoFlow}).
\cf models gyrochronology continuously and  probabilistically using a \textit{Conditional Normalizing Flow} (CNF) architecture, which allows complete flexibility in the distributions that it can capture. It models the $P_\mathrm{rot}$ probability distribution for any star conditioned on $(BP-RP)_0$ and $\sigma_{(BP-RP)_0}$ (which we notate as $C_0$ and $\sigma_{C_0}$), and age $\tau$. This mitigates against selection effects in color and age, which is important when we are using open clusters for calibration since they have non-continuous age distributions and selection effects in color depending on distance. Formalizing this, \cf specifically is trained to model

\begin{equation}
\label{eq:likelihood_x}
p(\log P_{\rm rot} \mid \log \tau, \mathbf{x})
\end{equation}
where $\mathbf{x}$ is the stellar parameter being conditioned on and its corresponding uncertainty. In the \cf model,
\begin{equation}
\mathbf{x}_{\rm CF}=[C_0,\sigma_{C_0}]
\end{equation}
such that \cf is trained to learn
\begin{equation}
p(\log P_{\rm rot} \mid \log \tau, C_0, \sigma_{C_0})
\end{equation}

\subsection{EmberFlow Implementation}
\label{subsec:model_emberflow_implementation}

There are two key differences in the implementation of \ef as compared to \cf: (i) we use stellar mass instead of color, and (ii) we incorporate age uncertainties directly during training. There are several other minor modifications we made to the training procedure, as described below.

\subsubsection{Stellar Mass as Input}
\label{subsubsec:model_stellar_mass}

Stellar spindown behavior depends on the internal structure and convective state of stars, both of which depend on stellar mass \citep[e.g.,][]{Mann_2019,Gossage2025}. While \cf was developed using Gaia DR3 $(BP-RP)_0$ colors to avoid model dependency, these are not very descriptive for M dwarfs because they emit very little light in the $BP$ filter. Gaia $(G-RP)_0$ colors are more useful, but still exhibit scatter when compared to stellar mass. 
Color is often used as a proxy for stellar mass in 
gyrochronology relations \citep[e.g.,][]{Barnes2007,Angus_2015}, but M dwarfs can have similar $(BP-RP)_0$ colors at
different masses \citep[e.g.,][]{HenryJao2024}.  
Spindown behavior also changes abruptly between fully and partially convective M dwarfs \citep[e.g.,][]{Pass_2022,Lu...abruptchangespindown...2024NatAs...8..223L}, which is a boundary more precisely defined in mass than in color \citep[][]{Jao...2018ApJ...861L..11J}.
While converting photometry to mass introduces potential systematics and calibration uncertainties, we use mass in this work and in Section~\ref{subsec:age_recovery_cf_comp} we show that the combination of changes in \ef improves age recovery for M dwarfs compared to \cf.

For these reasons, we use
\begin{equation}
    \mathbf{x}_{\rm EF} = [M_\star,\sigma_M]
\end{equation}
in \ef. Therefore, \ef is trained to learn:

\begin{equation}
\label{eq:likelihood_emberflow}
p(\log P_{\rm rot} \mid \log \tau, M_\star, \sigma_M)
\end{equation}
where $M_\star$ is the stellar mass in units of $M_\odot$, and $\sigma_{M}$ is the mass uncertainty, where an average of the upper and lower bounds is used for asymmetric uncertainties.

We experimented with other model variants that used convective turnover time and Rossby number as observables; however, we found that using mass was the most reliable. Details of these tests are provided in Section~\ref{subsec:model_variants}. \ef does not directly condition on age uncertainty; however, we consider this during training as described next.

\subsubsection{Age Uncertainties}
\label{subsubsec:age_uncertainties}

Calibration age uncertainty is important to consider because treating each star's age as a single point estimate ignores the large uncertainties that can affect empirical M dwarf age estimates, which can overstate the precision of these adopted ages and cause the model to overfit to noisy labels \citep[e.g.,][]{Kiman...2021AJ....161..277K,2023ApJ...954L..50E}.
In \cf, age uncertainty is not used during training. Each star's age is treated as a single point estimate, and the model is conditioned on that age.
Age uncertainty was tested separately as a systematic, by varying cluster ages within uncertainties derived from different isochronal ages. This was done because the scale of uncertainty in ages between different clusters was relatively constant; since all stars were members of clusters, per-star uncertainty did not vary significantly.

In contrast, \ef uses calibration ages from a wider variety of methods, so the age uncertainties vary more. To account for this, we introduce an age sampling approach that evaluates each star over a range of plausible ages during training.
We sample 10 ages for each star in $\log_{10}(\mathrm{\tau/Myr})$ space during training, drawn once and reused for all epochs. Ages are drawn from a symmetric or asymmetric Gaussian based on the literature $1\sigma$ intervals provided, and clipped to the model age grid: $\log_{10}(\tau/\mathrm{Myr}) \in [0, 4.14]$. There are 183 stars without reported age uncertainties. 178 of these stars are from MOCAdb and are trained on their point age estimates without age sampling.
The five stars remaining without age uncertainties receive a uniform age prior instead of a Gaussian one. One star comes from \citet{Pass_2022}, which has
an age calibration based on the minimum age of the system from the cooling age of its white dwarf companion. To account
for this, we draw 10 ages from a uniform age prior from its literature age of 5.9 Gyr to 13.8 Gyr, which is
approximately the age of the universe. The four other stars
are the thick disk M dwarfs from \citet{2007AcA....57..149K}, which have an approximate age of 10 Gyr. For these stars, we draw 10 
ages from a uniform age prior from 5 to 13 Gyr. We chose to be conservative with the range of these priors to avoid underestimating
the inherent uncertainty in these age estimates. For each star, the 10 age samples are used during training as described in the following subsections.

\subsubsection{Training Procedure}
\label{subsubsec:emberflow_training}

We train \texttt{EmberFlow} on our dataset of 5,083 M dwarfs with rotation periods and age estimates. The primary training objective is the negative log-likelihood of the observed $P_{\rm rot}$ values under a mixture of the conditional flow and a uniform outlier component, as described by \citetalias{VanLane2025ChronoFlow} and Equation~\ref{eq:loss}.
For each star, we average the flow's likelihood over its
$N_{\rm age}$ drawn ages and take the log (in this work $N_{\rm age}=10$ but we parameterize it for clarity):
\begin{equation}
\bar\ell_i = \log\big[\frac{1}{N_{\rm age}}\sum_s p_\theta(y_i\mid\log_{10}\tau_i^{(s)},x_i)\big]
\end{equation}
where $y_i=\log_{10}P_{{\rm rot},i}$,
$x_i=(M_{\star,i},\sigma_{M,i})$. In this way stars with age uncertainties contribute to the training loss over a range of plausible ages rather than a single point estimate. The intent is
for the model to be less likely to overfit to imprecise age labels, and for the resulting age posteriors to better reflect the true underlying uncertainty 
in M dwarf age estimates.
The resulting log-likelihood is then combined with a uniform
outlier component $p_{\rm out}(y)$ which is a uniform density over the supported range of log $P_{\rm rot}$, $y \in [-1.75,\,2.5]$. The loss function is therefore:
\begin{equation}
\label{eq:loss}
\mathcal{L}(\theta)
=
-\frac{1}{B}
\sum_{i=1}^{B}
\log\left[
(1-f_{\rm out})e^{\bar{\ell}_i}
+
f_{\rm out}p_{\rm out}(y_i)
\right],
\end{equation}
where $B$ is the batch size and $f_{\rm out}=0.05$.

We evaluate the model using stratified 10-fold cross-validation over the full training catalog.
The folds are stratified by age, stellar mass, and rotation period 
with 3 bins per variable for a total of 27 bins.
For each fold, the held-out fold (10\%) is used as a test set, and the remaining folds are split into a training set (80\% of the catalog) and a validation set (10\%).
We also normalize the conditioning variables to a mean of zero and a variance of one using only the training set.
 We restore the checkpoint with the lowest validation loss and evaluate it on the test set. This gives each star an out-of-fold age
posterior from a model that is not trained on that star.

\ef uses the same neural spline flow as \texttt{ChronoFlow}, but with twice the number of layers in the feed-forward network used to
condition the flow. While \texttt{ChronoFlow} achieved similar performance at both two and four layers, and therefore was developed with two layers to remove unnecessary complexity, \texttt{EmberFlow} uses four layers with hidden dimensions $(64,64,64,64)$ for higher expressive capacity. We tried several other configurations, adjusting the model size and learning rate scheduler, but this architecture performed the best.

We use the Adam optimizer \citep{Adam_optimizer_2014arXiv1412.6980K} using an initial learning rate of $10^{-5}$, which increases to a maximum of $10^{-3}$, with a batch size of 32 over
10,000 optimizer steps. \texttt{ChronoFlow} uses a combination of exponential decay and cosine annealing for its learning rate schedule.
We use OneCycleLR \citep[][]{smith2018superconvergencefasttrainingneural} instead, where the learning rate increases during the first 10\% of the training schedule and then
anneals over the remaining optimizer steps.
We chose these hyperparameters based on a 5-fold cross-validation sweep across network depth and width, batch size, and learning rate scheduler, performed on our catalog. 
Keeping the learning rate settings and number of optimizer steps fixed, we selected the configuration with the highest log-likelihood on the held-out 10\% validation set, averaged across the five fold models.

\subsection{Model Variants}
\label{subsec:model_variants}

We briefly explored additional models that used different stellar parameters instead of mass.
To compare model variants, we reserved 10\% of the data as a held-out test set and used the remaining 90\% for training and validation. The split was stratified on age, stellar mass, and rotation period. Each variant was trained with 5-fold cross-validation on the training and validation pool.

Performance was primarily measured by the average log-likelihood on the held-out test set, across all five folds. For each star, we evaluate the log probability for its modeled observable at its literature age and average this over all stars in the test set.
Unlike the training loss, the test log-likelihood uses the literature age directly instead of the sampled ages and does not use the uniform outlier component.

Besides the primary mass-based model, we also tried using convective turnover time and 
Rossby number, both of which are physically motivated parameters. 
The convective turnover time describes roughly how long it takes for plasma to move through a star's convective zone \citep[e.g.,][]{2022ApJ...940..145J}, while the Rossby number compares a star's rotation period to this timescale. 
Previous studies have found that stellar magnetic activity is more closely related to the Rossby number compared to rotation period alone, and that both fully and partially convective M dwarfs follow the same relationship between Rossby number and magnetic activity \citep[e.g.,][]{Wright_2011, Wright_2018}.

To get convective turnover time estimates, we first derived stellar mass from the empirical mass--$M_{K_s}$ relation 
described in \citet{Mann_2019}. Then, we linearly interpolated the table of
empirical convective turnover times ($\tau_{\rm ce}$) derived by \citet{Gossage2025} as a function of stellar mass. 
Finally, we computed the Rossby number as ${\rm Ro} = P_{\rm rot}/\tau_{\rm ce}$, 
or as $\log {\rm Ro}=\log P_{\rm rot}-\log\tau_{\rm ce}$ in practice.

Table~\ref{tab:model_variants} shows the comparison between the three model variants we experimented with. We restricted
this comparison to stars above 0.18\,$M_\odot$, which is the lower limit of the \citet{Gossage2025} interpolator.
We found that the mass-conditioned model had the highest log-likelihood on the held-out test set, comparable
residuals to the other variants, and the highest fraction of stars recovered within 0.3 dex of their literature ages. All models exhibited
mildly conservative 68\% coverage intervals.

Something to consider about these additional model variants is that $\tau_{\rm ce}$ is interpolated from mass, meaning
they rely on an additional derived quantity when mass itself is already derived from photometry. Additionally, a model using $\tau_{\rm ce}$ 
inherits the original mass uncertainty and the additional uncertainty
introduced from converting mass to $\tau_{\rm ce}$.
This provides further support
for adopting the mass model as our primary model.

\section{Rotational Evolution Results}
\label{sec:rotational_evolution_results}

\begin{figure*}[tbp]
    \centering
    \includegraphics[width=\textwidth]{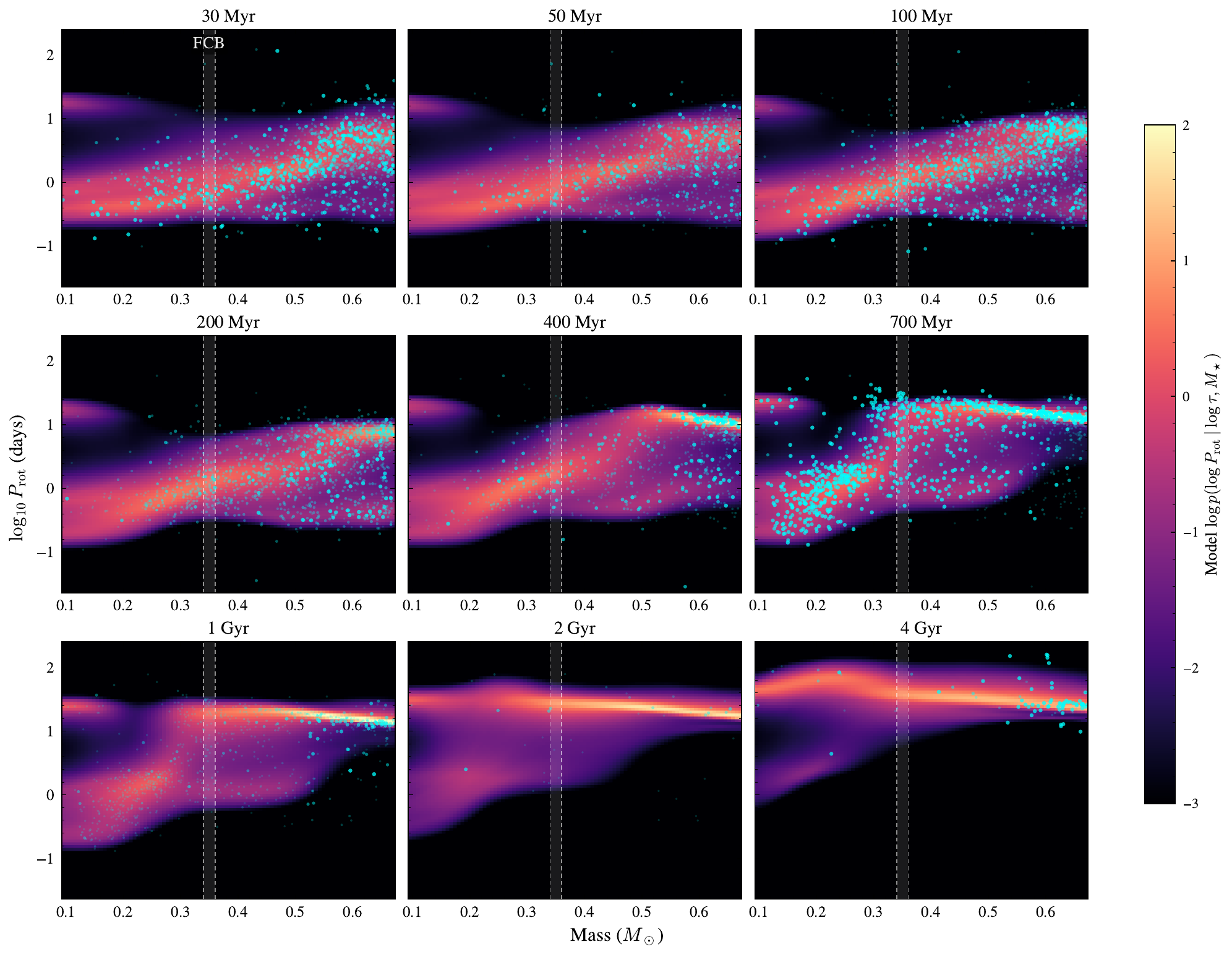}
    \caption{
        Learned $P_{\rm rot}$ distribution over mass and rotation period, evaluated at fixed age slices.
        Brighter regions indicate higher model density. Teal points show catalog stars, with size and opacity based on the probability that each star's literature age lies within 0.10 dex of the age slice, given its age uncertainty. The density is evaluated with the mass uncertainty fixed to the catalog median. The dashed lines approximately mark the fully convective boundary (0.34 -- 0.36 $M_\odot$).
        By 700 Myr, the learned density shows distinct fast and slow-rotating populations near the boundary, while higher mass stars converge onto the slow-rotating sequence. By 4 Gyr, longer rotation periods are favored across all masses. }
    \label{fig:fixed_age_slices}
\end{figure*}

\begin{figure*}[tbp]
    \centering
    \includegraphics[width=\textwidth]{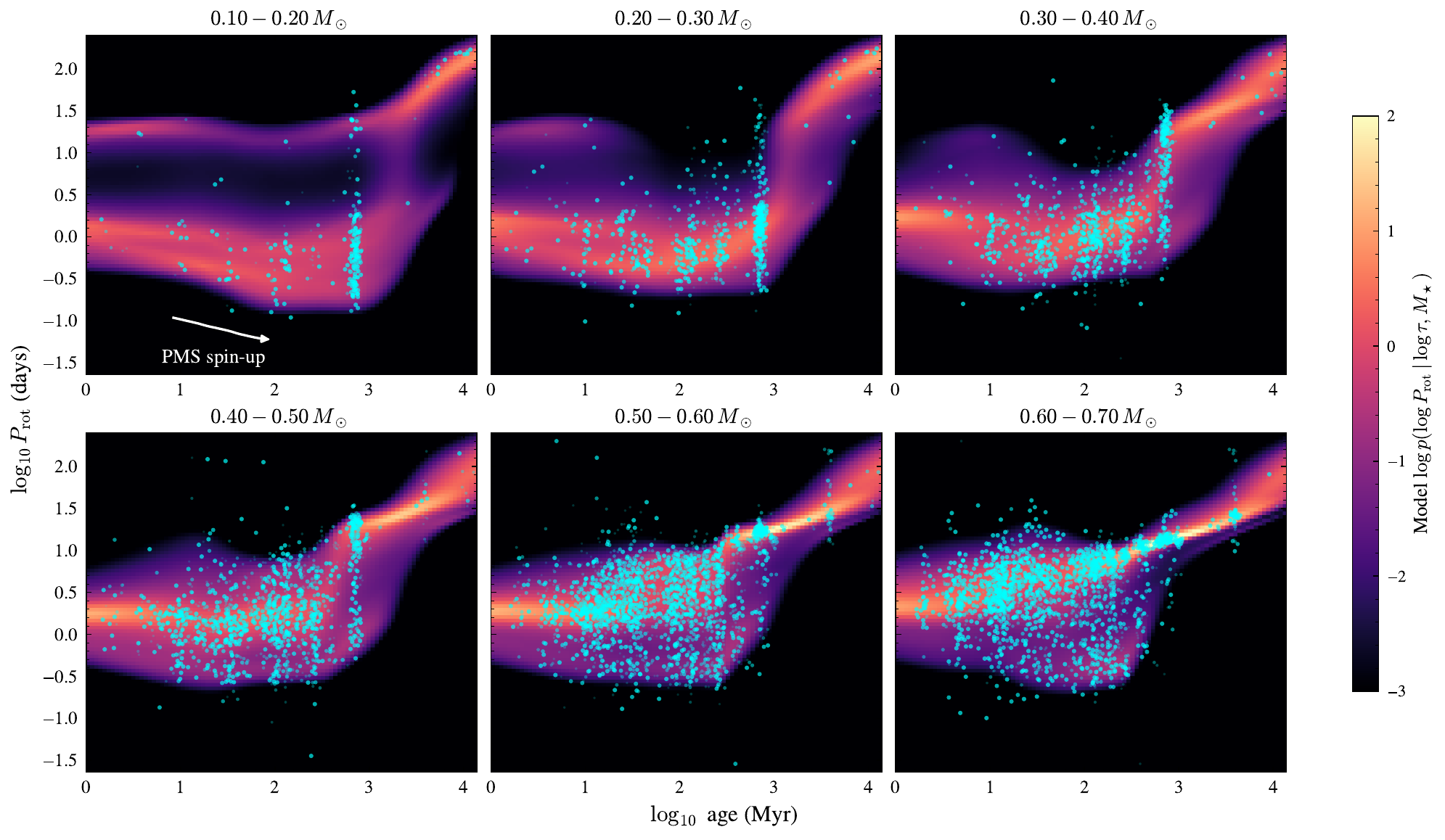}
    \caption{
        Learned rotation period distribution over log age and rotation period, evaluated at fixed mass slices. Each density slice is evaluated at the midpoint between the labeled mass range (e.g., at 0.15 $M_\odot$ for 0.10--0.20 $M_\odot$).
        Brighter regions indicate higher model density.
        Teal points show catalog stars, with size and opacity based on the probability that each star's mass lies within the displayed mass range, given its mass uncertainty. The density is evaluated with the mass uncertainty fixed to the catalog median.
        At lower masses (e.g., top row), distinct fast and slow-rotating populations coexist starting from the earliest ages. At higher masses (e.g., bottom right), the slow-rotating population becomes dominant sooner.
        The white arrow in the top left panel shows the decrease in $P_{\rm rot}$ up to roughly 100 Myr, which likely reflects pre-main sequence spin-up. 
    }
    \label{fig:fixed_mass_slices}
\end{figure*}

Figures~\ref{fig:fixed_age_slices} and~\ref{fig:fixed_mass_slices} 
show \ef's conditional distribution 
$p(\log P_{\rm rot}\mid \log\tau, M_\star, \sigma_{M})$ at fixed age and mass slices respectively. We overplot the observations to compare them with \ef's predictions. An advantage of our CNF architecture is that the learned density is continuous across age and mass, and \texttt{EmberFlow} smoothly interpolates across regions of sparse data. Because it is probabilistic and includes the uniform outlier component, it is also less sensitive to bias from individual measurements.
However, it is still naturally less constrained in regions where the training data are sparse, so these regions should be interpreted with more caution.
Overall, even within M dwarfs, higher-mass stars converge onto the slow-rotating sequence earlier, while lower-mass stars retain a broad distribution of rotation periods, with both fast and slow-rotating populations existing over several Gyr.

Figure~\ref{fig:fixed_age_slices} shows the learned rotation period distributions across mass at several fixed age slices, depicting how \texttt{EmberFlow} expects a coeval stellar population to behave.
We highlight three key features:

\begin{itemize}
    \item Between 30 and 100 Myr, the population of lower-mass stars appears to move towards shorter $P_\mathrm{rot}$. This likely reflects lower-mass pre-main sequence stars spinning up as they contract during this time \citep[e.g.,][]{shan2024}.
    \item At 700 Myr, there are distinct coexisting fast and slow-rotating populations near the fully convective boundary, while higher-mass stars converge to longer $P_{\rm rot}$ values. The training data near this age is dominated by Praesepe, which contributes 580 stars.
    \item This structure observed at 700 Myr remains visible at 1 Gyr. By 4 Gyr, longer rotation periods become favored across all masses.
\end{itemize}

Figure~\ref{fig:fixed_mass_slices} shows how the rotation distribution for stars of the same mass evolves over time. We highlight two features:

\begin{itemize}
    \item At the lowest masses (0.10--0.20 $M_\odot$), the density is broadly distributed, meaning short rotation periods can map to a wide range of ages. At 0.20--0.30 $M_\odot$, the density becomes concentrated on the fast-rotating track until roughly 1.6 Gyr, before the slow-rotating track takes over.
    \item At higher masses, the slow-rotating branch dominates progressively earlier. The learned $P_{\rm rot}$ density becomes concentrated around a well-defined slow-rotating track that moves towards longer $P_{\rm rot}$ as age increases.
\end{itemize}

\section{Fully Convective Boundary}
\label{sec:fully_convective_boundary}

\begin{figure*}[tbp]
    \centering
    \includegraphics[width=\textwidth]{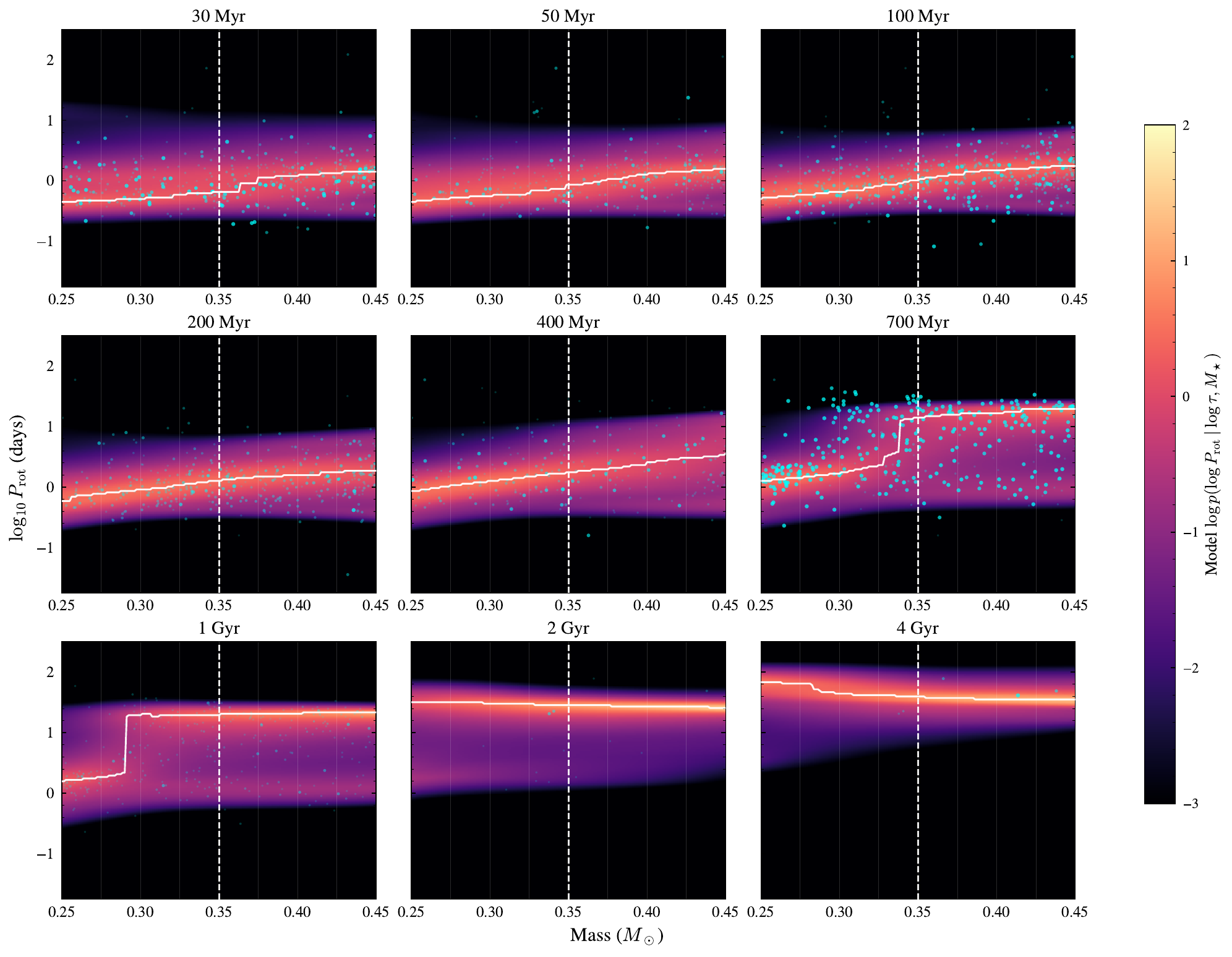}
    \caption{
        Closer view of the learned $P_{\rm rot}$ density near the fully convective boundary.
        Each panel shows $p(\log P_{\rm rot}\mid \log\tau, M_\star, \sigma_M)$ at a fixed age being
        evaluated from $0.25$ to $0.45\,M_\odot$, with $\sigma_M$ fixed to the catalog median.
        The vertical dashed line marks $0.35\,M_\odot$, while the white curve traces the most likely rotation period, quantified
        by the peak with the highest density.
        Teal points show training stars, with size and opacity based on the probability that each star's literature age lies within 0.10 dex of the age slice, given its age uncertainty. At the youngest ages, short $P_\mathrm{rot}$ is favored across the range of masses. By 700 Myr, a shift in the dominant rotational state occurs near the boundary. Long $P_\mathrm{rot}$ becomes favored across all masses by 4 Gyr. }
    \label{fig:fcb_fine_mass_slices}
\end{figure*}

The partially/fully convective boundary occurs at roughly 0.35 $M_\odot$ wherein less massive stars lack radiative cores and have fully convective interiors. Because a star's internal structure is expected to influence its magnetic field strength, geometry, and magnetic braking efficiency, stellar spindown is expected to behave differently near the transition \citep[e.g.,][]{Garraffo_2018}. Previous studies have found
evidence of abrupt changes in rotational behavior near the fully convective boundary \citep[e.g.,][]{Lu...abruptchangespindown...2024NatAs...8..223L, Chiti2024}, which motivates looking more closely at what \texttt{EmberFlow} has learned in this region. Here we investigate how \texttt{EmberFlow}'s learned behavior changes across the partially/fully convective boundary
and how these changes compare to findings from the existing literature. We examine not only if rotational behavior changes near the boundary, but also how this feature develops with age. 

Figure~\ref{fig:fcb_fine_mass_slices} inspects how the mass dependence of spindown changes around the partially/fully convective boundary. Here, the white curve 
traces the $P_{\rm rot}$ mode at each mass from \ef's learned density. Intuitively,
this allows us to see the dominant rotational state across our parameter space. We observe that from 30 to 400 Myr, \ef is smooth across the 
partially/fully convective boundary, and short $P_{\rm rot}$ values are consistently favored from 0.25
to 0.45 $M_\odot$. This suggests that the difference across the boundary is not
pronounced at young ages, which may be related to the time stars can take to reach the main sequence. Lower-mass M dwarfs can remain on the pre-main-sequence for a few hundred Myr and will continue to spin up as they contract, while higher-mass M dwarfs may settle onto the slow-rotating sequence much earlier \citep[e.g.,][]{shan2024}. For the 0.25--0.45 $M_\odot$ stars, contraction may explain the short rotation periods observed on both sides of the boundary, particularly in the $\lesssim300$ Myr regime. 

By 700 Myr, the mass at which slow rotation dominates fast rotation is approximately 0.35 $M_\odot$. 
At 1 Gyr, the sharp change near 0.35 $M_\odot$ persists, but occurs closer to 0.30 $M_\odot$. By 2 Gyr, we find that the density is much broader, but longer rotation periods
become favored on both sides of the boundary, which signifies that most stars at this age
have converged onto the slow-rotating sequence. This trend persists to 4 Gyr. The abrupt change at the boundary also no longer appears in this regime, which suggests
that this change depends not only on mass but also on age. One caveat to this is that calibration stars $\gtrsim1$ Gyr in this regime are sparse, so this structure is a result of model interpolation.

\begin{figure*}[tbp]
    \centering
    \includegraphics[width=0.72\textwidth]{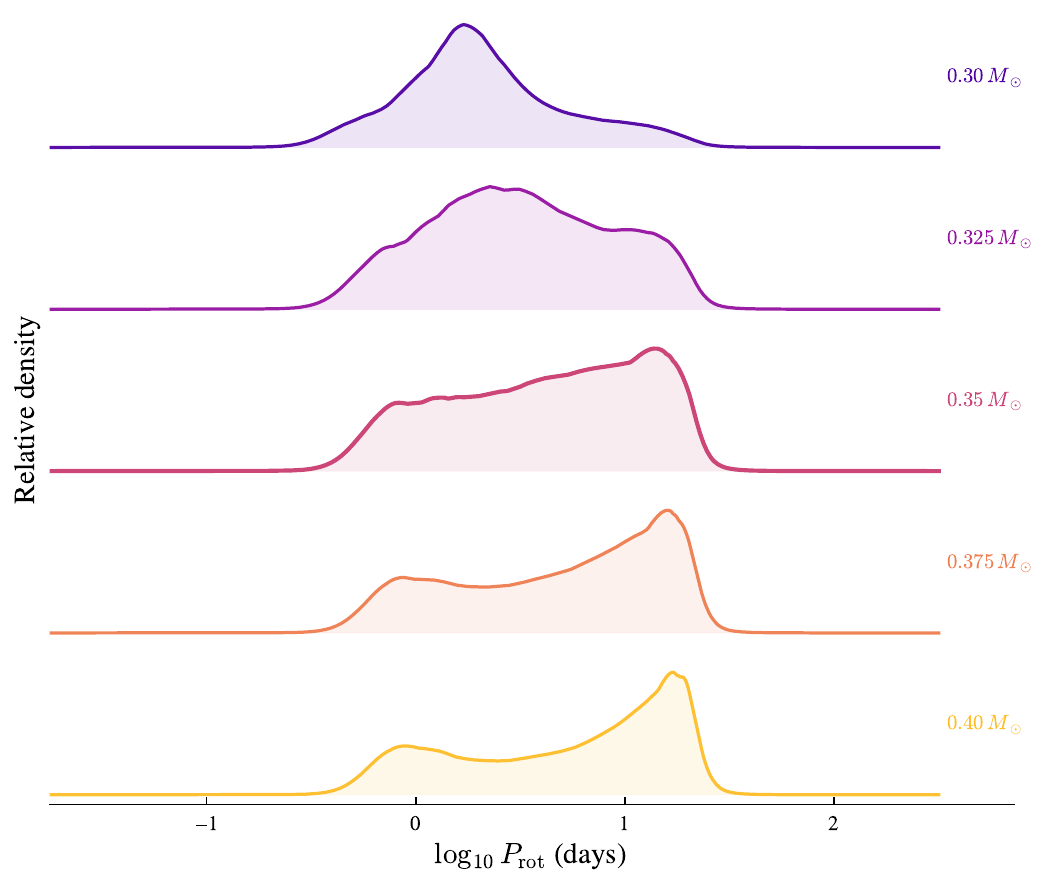}    
    \caption{
        Slices of the learned density evaluated at 700 Myr near the fully convective boundary.
        Each curve shows $p(\log P_{\rm rot}\mid \log\tau, M_\star, \sigma_M)$ evaluated across
        a grid of rotation periods, at a different mass from $0.30$ to $0.40 \,M_\odot$,
        with $\sigma_M$ fixed to the catalog median.
        The densities are normalized
        and vertically stacked for visual clarity.
        As mass increases, the density gradually shifts from the fast to the slow-rotating branch.
    }
    \label{fig:fcb_700myr_density}
\end{figure*}

We examine the 700 Myr slice of the learned $P_{\rm rot}$ density more closely in Figure~\ref{fig:fcb_700myr_density} to see how the shift near the fully convective boundary evolves as mass increases. This contextualizes the abrupt behavior described above as a gradual redistribution of density from the fast-rotating population to the slow-rotating one. It should be noted that this is primarily driven by stars in the Praesepe cluster, and this trend has been observed previously in Praesepe and the Hyades (which is of similar age) by \citet{Douglas_K2_Hyades_2016ApJ...822...47D,Douglas_K2_Praesepe_2017ApJ...842...83D}, \citet{Rebull_K2_Praesepe_2017ApJ...839...92R}, and \citet{Lu_slowrotators_2026arXiv261027112L}.

Recent studies have found evidence of stellar spindown behavior changing sharply near the
fully convective boundary. Using kinematic ages of field stars, \citet{Lu...abruptchangespindown...2024NatAs...8..223L} found an abrupt change
in spindown behavior across the fully convective boundary, where fully convective stars
showed a sharp increase in rotation period compared to partially convective stars at similar ages. They linked
this result to the difference in magnetic field morphologies across the fully convective boundary. A related feature was found by \citet{Chiti2024}. Based on a sample of white dwarf--M dwarf binaries, 
they found up to a threefold increase in $P_{\rm rot}$ within a 50\,K effective temperature range near the fully convective
boundary, located near 3500\,K in their non-spotted models. They attributed this change to the sharp rise
in the convective turnover time as the convective envelope deepens with decreasing $T_{\rm eff}$, leading to lower Rossby numbers
and enhanced magnetic braking. They also attribute this feature partly to the $^3$He instability, and caution that gyrochronology close to this boundary may therefore be unreliable. This should be considered when interpreting \ef age estimates in this regime.

\ef characterizes the emergence of bimodality in fully convective stars at the youngest displayed ages, and shows that partially convective stars have a higher density on their slow rotator sequence at $\gtrsim1$ Gyr compared to fully convective stars. This resembles the localized increase in $P_{\rm rot}$ found by \citet{Chiti2024},
where stars near the partially/fully convective boundary have longer periods than stars that are
slightly cooler, although we have not attempted to define their 50K temperature window in mass space.
However, the direction of this trend differs from \citet{Lu...abruptchangespindown...2024NatAs...8..223L} at intermediate ages near the boundary,
where \ef favors shorter rotation periods on the fully convective side up to $\sim1$ Gyr. We do observe that the slow-rotating fully convective population shows longer periods at 700 Myr and especially 4 Gyr. Some partially convective stars in the catalog also have very long periods at 4 Gyr, so this trend does not hold for every star.
Additionally, because \texttt{EmberFlow} is trained on rotation periods and is agnostic to the physical processes that drive angular momentum evolution, it can help calibrate how rotational evolution changes around the fully convective boundary. However, physical models of stellar spindown are still required to explain the features revealed by \ef.

\section{Spindown Bimodality}
\label{sec:spindown_bimodality}

As discussed previously, gyrochronology for M dwarfs is particularly challenging due to the observed bimodality in their rotation periods at a given age and mass. 
Bimodality in rotation periods has been attributed to differences in magnetic field morphologies, where more complex magnetic fields
brake less efficiently compared to simpler fields \citep[e.g.,][]{Garraffo_2018}. 
Figure~\ref{fig:fixed_mass_slices} shows the bimodal density that \ef has modeled. The learned $P_{\rm rot}$ density shows coexisting fast and slow-rotating branches, 
with the bimodality being most pronounced at the lower masses.

There is also a clear mass dependence in this bimodality. 
\citet{Pass_2022} found that M dwarfs between 0.20 and 0.30 $M_\odot$ can remain as fast rotators for up to 
several Gyr before they rapidly spin down at older ages. The Figure~\ref{fig:fixed_mass_slices} panel at 0.20--0.30 $M_\odot$ aligns with this finding, where the density shifts from the fast-rotating branch towards the
slow-rotating branch at around 1--2 Gyr. 
We note that only 6 of the 465 stars in this mass range are from \citet{Pass_2022}.
In the scenario that stars with similar masses start rapidly spinning down at different ages, it is possible for fast and slow rotators to coexist at a given age. This is a plausible explanation for the bimodality shown in Figure~\ref{fig:fixed_mass_slices}.
As these low-mass stars are fully convective and do not have a radiative core,
core--envelope decoupling does not apply to them. Magnetic field morphology remains as a
possible explanation of this bimodality \citep[e.g.,][]{Garraffo_2018}.

At higher masses, stars converge onto the slow-rotating track sooner. \citet{Curtis_2020} 
demonstrated that stars at 0.55 $M_\odot$ experience stalled spindown for at least 1.3 Gyr after converging onto the tightly constrained slow-rotating track. 
For
partially convective stars, core--envelope decoupling is a plausible explanation for stalled braking where the radiative core and
convective envelope rotate at different rates, allowing angular momentum from the core to partially counteract surface spindown from magnetized winds   
\citep[e.g.,][]{Spada_2020,Curtis_2020}. 
Looking at the 0.50--0.60 $M_\odot$ panel of Figure~\ref{fig:fixed_mass_slices} (evaluated at 0.55 $M_\odot$), we find a similar pattern where the density converges onto the
slow-rotating track and then remains at a roughly constant rotation period before spinning down more rapidly at older ages.

\subsection{Fast Rotator Fraction}
\label{subsec:bimodality_fast_slow_rotator_frac}

So far, we have been only looking at slices of a single mass or age. Each slice only shows the transition
from the fast to slow-rotating track on a single axis. However, we want to trace this trend across the age--mass plane continuously.

To do this, it may be useful to characterize the bimodal nature of the $P_{\rm rot}$ density at each age and mass as a single quantity: the expected fraction of fast-rotating stars at a given mass and age. We can place a vertical separator in the valley between the two peaks to divide the density into the two branches. Here, we focus
on the fast-rotator fraction, which we define as,
\begin{equation}
    f_{\rm fast}(\tau, M_\star) = \int_{-\infty}^{\log P_{\rm sep}} p\!\left(\log P_{\rm rot} \mid \log\tau, M_\star, \sigma_M\right)\, d\log P_{\rm rot},
    \label{eq:ffast}
\end{equation}
where $\tau$ is stellar age, $M_\star$ is stellar mass, and $\log P_{\rm sep}$ is the separator between the two peaks. $\sigma_{M}$ is set to the catalog median. 
Evaluating this quantity over every combination of age and mass gives the expected
fast-rotator fraction across the entire age--mass plane. The remaining area is then the expected fraction of slow rotators:
\begin{equation}
    f_{\rm slow} = 1 - f_{\rm fast}.
\end{equation}
An alternative framing is that the larger portion of the density, whether that belongs
to the slow or fast track, reveals the dominant rotational state at a fixed age and mass.

\begin{figure*}[tbp]
    \centering
    \includegraphics[width=\textwidth]{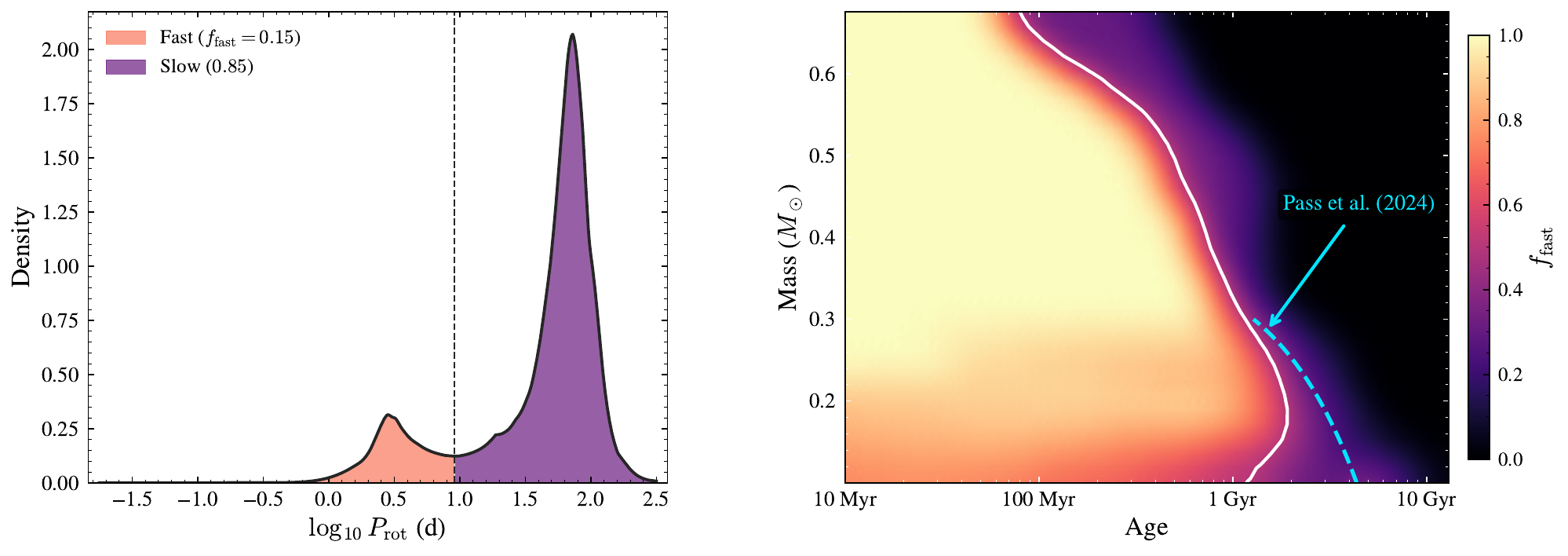}
    \caption{
        Fast-rotator fraction across the catalog.
        The left panel shows a slice of the learned $P_{\rm rot}$ distribution ($0.20\,M_\odot$, $4.3$ Gyr).
        The vertical dashed line represents the separator that splits the density into a fast (left)
        and slow (right) component. The fast-rotator fraction, $f_{\rm fast}$, is defined as the fraction of the
        density on the left side of the separator.
        The right panel shows $f_{\rm fast}$ over the grid of age and mass, where
        brighter means higher $f_{\rm fast}$. 
        The white contour marks the transition to $f_{\rm fast}=0.5$. 
        Unimodal slices get $f_{\rm fast} = 1$ at shorter $P_{\rm rot}$ and $f_{\rm fast} = 0$ at longer ones.
        The cyan dashed curve represents the average transition ages for \citet{Pass...2024ApJ...966..231P} from 0.1--0.3 $M_\odot$.
        The lower third of the contour below 0.3 $M_\odot$ is weakly constrained by the data.
        For visual clarity, the map is lightly smoothed with a Gaussian filter. For partially convective stars, long $P_{\rm rot}$ becomes favored earlier than for fully convective stars.
    }
    \label{fig:fast_fraction}
\end{figure*}

At some ages, the density is unimodal, which means that we are unable to place a separator. 
Holding mass fixed, we scan across different ages to find the range of ages where the density is bimodal. We consider a slice bimodal when the density has two peaks separated by more than $0.30$ dex in $\log P_{\rm rot}$. In practice, we detect that peaks are typically $\sim 1.2$ dex apart, so any threshold between 0.15 and 0.6 dex gives the same $f_{\rm fast}$ at every age and mass. A unimodal slice younger than this range 
lies before fast and slow branches appear, so we assume all stars are still fast rotators and set $f_{\rm fast} = 1$. This is a simplified assumption at higher masses, where the slow branch already contains most of the density.
Conversely, a unimodal slice
older than this range corresponds to when stars have converged onto the slow branch, so we set $f_{\rm fast} = 0$. We assume that
$f_{\rm fast}$ can only decrease as stars generally only spin down over time.

If unimodal slices fall in between separate bimodal ranges,
the fast fraction becomes ambiguous. We therefore estimate $f_{\rm fast}$ by interpolation. This is only relevant at 0.23--0.28 $M_\odot$ and between 30 Myr and 1 Gyr. As such, we treat
the interpretation of this specific region with caution.

Figure~\ref{fig:fast_fraction} visualizes this. The left panel depicts the concept of
the fast-rotator fraction, $f_{\rm fast}$.
It shows the density $p(\log P_{\rm rot} \mid \log\tau, M_\star, \sigma_M)$ at 0.20 $M_\odot$ and 4.3 Gyr.
We can see that the density here is divided into
 distinct fast and slow-rotating peaks, with noticeably more weight assigned to the latter. 
 In this example, \ef predicts that $\approx 15\%$ of stars are fast rotators, while $\approx 85\%$ are slow, meaning most 0.2\,$M_\odot$ stars have converged onto the slowly rotating sequence by this age. There is also less scatter among stars within the slow sequence compared to the fast sequence, which supports the literature (e.g., \citealp{Bouma...gyrointerp...2023ApJ...947L...3B}; \citetalias{VanLane2025ChronoFlow}).

The right panel then extends this concept from individual rotation-period densities to the entire age--mass plane, where $f_{\rm fast}$ is computed at every combination of age and mass. The general trend
is that $f_{\rm fast}$ decreases with age, but the timing of this strongly depends on mass. 
For partially convective
stars, we observe most stars falling to the slow-rotating branch within
1 Gyr. This is earlier than what we observe for fully convective stars. We base this interpretation on the white contour across the age axis, which marks where the $P_{\rm rot}$ density has $f_{\rm fast} = 0.5$,
meaning the model expects both fast and slow rotators to be equally likely.

For fully convective stars, the fast-rotating population persists to much older ages, with the $f_{\rm fast} = 0.5$
contour extending to a few Gyr. We also observe that near 0.2 $M_\odot$, a slow-rotating track appears even at 
very young ages, which is not the case outside of this regime. 
However, this does not necessarily indicate that stars have converged onto the slow-rotating sequence because these stars are only identified as slow relative to the fast-rotating component. This region is also weakly constrained, as there are only six stars below 0.15 $M_\odot$ and younger than 50 Myr.
Alternatively, we can interpret the white contour as \texttt{EmberFlow}'s
inferred transition age between the slow and fast tracks. Then, we see that the inferred transition age monotonically increases as mass decreases.

Using a volume-complete M dwarf sample ranging from 0.1--0.3\,$M_\odot$, \citet{Pass...2024ApJ...966..231P} inferred the average age at which stars
transition from the active, rapidly rotating mode to the inactive, slow rotating mode. They defined the transition age as 
\begin{equation}
t_{\rm jump}(M_\star)
= \left[5.9 - 15.4\left(\frac{M_\star}{M_\odot}\right)\right]\,{\rm Gyr}.
\end{equation}
For reference, this gives average transition ages of approximately
2.8, 2.1, and 1.3 Gyr at 0.20, 0.25, and $0.30\,M_\odot$, respectively.
At 0.20 $M_\odot$, the white $f_{\rm fast} = 0.5$ contour representing our model's learned
transition age lands on 1.9 Gyr.

Continuing, the contour lands on 1.58 and 1.16 Gyr at 0.25 and 0.30 $M_\odot$.
These ages are earlier than their estimates, but close at 0.30 $M_\odot$.
We conclude that our model recovers the same direction of this mass dependence trend. 

However, this is only an approximate comparison. \citet{Pass...2024ApJ...966..231P} derived their average transition ages based on 323 single stars within 15 pc and did not use measured $P_{\rm rot}$ values or individual age estimates, using H$\alpha$ emission to classify stars as magnetically active or inactive. This means that their sample likely contains stars outside of our catalog, which requires both measurements. They then convert the magnetically active fraction into an average transition age by assuming constant star formation over the past 8 Gyr.

In contrast, our transition ages are from identifying where our model begins to assign equal density to the fast and slow-rotating tracks
based on the learned $P_{\rm rot}$ density alone.
Because these transition ages are defined differently, these discrepancies are not necessarily in tension.
Between 0.20 and 0.30 $M_\odot$ there are 465 stars, but only two with ages between 1 and 4 Gyr.
Therefore, we interpolated the contour across a region with limited data to constrain it.

\begin{figure*}[tbp]
    \centering
    \includegraphics[width=\textwidth]{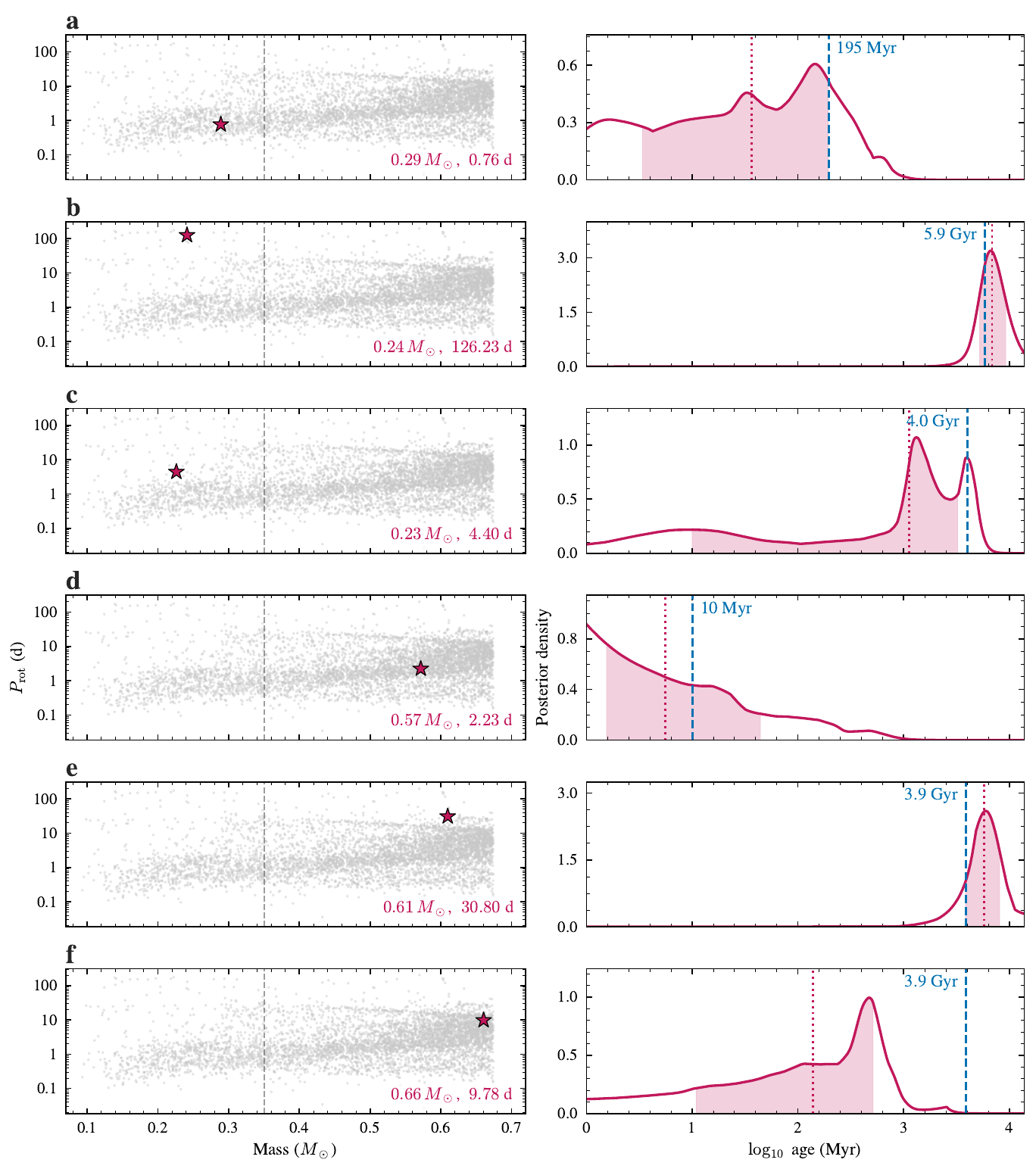}
    \caption{
        Six example age posteriors of individual stars selected across mass--rotation space, labeled (a)--(f).
        Panels (a)--(c) show
        fully convective stars, while (d)--(f) show partially convective stars.
        Within each group is a young star,
        an old slow rotator, and an old fast rotator.
        For each star, the left panel shows its position on the mass--rotation diagram, where the gray points are the rest of the training catalog and the vertical dashed line is the fully convective boundary at 0.35 $M_\odot$. The right panel shows its age posterior evaluated over the grid of possible ages.
        The magenta dotted line is the $p_{50}$ age estimate, while the blue dashed line
        is the literature age.  The shaded region represents the 16th--84th percentile range of the
        posterior.
    }
    \label{fig:example_age_posteriors}
\end{figure*}

\section{Age Inference}
\label{sec:age_inference}

Following the methodology of \citetalias{VanLane2025ChronoFlow}, we can infer stellar ages from masses and $P_\mathrm{rot}$ by using Bayes' theorem to compute the posterior age probability distribution. Applying Bayes' theorem to Eq.~\ref{eq:likelihood_emberflow} and factoring out the conditioning on $\sigma_M$ yields:

\begin{equation}
\label{eq:bayes_post}
    p(\log \tau\;|\;\log P_\mathrm{rot}, M_\star, {\sigma}_{M}) = \frac{p(\log P_\mathrm{rot}, M_\star\;|\;\log \tau, \sigma_{M}) \cdot p(\log \tau\;|\;\sigma_{M})}{p(\log P_\mathrm{rot}, M_\star\;|\;\sigma_{M})}
\end{equation}
Following the \citetalias{VanLane2025ChronoFlow} methodology we can further decompose the likelihood as:

\begin{equation}
    \label{eq:likelihood_decomp}
    p(\log P_\mathrm{rot}, M_\star\;|\;\log \tau, \sigma_{M}) =
    p(\log P_\mathrm{rot}\;|\;\log \tau, M_\star, \sigma_{M}) \cdot p(M_\star\;|\;\sigma_{M}, \log \tau)
\end{equation}
and we can ignore the evidence term $p(\log P_\mathrm{rot}, M_\star\;|\;\sigma_{M})$ since it is constant for any $\tau$ and we re-normalize the posterior.

We characterize the mass term, $p(M_\star\mid\sigma_M, \log \tau)$, as independent of age. Based on this simplified assumption, it becomes constant across the grid of ages and cancels out when we normalize the posterior. We use a uniform prior in $\log_{10}(\tau/\mathrm{Myr})$ from 0 to 4.14, which corresponds to 1 Myr to 13.8 Gyr.
Therefore, to obtain a posterior $\tau$ probability distribution we can simply evaluate the likelihood that \ef learns over a grid of possible ages for each star.

\subsection{Age posterior distributions}
\label{sec:example_age_posteriors}

\setcounter{dbltopnumber}{1}

Figure~\ref{fig:example_age_posteriors} shows posterior distributions from six stars chosen from different regions across mass--rotation space, including both
partially and fully convective stars.
The main trend we observe is that 
posterior width seems to depend more on rotation period than on convective state. The two slow rotators, (b) and (e), have posterior widths of 0.25 and 0.33 dex even though they lie on opposite sides of the fully convective boundary. In contrast, the other stars shown are fast rotators and have broad posteriors. 

This is consistent with what we saw in Section~\ref{sec:rotational_evolution_results}. Once a star converges onto the slow-rotating sequence, its rotation period maps more cleanly to a narrower age range. This is naturally the regime where our model is expected to perform best, and we see this in the old
slow rotators.

Stars (e) and (f) make this trend explicit. Both are members of M67 and share its literature age of 3.87 Gyr, with their masses only differing by 0.05 $M_\odot$. \ef estimates (f) to be 140 Myr, underestimating its age by 1.45 dex, but recovers (e) within 0.17 dex. Because the stars belong to the same cluster and are almost identical in mass, this suggests that the disagreement stems from rotation.
This highlights a notable limitation of the model, which is that short $P_{\rm rot}$ values can map to a wide range of ages.

At young ages, rotation is a weak indicator of age on both sides of the fully convective boundary. Both young stars (a) and (d) in Figure~\ref{fig:example_age_posteriors} have broad posteriors that cover most of the age grid. As these stars have not spun down yet, their rotation periods barely change with age. For partially convective stars, the median $P_{\rm rot}$ only increases from 2.1 to 2.4 days between 1 and 300 Myr.

Because \ef models these posteriors at a population level, it is expected for the literature age to occasionally fall in a region with low density. This is shown to the extreme by (f), whose literature age lies in the far right tail of its posterior. Partially convective stars like this, which remain fast rotators at old ages, exhibit rotational behavior consistent with stalled braking, which allows short $P_{\rm rot}$ values to persist until older ages \citep[e.g.,][]{Spada_2020, Curtis_2020}. Naturally, the old fast-rotating regime is where age is most difficult to constrain in M dwarfs.

Through these age posteriors, we report two main trends. First, the model is confident and accurate where rotation is a strong indicator of age, which represents stars that have converged to the slow-rotating sequence.
Second, we show that a single point estimate for age can oversimplify what \ef predicts, especially when rotation is uninformative. In this scenario, a full age posterior can capture
the uncertainty as well as the multiple modes that a point estimate would obscure. It is important to therefore propagate full age posteriors into downstream analysis where possible.

\subsection{Age recovery}
\label{sec:age_recovery}

\begin{figure}[tbp]
    \centering
    \includegraphics[width=0.5\textwidth]{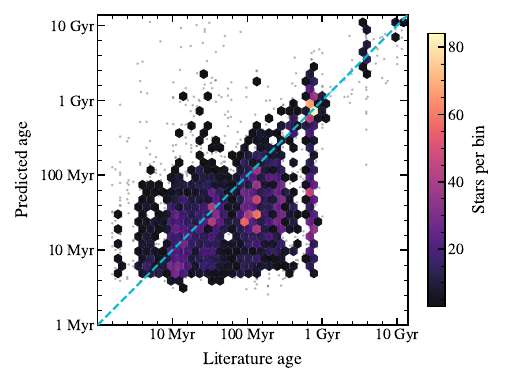}
    \caption{
        Predicted ages versus literature ages. Colored hexagons show bins with at least three stars, while
        gray points represent individual stars. The dashed line represents a 1:1 relation.  The youngest stars tend to have overestimated ages, while ages are generally underestimated from a few hundred Myr to around 1 Gyr.
    }
    \label{fig:age_recovery}
\end{figure}

We examine how well \texttt{EmberFlow} recovers literature ages and identify trends in the residual distributions across the training catalog. For each star, we use the median of the posterior
as the predicted age, and the 16th and 84th percentiles as the lower and upper uncertainty intervals respectively.
Figure~\ref{fig:age_recovery} compares the predicted and literature ages for all stars in the training catalog.
Each star receives an out-of-fold predicted age from a model that was not trained on it, following the stratified 10-fold cross-validation scheme described in Section~\ref{sec:model}.

We observe that stars younger than 10 Myr are systematically overestimated. Predicted ages are then increasingly underestimated
from a few hundred Myr to 1 Gyr, where this bias is strongest. From 1--5 Gyr, the typical star is recovered well with 76\% of ages being within 0.3 dex of their literature values, paired with a median residual of $-0.007$ dex. 
Overall, there is a regression to the mean effect
where young stars are biased old and stars approaching 1 Gyr are biased young. However, this effect is most prominent where 
rotation becomes a weak indicator of age. This trend mostly disappears for the oldest slow-rotating stars, which is
why the bias peaks around 1 Gyr rather than extending past it.

\begin{figure}[tbp]
    \centering
    \includegraphics[width=0.5\textwidth]{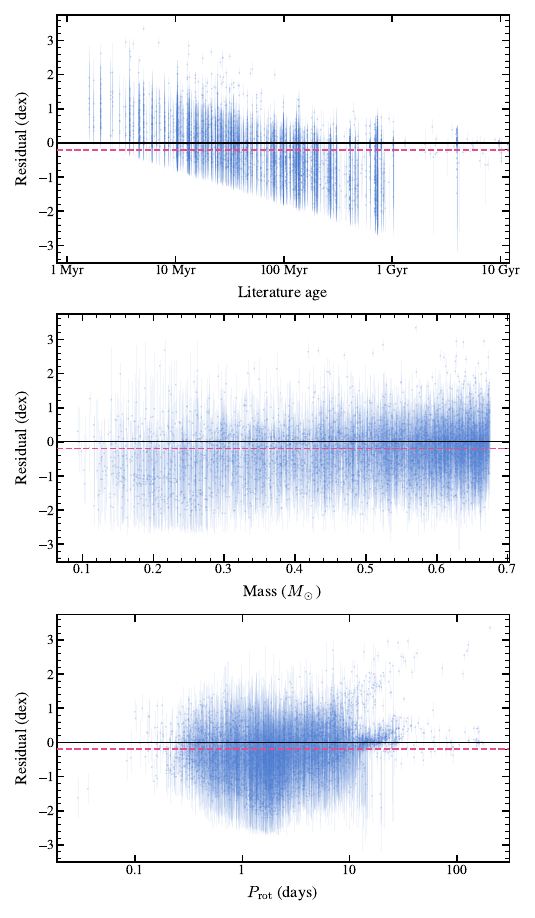}
    \caption{Residuals over literature age, mass, and rotation period. 
    Residuals are defined as predicted ($p_{50}$) minus literature $\log_{10}$ age. 
    The vertical error bars show the 16th--84th percentile range of each predicted age posterior. 
    The dashed line marks the median residual of $-0.20$ dex.
    Age underestimates are more pronounced at lower masses and shorter rotation periods, while slow rotators tend to have smaller residuals.}
    \label{fig:residual_panels}
\end{figure}

These biases may reflect the limited age coverage at both
ends of the catalog as shown in Figure~\ref{fig:data_coverage}, the use of a uniform prior during inference,
and the inherent physical
degeneracy of very young stars \citep[e.g.,][]{Bouvier_2014}.
Additionally, bounding the log age grid to $\log_{10}(\tau/\mathrm{Myr}) \in [0, 4.14]$,
which corresponds to 1 Myr to 13.8 Gyr, can contribute to truncating posteriors near the grid edges.

Figure~\ref{fig:residual_panels} shows that the median residual across the catalog is $-0.20$ dex, which is
driven mostly by the large number of stars underestimated between 100 Myr and 1 Gyr. 
The residuals over literature ages show the
same regression to the mean effect as in Figure~\ref{fig:age_recovery}. We note that only $\sim$ 2\% of stars between 1 and 5 Gyr fall below $-1$ dex, compared to $\sim 39\%$ that do between 300 Myr and 1 Gyr.

The residuals over mass show stronger underestimates for lower-mass stars compared to higher-mass stars. For the lowest mass bin at 0.1--0.2 $M_\odot$, 
the median residual is $-0.81$ dex, compared to $-0.07$ dex at 0.6--0.7 $M_\odot$.
The residual plot over rotation period shows large scatter for fast rotators, while slow rotators
mostly have small positive residuals with narrower posteriors. 

38.3\% of stars are recovered within 0.3 dex of their literature age, which corresponds to roughly a factor 
of two in age.
The 1$\sigma$ posterior intervals, defined by the 16th and 84th percentiles, 
contain the literature ages for 73.0\% of stars. This suggests that the posteriors are mildly conservative, as well-calibrated posteriors would cover the true age 68\% of the time. Accounting for the literature age uncertainties, the pull distribution $z =(\log\tau_{\rm pred} - \log\tau_{\rm lit})/\sqrt{\sigma_{\rm pred}^2 + \sigma_{\rm lit}^2}$ has 74\% of stars within $|z| < 1$, indicating that the uncertainties are slightly overestimated for most stars. The mean of $-0.16$ shows that the predicted ages are slightly biased young. There is also a long right tail of stars whose ages are overestimated beyond their uncertainties.

Age recovery also varies across the different subsets that make up our catalog. For the 2,108 stars from the \cf catalog, the median residual is $-0.17$ dex, compared to $-0.25$ dex for stars from MOCAdb, and $-0.19$ dex for the remaining sources. Across these three subsets, we recover 41.0\%, 34.1\%, and 43.7\% of stars within 0.3 dex of their literature ages, respectively. The MOCAdb subset contributes the most stars to our catalog and therefore has a strong influence on the overall recovery statistics.
However, these differences may reflect the different regions of age, mass, and $P_{\rm rot}$ that the subsets cover. For instance, the \cf subset has a concentration of stars around 600 Myr to 1 Gyr, while the rest of the catalog is more concentrated below 100 Myr.

\subsection{Accuracy and precision}
\label{sec:acc_posterior_uncertainty}

\begin{figure*}[tbp]
    \centering
    \includegraphics[width=\textwidth]{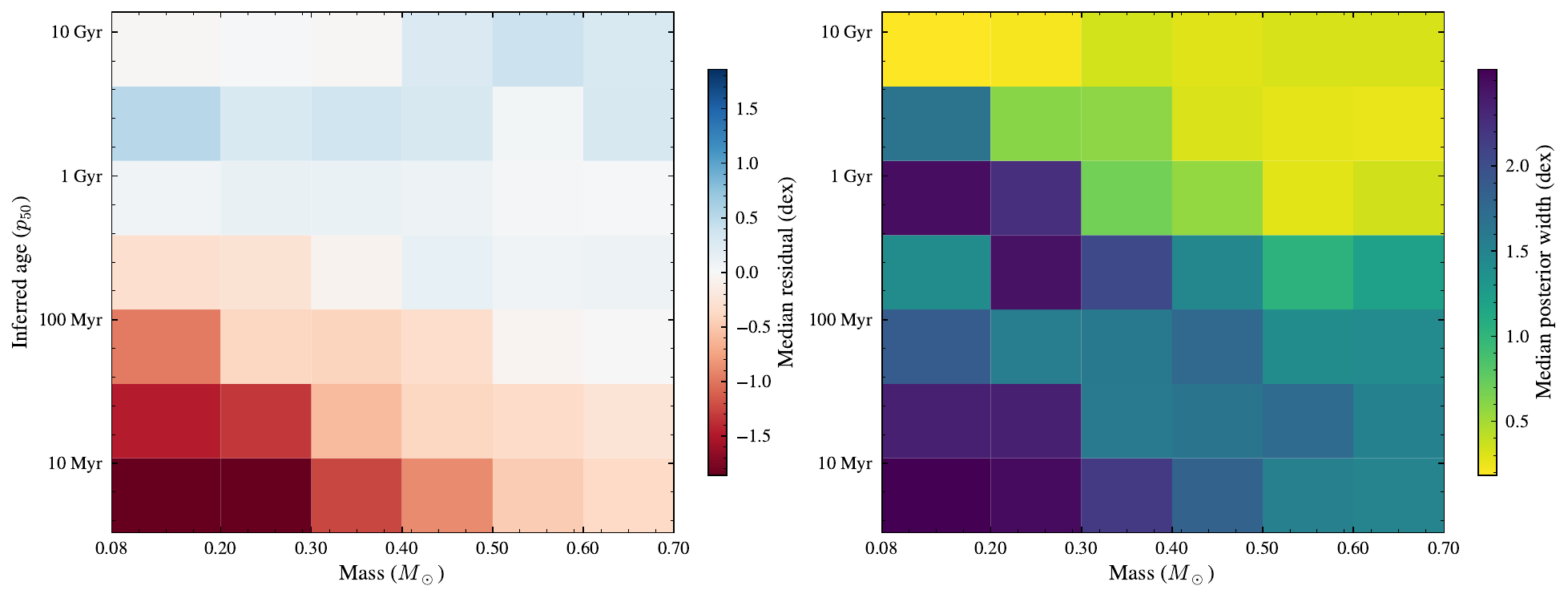}
    \caption{
        Accuracy (left) and precision (right) grids across inferred age and mass space.
        Residuals are defined as predicted ($p_{50}$) minus literature $\log_{10}$ age, 
        while precision is quantified by the posterior width, defined as $p_{84} - p_{16}$ of the age posterior.
        Each cell shows the median value for that inferred age--mass bin.
        In the left panel, red indicates underestimated ages and blue indicates overestimated ages.
        In the right panel, yellow represents narrower uncertainty while purple represents broader uncertainty. Gray cells have no catalog stars.
        Stars with younger inferred ages tend to have underestimated ages, especially at lower masses, while stars inferred to be older than 1 Gyr typically have smaller residuals and narrower age posteriors.  
    }
    \label{fig:accuracy_posterior_width}
\end{figure*}

Figure~\ref{fig:accuracy_posterior_width} shows
accuracy and precision grids across inferred age--mass space, which provides a more fine-grained view of the age recovery of \ef.
The left panel quantifies accuracy as the median residual per inferred age--mass bin.
Grouping stars by inferred age can show a different trend from the residual plots in Section~\ref{sec:age_recovery}. This is because grouping by literature age shows how the model behaves for stars with adopted literature age estimates, while grouping by inferred age gives us a measure of how reliable estimates are in a given regime. For instance, only 18\% of the stars that the model reports as younger than 10 Myr have literature point age estimates younger than 10 Myr. This comparison does not account for uncertainties in the literature ages.

We find that the model tends to underestimate the ages of
stars it believes are young, especially around 10 Myr. In this age range, the model's predictions become more biased as mass decreases. On the other hand, we see that the residuals
are smaller in magnitude at the older ages, suggesting that the model is able to constrain these stars relatively well.
Fully convective stars from 0.1 to 0.3 $M_\odot$ are largely underestimated up to 100 Myr. From this panel, we see that the bias in residuals for young and intermediate stars is largely driven by low-mass stars. 

The right panel quantifies precision as the median posterior width per inferred age--mass bin, defined by $p_{84} - p_{16}$. 
Precision is worst between 10 Myr and 1 Gyr, with
stars between 0.1--0.3 $M_\odot$ having the most uncertainty in their age estimates. The oldest stars past 1 Gyr have the
narrowest posteriors on average.

Across these two panels, we see that the model is generally honest about its predictions. Where the model is
inaccurate, it is also imprecise. Stars the model thinks are young are actually underestimated and have broader
posteriors to reflect that. Older stars are constrained relatively well and have tighter posteriors, suggesting
higher confidence in their age estimates. We see that fully convective stars below 0.3 $M_\odot$ and 1 Gyr have the largest residuals, and also the widest posteriors.

A caveat is that these panels only display
the median residual and width, and do not account for the number of stars in each bin. This can hide the spread within these bins.
This is especially true for the oldest row of stars, which covers a wide age range from 1--14 Gyr. Their literature ages also tell a different story. The median literature age
of stars within this range is about 0.72 Gyr and only 123 of these 298 stars are actually older than 1 Gyr. 
As a result, the median residuals here understate a tail of severely overestimated stars, with 27\% of them being overestimated by more than 0.5 dex.

\subsection{Comparison to ChronoFlow}
\label{subsec:age_recovery_cf_comp}
\begin{figure}[tbp]
    \centering
    \includegraphics[width=\textwidth]{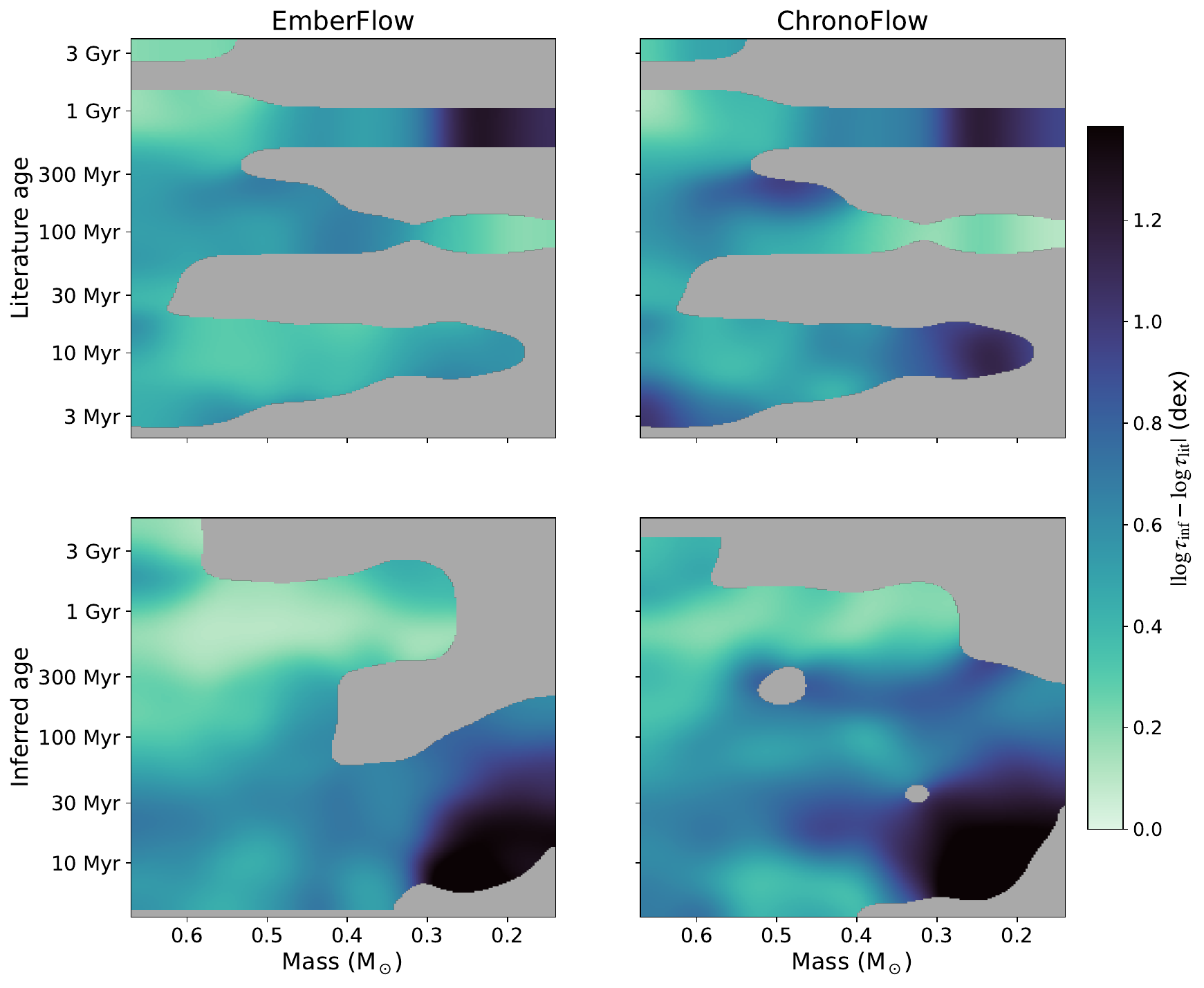}
    \caption{
    Average absolute residuals of \ef (left) and \cf (right) across mass and literature age (top) or inferred age (bottom). Each cell averages residuals within $\pm 0.02\,M_\odot$ and $\pm 0.1$ dex in log age, and the grids are smoothed with a 2D Gaussian kernel. Gray regions have less than five stars. Darker colors indicate larger residuals. \ef generally shows smaller residuals, especially for younger stars. \cf recovers ages better around 100 Myr between 0.3 and 0.5 $M_\odot$.
    }
    \label{fig:ef_cf_residual_grid}
\end{figure}

\begin{figure}[tbp]
    \centering
    \includegraphics[width=\textwidth]{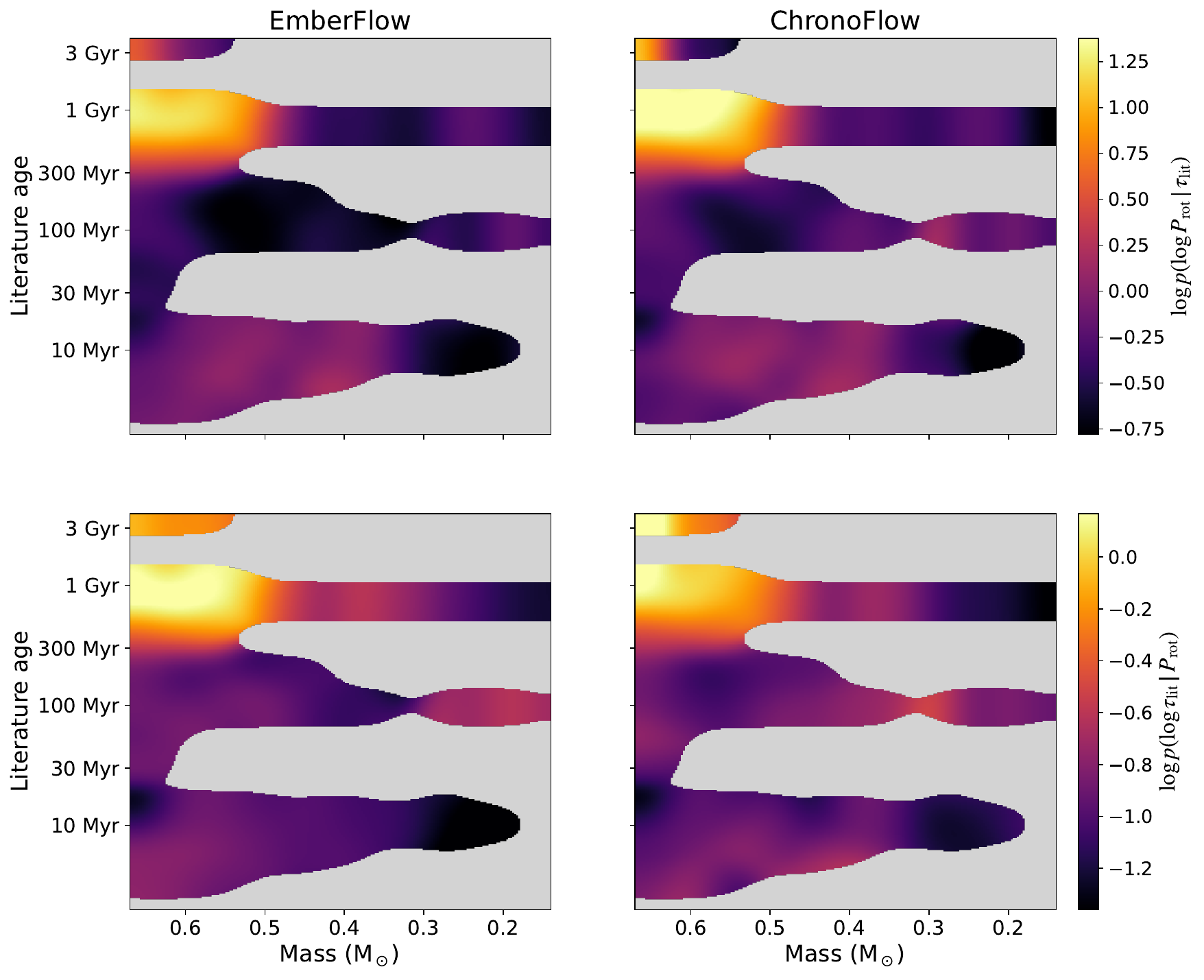}
    \caption{
    Average log-likelihood of observed rotation periods (top) and log probability of the literature age in the age posterior (bottom) for \ef (left) and \cf (right). Each cell averages values within $\pm 0.02\,M_\odot$ and $\pm 0.1$ dex in literature log age, and the grids are smoothed with a 2D Gaussian kernel. Brighter colors indicate higher log probabilities. Neither model consistently outperforms the other across the parameter space.
    }
    \label{fig:ef_cf_ll_grid}
\end{figure}

We can evaluate the age recovery capabilities of \ef{} relative to \cf{} directly, since there is direct overlap in the catalogs. We do this by analyzing the posterior age predictions of \ef{} from our k-fold cross validation exercise against the predictions from the k-fold cross validation exercise conducted by \citetalias{VanLane2025ChronoFlow} in \S5.2 of that work. This is done for every star that appears in both catalogs and has valid values for the inputs required by both models, including stellar mass and $(BP-RP)_0$ color  (1814 stars).

Table~\ref{tab:ef_cf_metrics} summarizes the performance of both models on these stars. Each model is trained on its respective catalog, but the metrics here are only computed for the stars in common between both catalogs. The age estimates of \ef are slightly less biased (median residual of $-0.10$ vs.\ $-0.12$ dex), and the median absolute residual decreases from 0.41 to 0.36 dex. \ef also produces narrower age posteriors, with a median width of 1.51 dex compared to 1.95 dex for \cf. \ef contains the literature age 68.7\% of the time compared to 74.5\% for \cf, whose posteriors are more conservative.
However, the improvement in $p_{50}$ age estimates, as reflected by the residuals, does not necessarily reflect an improvement in the full age posteriors. To examine this more directly, we evaluate the log-likelihood of the observed rotation period and the log probability of the literature age in the age posterior. The average log probabilities of the literature ages are similar between the two models ($-0.76$ for \ef and $-0.79$ for \cf), while \cf assigns higher log-likelihoods to the observed rotation periods ($-0.01$ vs.\ $-0.12$).

Figure~\ref{fig:ef_cf_residual_grid} shows how the two models compare in their age estimates across mass and age. Grouping stars by literature age lets us compare age recovery for the same populations of stars, while grouping by inferred age shows how well these predictions agree with literature ages. For stars between 5 and 15 Myr and below 0.3 $M_\odot$, the median absolute residual is 0.56 dex for \ef compared to 1.03 dex for \cf. \cf recovers ages notably well around 100 Myr between 0.3 and 0.5 $M_\odot$, which is dominated by the Pleiades and M35 clusters. In this region, the median absolute residual is 0.29 dex for \cf and 0.55 dex for \ef. Both models struggle around 1 Gyr for the lowest-mass stars. When grouped by inferred age, \ef typically has smaller residuals across the parameter space.

Figure~\ref{fig:ef_cf_ll_grid} shows differences in the log-likelihoods of the two models across mass and literature age. The two models predict the observed distribution of rotation periods similarly over most of the parameter space, but \cf models the observed rotation periods better around 100 Myr for stars between 0.3 and 0.5 $M_\odot$. In this region, \cf also assigns higher density in the age posteriors to the literature ages. This is also generally the case at the younger ages below 300 Myr, even in regions where \ef has smaller residuals. This suggests that the residuals based on the $p_{50}$ age estimate do not always capture how well the full posterior fits the data.

We note that the literature ages themselves may have systematic uncertainties and biases, so these comparisons do not tell us how well each model recovers the true ages.
Despite this, overall \ef{} is an improvement over \cf{} for M dwarfs, recovering literature ages within a typical absolute error of 0.36 dex (for stars in both catalogs). This improvement reflects the combination of changes in \ef, so it does not isolate the effect of using mass instead of color. Determining whether these changes improve gyrochronology for FGK stars as well is beyond the scope of this work.

\subsection{Age Inference for Coeval Populations}
\label{subsec:coeval_populations}

\begin{figure*}[tbp]
    \centering
    \includegraphics[width=\textwidth]{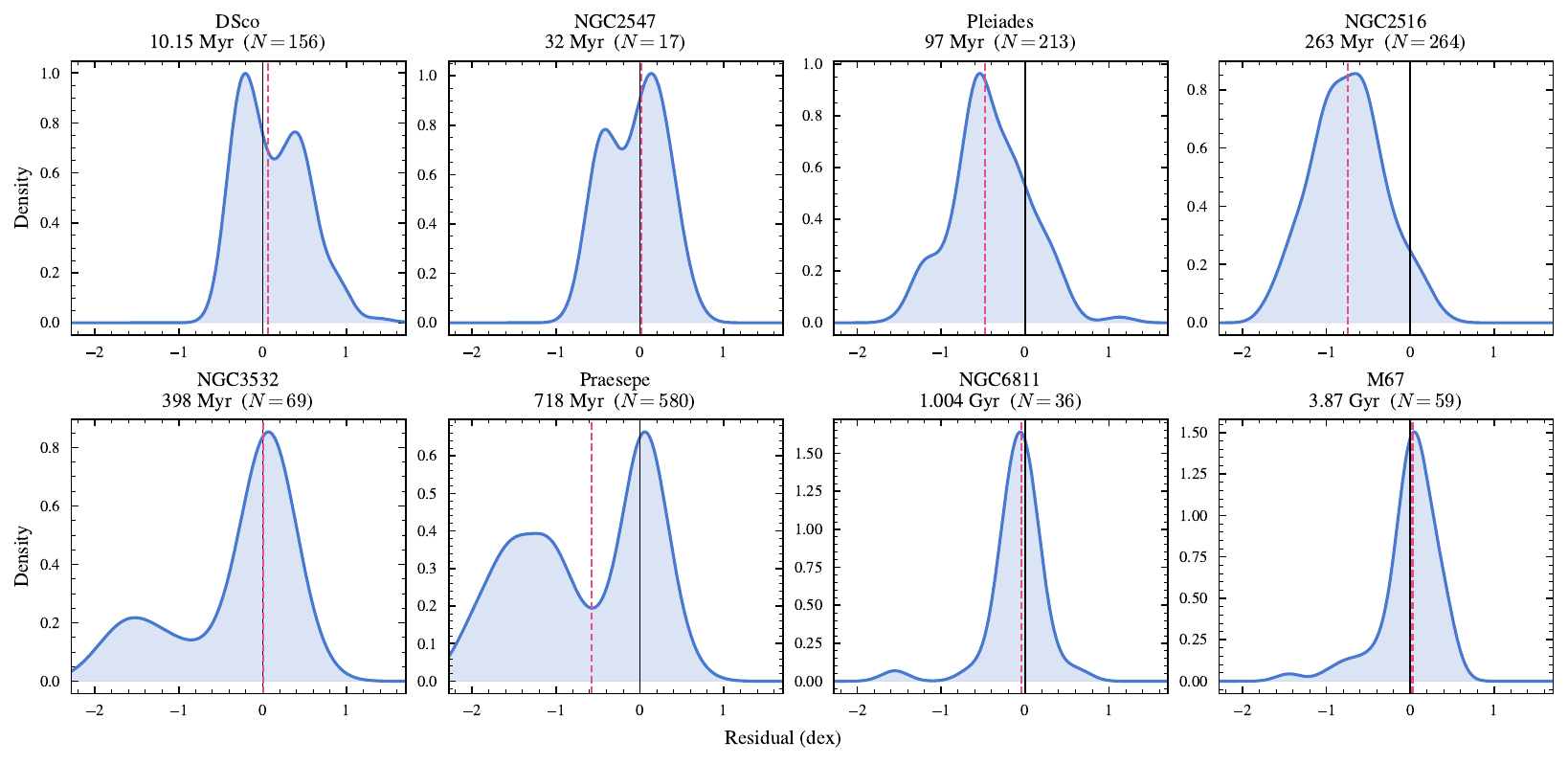}
    \caption{
        Residual distributions of eight representative coeval populations. 
        Residuals are defined as predicted ($p_{50}$) minus literature $\log_{10}$ age. 
        The vertical dashed line marks each population's median residual. The number of stars
        in each population is shown in the panel headings.
        Residuals vary across populations, with some being broad or bimodal, while NGC 6811 and M67 are nearly centered at zero.
        }
    \label{fig:population_residuals}
\end{figure*}

We compare how well \ef recovers the ages of individual coeval populations. Figure~\ref{fig:population_residuals} shows the residual distributions of eight representative coeval groups from 10 Myr to 3.9 Gyr. The two oldest groups are recovered best: NGC 6811 and M67 have median residuals of $-0.05$ and $+0.03$ dex, respectively. NGC 2516 and Praesepe are underestimated by 0.75 and 0.57 dex. This reflects the age dependence we describe in Section~\ref{sec:age_recovery}, where the bias is prevalent at intermediate ages.
In Praesepe, stars with $P_{\rm rot} \geq$ 10 days have a median residual of $+0.08$ dex, but $-1.32$ dex for $P_{\rm rot} \leq$ 5 days.
The same trend appears for NGC 2516 and NGC 3532, where slow rotators are centered near zero and fast rotators are underestimated by 0.89 and 1.57 dex.

\section{\texorpdfstring{\textit{Kepler}}{Kepler} Field Comparison}
\label{sec:kepler_field}

\begin{figure*}[tbp]
    \centering
    \includegraphics[width=\textwidth]{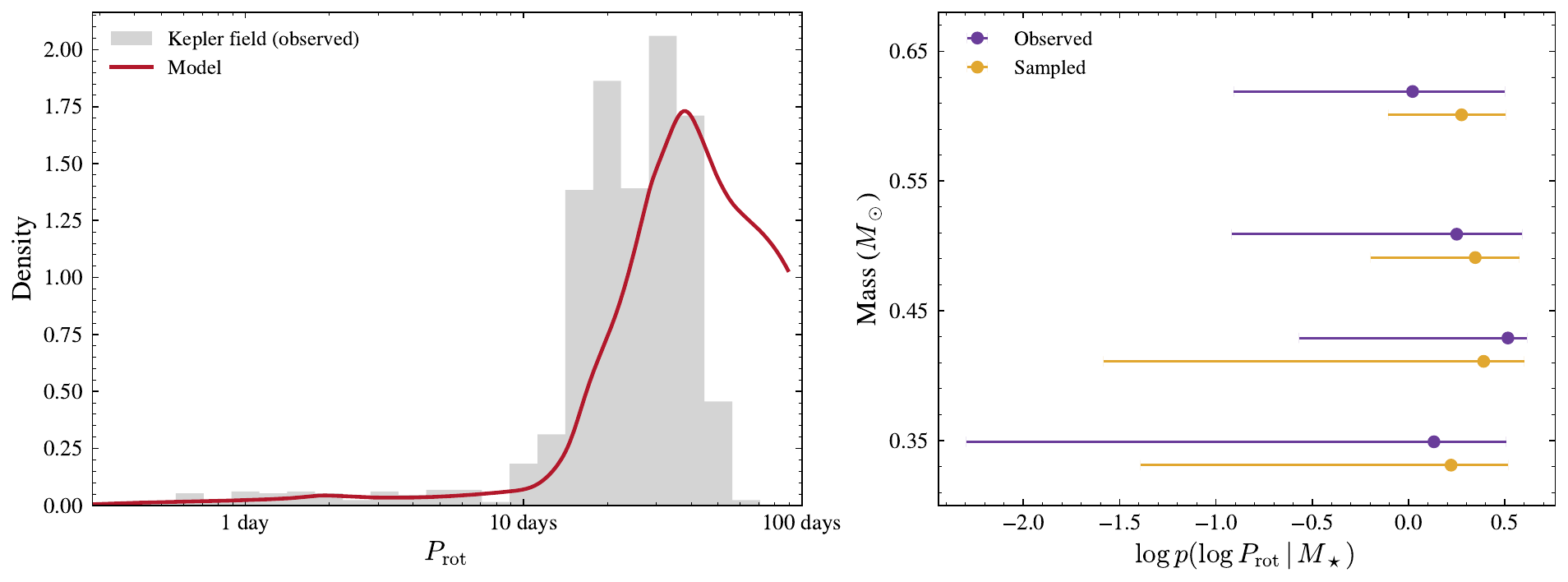}
    \caption{
        Comparison with the \citet{McQuillan_2013} \textit{Kepler} field M dwarf sample of 1315 rotators.
        \textit{Left}: \texttt{EmberFlow}'s learned density is marginalized over a uniform age prior from 1 Myr to
        $13.8$ Gyr to give $p(\log P_{\rm rot}\mid M_\star)$.
        The left panel shows the observed field $P_{\rm rot}$ distribution and \texttt{EmberFlow}'s
        $p(\log P_{\rm rot}\mid M_\star)$, averaged over the inferred stellar masses in the sample.
        \textit{Right}: The log-likelihood distributions of the observed periods versus periods sampled from the marginalized density, binned by mass.
        Each filled point is the median of that distribution with 16th--84th percentile bars on each side. Observations are consistent with samples drawn from the model, indicating that \ef{} successfully models field star rotation to within uncertainties.
    }
    \label{fig:kepler_field}
\end{figure*}

Since \texttt{EmberFlow} is trained mostly on stellar coeval populations, we want to test how well \texttt{EmberFlow} generalizes to an independent population of field stars. Whereas the majority of our catalog has ages adopted from coeval groups or through wide binaries, isolated field M dwarfs do not have individual external age anchors to rely on, which makes them particularly difficult to age-date \citep[e.g.,][]{Soderblom_2010}. 
As such, evaluating our model against an independent population of field M dwarfs is a worthwhile test of generalization based on how well it reproduces their observed $P_{\rm rot}$ values.

To test this, we adopt a sample of 1570 \textit{Kepler} field M dwarfs from \citet{McQuillan_2013}
with measured $P_{\rm rot}$ values ranging from 0.37--69.7 days. 
Their selection process used $T_{\rm eff} \leq 4000$ K and $\log g \geq 4$ dex to filter for M dwarfs. 
After running these stars through our data pipeline, 1315 rotators remain after filtering and quality cuts outlined in Section~\ref{sec:data}.
Note that no stars from this sample of field stars appear in our training catalog, so this is a fully independent test.

Since these stars do not have individual ages, we compare the \ef age estimates at a population level. We do this by marginalizing over a uniform prior in linear age from 1 Myr to 13.8 Gyr to obtain $p(\log P_{\rm rot} \mid M_\star)$ at the inferred mass of each star, while fixing $\sigma_{M}$ to the catalog-wide median.
Because the prior here is uniform, this simplifies to averaging the density over all age slices from 1 Myr to 13.8 Gyr.
Intuitively, $p(\log P_{\rm rot} \mid M_\star)$ represents what the model has learned as the distribution of rotation periods we would expect to see from a population of stars with ages
from 1 Myr to 13.8 Gyr, evaluated at a fixed mass. Since this average only reflects what \texttt{EmberFlow} has learned from coeval groups or wide binaries,
comparing it against the field sample shows if the learned relationship still holds for stars outside those populations.

Figure~\ref{fig:kepler_field} illustrates this comparison. In the left panel, we show an overlay of the marginalized density 
$p(\log P_{\rm rot} \mid M_\star)$ on the observed distribution of rotation periods in the field sample.
We then evaluate $p(\log P_{\rm rot} \mid M_\star)$ at the inferred mass of each star and take the mean of the resulting probability densities,
allowing us to match the empirical distribution of masses in the field sample.
We see that overall, \ef{} predicts the expected field $P_\mathrm{rot}$ distribution well. \citet{McQuillan_2013} noted the sample's $P_{\rm rot}$ distribution being bimodal with peaks at $\sim 19$ and
$\sim 33$ days, with the latter containing more stars. The largest discrepancy with our model is that \ef does not predict the 19 day peak. Since the \citet{McQuillan_2013} sample only goes up to
a rotation period of 69.7 days, we cannot compare \ef predictions at longer rotation periods, but by extrapolation we do expect there to be a population of slower rotators, which is what \ef predicts.

In the right panel, we separate the field sample into mass bins. For each star in the sample, we first evaluate the log-likelihood of its observed
rotation period under the marginalized density, $p(\log P_{\rm rot} \mid M_\star)$.
We then compare it to the log-likelihood of a rotation period we sample from the same density, evaluated at the star's mass.
These sampled draws act as an approximate baseline for what the observed periods
would look like if they directly followed the model.
This lets us examine if the observed $P_{\rm rot}$ values are consistent with the marginalized density overall. The observed and sampled log-likelihoods are consistent, indicating that the model successfully captures the $P_\mathrm{rot}$ distribution within uncertainties.

Overall, these results suggest that the relation learned by \ef from coeval populations and wide binaries
broadly generalizes to the independent \textit{Kepler} field sample.

\section{Binarity}
\label{sec:binarity}

\begin{figure*}[tbp]
    \centering
    \includegraphics[width=\textwidth]{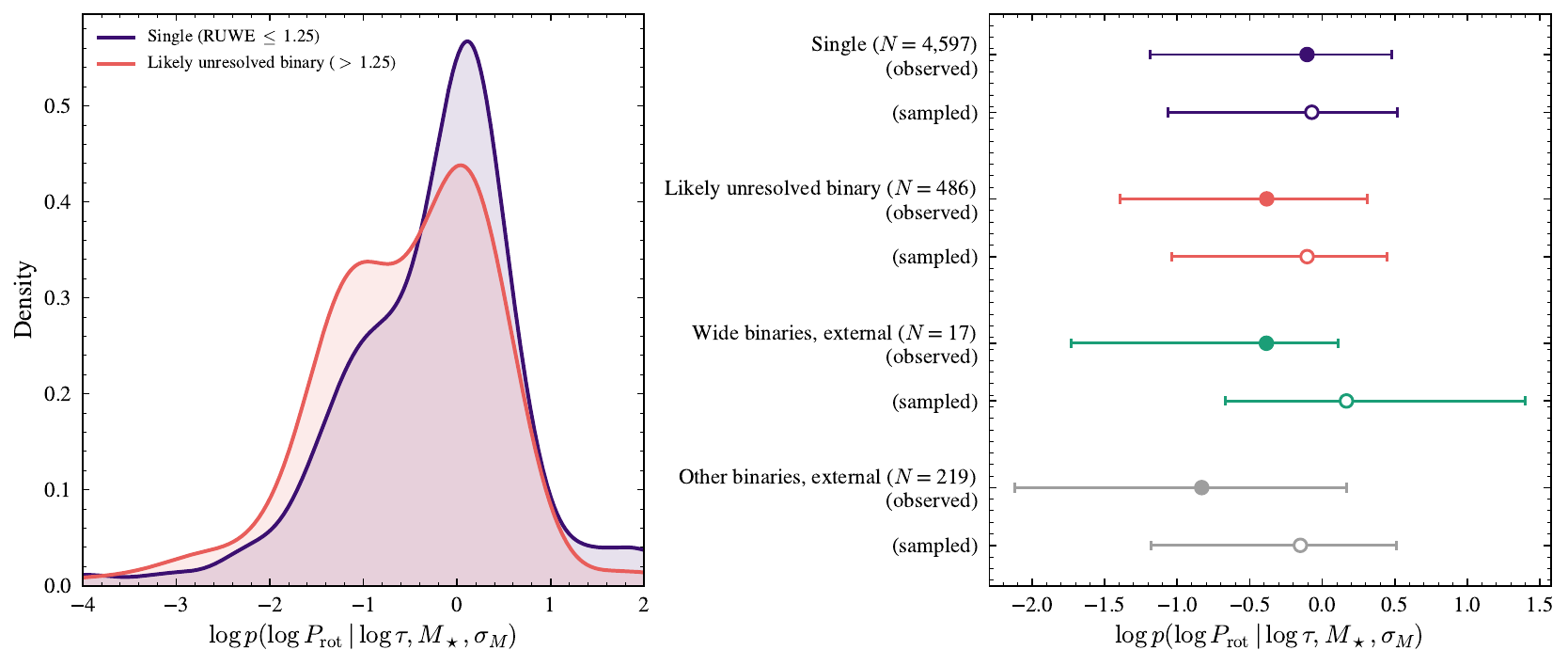}
    \caption{
        Effect of binarity on \texttt{EmberFlow}'s learned rotation period log-likelihood, $\log p(\log P_{\rm rot}\mid\log\tau, M_\star, \sigma_M)$.
        Catalog stars are split by RUWE into likely singles (RUWE $\leq 1.25$) and likely unresolved binaries (RUWE $> 1.25$).
        \textit{Left}: The log-likelihood distributions of the two groups (one-sided Mann--Whitney $U$: $p \sim 2\times10^{-9}$, probability of superiority $0.58$).
        \textit{Right}:  The median log-likelihood of each group as points, with bars on each side representing the 16th to 84th percentiles. Observed $P_{\rm rot}$ log-likelihoods are compared to the log-likelihoods of $P_{\rm rot}$ sampled from the flow at each star's age and mass.
        It also includes two groups of rotators not in our training catalog: confirmed wide binaries and other binary cluster rotators.
        Likely single stars have similar observed log-likelihoods to their sampled values. Likely unresolved binaries and the external binary samples have lower observed log-likelihoods, suggesting their rotation periods are less consistent with the learned density.
        }
    \label{fig:binarity}
\end{figure*}

We investigate the effect of binarity on \texttt{EmberFlow}'s learned $P_{\rm rot}$ distribution, as unresolved binaries
are a potential source of systematic bias for several reasons. First, mass estimates derived from photometry can
be biased due to flux contamination from an unresolved companion, which can make the system
appear overluminous \citep[e.g.,][]{2025AJ....169...29S}.
Second, binarity can complicate the interpretation of measured $P_{\rm rot}$ values because
close binaries may experience tidal synchronization, causing their rotation periods to 
deviate from the behavior expected of single stars \citep[e.g.,][]{Simonian_2019}.
We use RUWE as a proxy for unresolved binarity because
unresolved companions can cause Gaia's single-source astrometric model to fit poorly
\citep[e.g.,][]{Belokurov_2020}.

For this section, we use a RUWE cutoff of 1.25. Stars with RUWE $\leq 1.25$ are considered likely
single systems, while stars with RUWE $> 1.25$ are treated as unresolved binary candidates \citep{Penoyre_2022}. 
Across the entire catalog, this leaves 4,597 likely singles and 486 likely unresolved binaries.

\begin{figure*}[tbp]
    \centering
    \includegraphics[width=0.9\textwidth]{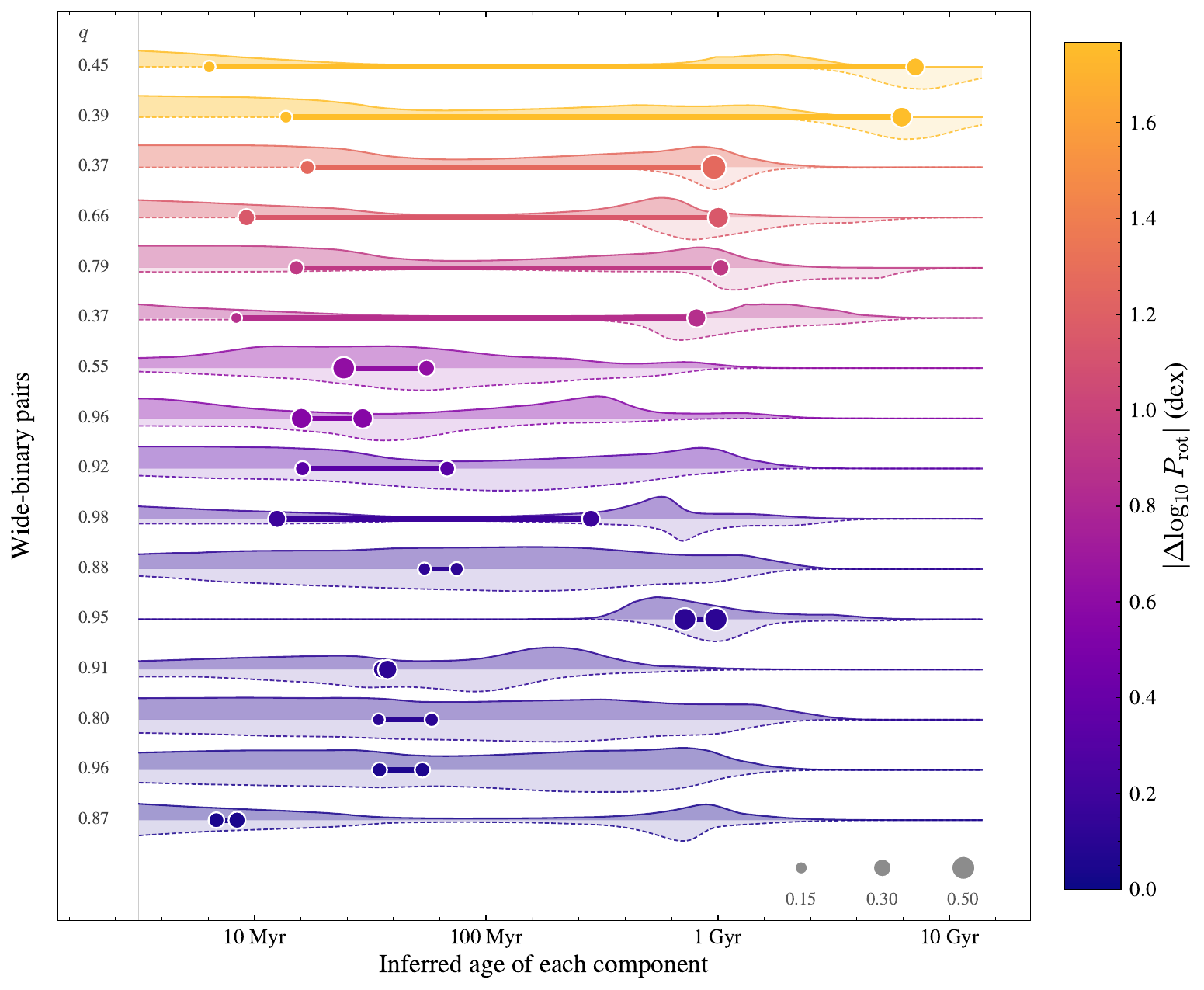}
    \caption{
        Wide binary coeval test of 16 M-M pairs from \citet{Pass_2022} with
        measured $P_{\rm rot}$ values, none of
        which have age estimates. Each bar links the inferred $p_{50}$ age estimates from the posteriors of the
        two components in a pair. The length of the bar measures the gap between the inferred ages of both components.
        Behind each pair, the violin shows the full age posterior of each component: the left component is shown above the bar and the right component is shown below. Each half is scaled to the same peak height, so heights should not be compared between components.
        Pairs are colored by $|\Delta\log_{10} P_{\rm rot}|$, which is the difference in their rotation periods. The size of each component represents their stellar mass. The left side shows the mass ratio $q = M_{\rm small}/M_{\rm big}$ for each pair. Pairs with similar rotation periods receive similar age estimates, while pairs with rotation periods that differ diverge.
    }
    \label{fig:wide_binary_coeval}
\end{figure*}

We compare
the log-likelihood distributions of these groups to see if \texttt{EmberFlow} fits candidate unresolved binaries systematically worse than
likely single systems.
Intuitively, the log-likelihood here scores how well a star's observed rotation period
matches the learned density at its given age and mass, with higher being better. If binarity does introduce systematic bias, then we should expect to see a 
difference between the two groups in their log-likelihood distributions.

Figure~\ref{fig:binarity} compares the $P_{\rm rot}$ log-likelihoods of likely singles and likely unresolved binaries. Since these log-likelihoods are calibrated mostly on single stars, the log-likelihoods of potential binaries indicate how well they fit the single-star rotational evolution model. The right panel also includes two samples of external binaries, which were identified from the \citetalias{VanLane2025ChronoFlow} catalog based on criteria from the original literature sources (see Appendix B of that study for details). Because of this, they were not part of the \texttt{ChronoFlow} or \ef calibration catalogs.
We processed these through our data pipeline and preserved stars that passed all quality cuts described in Section~\ref{sec:data}, including filtering down to the valid range of the 
mass--$M_{K_s}$ relation.
The two samples include wide binaries that were cross-matched to the Gaia Early Data Release 3 (eDR3) wide-binary catalog of \citet{El_Badry_2021}, as well as other binary cluster rotators
without a matched wide companion.

The left panel compares the distribution of log-likelihoods, $\log p(\log P_{\rm rot}\mid\log\tau, M_\star, \sigma_M)$,
between likely singles and likely unresolved binaries in our training catalog. We find that the binary distribution is shifted to the left of the single star distribution. 
The offset between the two distributions' medians is $0.12$ dex, and a one-sided Mann--Whitney $U$ test rejects that they are drawn from the same distribution ($p \sim 2\times10^{-9}$, $P(sup) = 0.58$). 
This suggests that the observed periods of likely unresolved binaries are systematically less consistent with the learned relationship than singles. 

The right panel compares each group's observed log-likelihood to its sampled version.
We show this for the singles and likely unresolved binaries in our catalog, as well as the external sample of wide binaries
and binary cluster rotators. We find that the log-likelihood distributions of the likely singles are consistent with their sampled baseline. Likely unresolved binaries, externally documented wide binaries, and other binary cluster rotators all fall to the left of theirs. However, the external wide binary sample only contains 17 stars, which limits this comparison. Its offset from the likely singles is also only marginally significant. 

It is worth noting that RUWE is a statistical proxy, so there is likely a less than perfect separation
of singles and binaries in our catalog. This means that actual binaries might fall into the single sample if their RUWE $\leq 1.25$ for instance.
However, this likely only reduces the actual separation between singles and binaries.

These results suggest that the rotational evolution of binaries is distinct from single stars. This difference may reflect biases in inferred masses due to flux contamination, and/or physical changes in rotation due to tidal synchronization in binaries.

We also tested \ef on wide binaries from \citet{Pass_2022} (Table~\ref{tab:wide_binaries}) with the assumption that both components are coeval. These stars have no assigned literature ages.
We want \ef to ideally infer roughly the same age for both components of each pair. This holds for pairs with similar rotation periods, indicated with darker colors, which typically receive similar age estimates. This is shown in the shorter connecting bars in Figure~\ref{fig:wide_binary_coeval}. In contrast, pairs with significant differences between their rotation periods
diverge in their age estimates, possibly due to the bimodality in rotation periods not being fully captured in a point estimate. 
Pairs with large differences in inferred age also often have unequal masses, suggesting that differences in mass may contribute to this disagreement. 5 of the 6 pairs with $q < 0.7$ have inferred ages that differ by more than 1 dex, compared to 2 of the 10 pairs with $q \geq 0.7$. However, without independent age estimates, we are unable to tell which component's inferred age is more accurate. The median difference in inferred ages is 0.14 dex for pairs with $|\Delta\log_{10} P_{\rm rot}| < 0.3$,
and 1.83 dex for the other pairs. The posteriors show that a large difference between the medians does not always mean that the ages disagree. The $1\sigma$ intervals overlap in 12 out of 16 pairs, including 3 of the 7 whose medians differ by more than 1 dex. For example, the medians of the $q = 0.98$ pair differ by more than 1 dex, but their posteriors place density over roughly the same range of ages.

\section{Conclusion}
\label{sec:conclusion}

In this work, we developed a data-driven probabilistic model calibrated
for M dwarf gyrochronology called \texttt{EmberFlow}. \ef generally follows the \texttt{ChronoFlow} architecture implemented by \citetalias{VanLane2025ChronoFlow} but differs in 2 key ways: we use mass instead of \textit{Gaia} $(BP-RP)_0$ and we directly incorporate literature age uncertainty during training. We first constructed a training catalog of 5,083 M dwarfs with age estimates and measured $P_{\rm rot}$ values.

\ef models the distribution of $P_{\rm rot}$ 
conditioned on stellar age, mass, and mass uncertainty. It can also be used to infer stellar age posteriors from observations. Across the entire catalog, the median width of the 16--84th percentile interval of these age posteriors is 1.5 dex. These 68\% intervals also contain the literature age for 73.0\% of the catalog stars, indicating the posteriors are generally conservative.

Our main findings are:

\begin{enumerate}
    \item \ef performed best for stars that had converged onto the slow-rotating sequence. Between 1 and 5 Gyr, 76\% of stars are recovered within 0.3 dex of their literature ages, with a median residual of $-0.007$ dex. Ages are least reliable for the lowest-mass stars and between 300 Myr and 1 Gyr. Below $0.2$ $M_\odot$, the median residual is $-0.81$ dex, and between 300 Myr and 1 Gyr, $\sim39$\% of stars are underestimated by $\geq 1$ dex. 
    \item Fast rotators were difficult to constrain, as rotation is a weak age indicator at young ages. The median \prot{} of partially convective stars only increases from 2.1 to 2.4 days between 1 and 300 Myr. The full age posteriors allowed us to capture this ambiguity, since a single rotation period can map to a wide range of ages. Across all 5,083 stars, the median 16th--84th percentile posterior width is 1.5 dex, and these intervals contain 73.0\% of literature ages. 
    \item \ef improved age recovery compared to \cf in the shared sample of 1,814 stars, with a smaller median residual ($-0.10$ vs.\ $-0.12$ dex) and a 1$\sigma$ coverage closer to the nominal 68\% (69\% vs.\ 75\%). Both models did poorly on the lowest mass stars. This comparison showed the benefit of the combined changes in \ef, including conditioning on stellar mass instead of $(BP-RP)_0$.
    \item \ef recovered distinct populations of fast and slow rotators. We used the fast-rotator fraction, $f_{\rm fast}$, to quantify the expected fraction of fast rotators at each age and mass, finding that partially convective stars become dominated by slow rotation by $\sim1$ Gyr, while lower-mass stars keep a substantial fast-rotating population for several Gyr. 
    \item At 700 Myr, the most likely $P_{\rm rot}$ near 0.35 $M_\odot$ shifted from the fast to the slow-rotating branch, which came from a gradual redistribution of density between the two populations. This shift occurred at lower masses at older ages, meaning this may not be unique to the partially/fully convective boundary.
    \item \ef broadly reproduces the $P_{\rm rot}$ distribution of 1,315 \textit{Kepler} field M dwarfs, recovering the high concentration of stars at longer rotation periods but not the $\sim19$ day peak.  
    \item Likely unresolved binaries (\textit{Gaia} RUWE $> 1.25$) are less consistent with the model than likely singles, even after accounting for differences in age and mass, with a median log-likelihood offset of 0.12 dex ($p \sim 2\times10^{-9}$). The small external sample of wide binaries (17 stars) shows a similar offset, but a larger sample is needed to test if wide binaries are consistent with the rotational evolution of single stars.
\end{enumerate}

Future work could focus on expanding the number of stars with age estimates where our training catalog is sparse, such as at both extremes of the age spectrum. Instead of using a uniform prior, more realistic priors based on the star formation history could be used for better
age estimates of field M dwarfs that do not have an external age anchor, unlike the majority of the stars in our catalog. Finally, \texttt{EmberFlow} could be compared against theoretical spindown models to identify where their predictions match or diverge, which can potentially reveal gaps in our current understanding of M dwarf spindown.

%%%%%%%%%%%%%%%%%%%%%%%%%%%%%%%%%%%%%%%%%%%%%%%%%%%%%%%%%%%%%%%%%%%%%%%%%%%%%%%%
%% Frontiers end-matter statements
%%%%%%%%%%%%%%%%%%%%%%%%%%%%%%%%%%%%%%%%%%%%%%%%%%%%%%%%%%%%%%%%%%%%%%%%%%%%%%%%

\section*{Conflict of Interest Statement}
% TODO: confirm with all co-authors (this is the Frontiers standard wording).
The authors declare that the research was conducted in the absence of any commercial or financial relationships that could be construed as a potential conflict of interest.

\section*{Author Contributions}

Author contributions are described here using 
\href{https://credit.niso.org}{CRediT roles}.

\noindent
AX: conceptualization, data curation, formal analysis, investigation, methodology, software, validation, visualization, writing – original draft, writing – review \& editing.

\noindent
PRV: conceptualization, data curation, investigation, methodology, project administration, software, supervision, validation, writing -- original draft, writing -- review \& editing.

\noindent
CAT: conceptualization, funding acquisition, project administration, resources, supervision, validation, writing -- review \& editing.

\noindent
RC: conceptualization, writing -- review \& editing.

\noindent
JG: data curation, writing -- review \& editing.

\noindent
JSS: conceptualization, writing -- review \& editing.

\section*{Funding}
% Moved here from the AASTeX acknowledgments, since Frontiers has a separate Funding section.
% TODO: add funding sources (with grant numbers) for the other authors.
PRV was supported by funding from the Dunlap Institute, and a Postgraduate Scholarships - Doctoral (PGS-D) Award [PGS D - 589175 - 2024] from the Natural Sciences and Engineering Research Council of Canada (NSERC).

RC acknowledges the support of the Natural Sciences and Engineering Research Council of Canada (NSERC) and the Canada Research Chairs (CRC) Program [Award ID: CRC-2024-00372].

\section*{Acknowledgments}

This paper includes data collected with the TESS mission, obtained from the MAST data archive at the Space Telescope Science Institute (STScI). Funding for US Institutions for the TESS mission is provided by the NASA Explorer Program. STScI is operated by the Association of Universities for Research in Astronomy, Inc., under NASA contract NAS5–26555.

This paper includes data collected by the Kepler mission and obtained from the MAST data archive at the Space Telescope Science Institute (STScI). Funding to US Institutions for the Kepler mission was provided by the NASA Science Mission Directorate. STScI is operated by the Association of Universities for Research in Astronomy, Inc., under NASA contract NAS5–26555.

PRV would also like to thank Emily Pass for helpful conversations about this research.

% Frontiers has no \facilities or \software commands, so both are plain text here.
\textit{Facilities:} TESS, Kepler, MEarth, Gaia, CTIO:2MASS, FLWO:2MASS, ASAS, CDS, MAST

This work made use of the following software packages: \texttt{astropy} \citep{astropy:2013,astropy:2018,astropy:2022,astropy_21262391}, \texttt{matplotlib} \citep{Hunter:2007}, \texttt{numpy} \citep{numpy}, \texttt{pandas} \citep{mckinney-proc-scipy-2010,pandas_21500199}, \texttt{python} \citep{python}, \texttt{scipy} \citep{2020SciPy-NMeth,scipy_22051554}, \texttt{astroquery} \citep{2019AJ....157...98G,astroquery_17163526}, \texttt{Cython} \citep{cython:2011}, 
\texttt{ChronoFlow} (\citetalias{VanLane2025ChronoFlow}; \citealp{ChronoFlow_15482095}), \texttt{dustmaps} \citep{2018JOSS....3..695M,dustmaps_10517733}, \texttt{h5py} \citep{collette_python_hdf5_2014,h5py_7560547}, \texttt{scikit-learn} \citep{scikit-learn,sklearn_api,scikit-learn_20510517},
\texttt{PyTorch} \citep{paszke2019pytorchimperativestylehighperformance},
and \texttt{Zuko} \citep{rozet2022zuko,Zuko_10571785}.

Some of the results in this paper have been derived using \texttt{healpy} and the HEALPix package\footnote{http://healpix.sourceforge.net} \citep{Zonca2019, 2005ApJ...622..759G,healpy_21515745}.

Software citation information aggregated using \texttt{\href{https://www.tomwagg.com/software-citation-station/}{The Software Citation Station}} \citep{software-citation-station-paper,software-citation-station-zenodo}.

Claude Opus 5.5 was used to help with developing code for generating figures. Generative AI was not used in any other part of this work.

\section*{Supplementary Material}
% Frontiers: supplementary material "can be uploaded as supplementary material during the
% submission procedure"; it "is not typeset". Upload as separate files:
%   1. the compiled PDF of supplementary_frontiers.tex (Data Sheet; .tex is not an accepted type)
%   2. the full Supplementary Table S1 as a CSV file (Table)
% Main-text references to it are written out ("Supplementary Section~S1") because \ref cannot
% reach labels in a separate document.
Supplementary Section~S1 describes in detail how the training catalog was compiled. Supplementary Table~S1 lists the number of catalog stars from each cluster or association, by literature source; an excerpt is shown in the Supplementary Material and the full table is provided as a separate CSV file.

\section*{Data Availability Statement}

The data catalog used to train \ef will be provided as part of Supplementary Material. All code will be made publicly available upon acceptance of this manuscript.

\bibliographystyle{Frontiers-Harvard}
\bibliography{refs}

@ARTICLE{VanLane2025ChronoFlow,
       author = {{Van-Lane}, Phil R. and {Speagle}, Joshua S. and {Eadie}, Gwendolyn M. and {Douglas}, Stephanie T. and {Cargile}, Phillip A. and {Zucker}, Catherine and {Lu}, Yuxi (Lucy) and {Angus}, Ruth},
        title = "{ChronoFlow: A Data-driven Model for Gyrochronology}",
      journal = {\apj},
         year = 2025,
        month = jun,
       volume = {986},
       number = {1},
          eid = {59},
        pages = {59},
          doi = {10.3847/1538-4357/adcd73},
archivePrefix = {arXiv},
       eprint = {2412.12244},
 primaryClass = {astro-ph.SR},
       adsurl = {https://ui.adsabs.harvard.edu/abs/2025ApJ...986...59V}
}

@ARTICLE{Kepler...2010Sci...327..977B,
       author = {{Borucki}, William J. and {Koch}, David and {Basri}, Gibor and {Batalha}, Natalie and {Brown}, Timothy and {Caldwell}, Douglas and {Caldwell}, John and {Christensen-Dalsgaard}, J{\o}rgen and {Cochran}, William D. and {DeVore}, Edna and {Dunham}, Edward W. and {Dupree}, Andrea K. and {Gautier}, Thomas N. and {Geary}, John C. and {Gilliland}, Ronald and {Gould}, Alan and {Howell}, Steve B. and {Jenkins}, Jon M. and {Kondo}, Yoji and {Latham}, David W. and {Marcy}, Geoffrey W. and {Meibom}, S{\o}ren and {Kjeldsen}, Hans and {Lissauer}, Jack J. and {Monet}, David G. and {Morrison}, David and {Sasselov}, Dimitar and {Tarter}, Jill and {Boss}, Alan and {Brownlee}, Don and {Owen}, Toby and {Buzasi}, Derek and {Charbonneau}, David and {Doyle}, Laurance and {Fortney}, Jonathan and {Ford}, Eric B. and {Holman}, Matthew J. and {Seager}, Sara and {Steffen}, Jason H. and {Welsh}, William F. and {Rowe}, Jason and {Anderson}, Howard and {Buchhave}, Lars and {Ciardi}, David and {Walkowicz}, Lucianne and {Sherry}, William and {Horch}, Elliott and {Isaacson}, Howard and {Everett}, Mark E. and {Fischer}, Debra and {Torres}, Guillermo and {Johnson}, John Asher and {Endl}, Michael and {MacQueen}, Phillip and {Bryson}, Stephen T. and {Dotson}, Jessie and {Haas}, Michael and {Kolodziejczak}, Jeffrey and {Van Cleve}, Jeffrey and {Chandrasekaran}, Hema and {Twicken}, Joseph D. and {Quintana}, Elisa V. and {Clarke}, Bruce D. and {Allen}, Christopher and {Li}, Jie and {Wu}, Haley and {Tenenbaum}, Peter and {Verner}, Ekaterina and {Bruhweiler}, Frederick and {Barnes}, Jason and {Prsa}, Andrej},
        title = "{Kepler Planet-Detection Mission: Introduction and First Results}",
      journal = {Science},
         year = 2010,
        month = feb,
       volume = {327},
       number = {5968},
        pages = {977},
          doi = {10.1126/science.1185402},
       adsurl = {https://ui.adsabs.harvard.edu/abs/2010Sci...327..977B}
}

@ARTICLE{Bouma...gyrointerp...2023ApJ...947L...3B,
       author = {{Bouma}, Luke G. and {Palumbo}, Elsa K. and {Hillenbrand}, Lynne A.},
        title = "{The Empirical Limits of Gyrochronology}",
      journal = {\apjl},
         year = 2023,
        month = apr,
       volume = {947},
       number = {1},
          eid = {L3},
        pages = {L3},
          doi = {10.3847/2041-8213/acc589},
archivePrefix = {arXiv},
       eprint = {2303.08830},
 primaryClass = {astro-ph.SR},
       adsurl = {https://ui.adsabs.harvard.edu/abs/2023ApJ...947L...3B}
}

@ARTICLE{Medina...2022ApJ...935..104M,
       author = {{Medina}, Amber A. and {Winters}, Jennifer G. and {Irwin}, Jonathan M. and {Charbonneau}, David},
        title = "{Galactic Kinematics and Observed Flare Rates of a Volume-complete Sample of Mid-to-late M Dwarfs: Constraints on the History of the Stellar Radiation Environment of Planets Orbiting Low-mass Stars}",
      journal = {\apj},
         year = 2022,
        month = aug,
       volume = {935},
       number = {2},
          eid = {104},
        pages = {104},
          doi = {10.3847/1538-4357/ac77f9},
archivePrefix = {arXiv},
       eprint = {2205.02331},
 primaryClass = {astro-ph.SR},
       adsurl = {https://ui.adsabs.harvard.edu/abs/2022ApJ...935..104M}
}

@ARTICLE{Barnes...2003ApJ...586..464B,
       author = {{Barnes}, Sydney A.},
        title = "{On the Rotational Evolution of Solar- and Late-Type Stars, Its Magnetic Origins, and the Possibility of Stellar Gyrochronology}",
      journal = {\apj},
         year = 2003,
        month = mar,
       volume = {586},
       number = {1},
        pages = {464-479},
          doi = {10.1086/367639},
archivePrefix = {arXiv},
       eprint = {astro-ph/0303631},
 primaryClass = {astro-ph},
       adsurl = {https://ui.adsabs.harvard.edu/abs/2003ApJ...586..464B}
}

@ARTICLE{TESS...2015JATIS...1a4003R,
       author = {{Ricker}, George R. and {Winn}, Joshua N. and {Vanderspek}, Roland and {Latham}, David W. and {Bakos}, G{\'a}sp{\'a}r {\'A}. and {Bean}, Jacob L. and {Berta-Thompson}, Zachory K. and {Brown}, Timothy M. and {Buchhave}, Lars and {Butler}, Nathaniel R. and {Butler}, R. Paul and {Chaplin}, William J. and {Charbonneau}, David and {Christensen-Dalsgaard}, J{\o}rgen and {Clampin}, Mark and {Deming}, Drake and {Doty}, John and {De Lee}, Nathan and {Dressing}, Courtney and {Dunham}, Edward W. and {Endl}, Michael and {Fressin}, Francois and {Ge}, Jian and {Henning}, Thomas and {Holman}, Matthew J. and {Howard}, Andrew W. and {Ida}, Shigeru and {Jenkins}, Jon M. and {Jernigan}, Garrett and {Johnson}, John Asher and {Kaltenegger}, Lisa and {Kawai}, Nobuyuki and {Kjeldsen}, Hans and {Laughlin}, Gregory and {Levine}, Alan M. and {Lin}, Douglas and {Lissauer}, Jack J. and {MacQueen}, Phillip and {Marcy}, Geoffrey and {McCullough}, Peter R. and {Morton}, Timothy D. and {Narita}, Norio and {Paegert}, Martin and {Palle}, Enric and {Pepe}, Francesco and {Pepper}, Joshua and {Quirrenbach}, Andreas and {Rinehart}, Stephen A. and {Sasselov}, Dimitar and {Sato}, Bun'ei and {Seager}, Sara and {Sozzetti}, Alessandro and {Stassun}, Keivan G. and {Sullivan}, Peter and {Szentgyorgyi}, Andrew and {Torres}, Guillermo and {Udry}, Stephane and {Villasenor}, Joel},
        title = "{Transiting Exoplanet Survey Satellite (TESS)}",
      journal = {Journal of Astronomical Telescopes, Instruments, and Systems},
         year = 2015,
        month = jan,
       volume = {1},
          eid = {014003},
        pages = {014003},
          doi = {10.1117/1.JATIS.1.1.014003},
       adsurl = {https://ui.adsabs.harvard.edu/abs/2015JATIS...1a4003R}
}

@ARTICLE{Jeffries...LiDepAges...2023MNRAS.523..802J,
       author = {{Jeffries}, R.~D. and {Jackson}, R.~J. and {Wright}, Nicholas J. and {Weaver}, G. and {Gilmore}, G. and {Randich}, S. and {Bragaglia}, A. and {Korn}, A.~J. and {Smiljanic}, R. and {Biazzo}, K. and {Casey}, A.~R. and {Frasca}, A. and {Gonneau}, A. and {Guiglion}, G. and {Morbidelli}, L. and {Prisinzano}, L. and {Sacco}, G.~G. and {Tautvai{\v{s}}ien{\.{e}}}, G. and {Worley}, C.~C. and {Zaggia}, S.},
        title = "{The Gaia-ESO Survey: empirical estimates of stellar ages from lithium equivalent widths (EAGLES)}",
      journal = {\mnras},
         year = 2023,
        month = jul,
       volume = {523},
       number = {1},
        pages = {802-824},
          doi = {10.1093/mnras/stad1293},
archivePrefix = {arXiv},
       eprint = {2304.12197},
 primaryClass = {astro-ph.SR},
       adsurl = {https://ui.adsabs.harvard.edu/abs/2023MNRAS.523..802J}
}

@ARTICLE{K2...Howell...2014PASP..126..398H,
       author = {{Howell}, Steve B. and {Sobeck}, Charlie and {Haas}, Michael and {Still}, Martin and {Barclay}, Thomas and {Mullally}, Fergal and {Troeltzsch}, John and {Aigrain}, Suzanne and {Bryson}, Stephen T. and {Caldwell}, Doug and {Chaplin}, William J. and {Cochran}, William D. and {Huber}, Daniel and {Marcy}, Geoffrey W. and {Miglio}, Andrea and {Najita}, Joan R. and {Smith}, Marcie and {Twicken}, J.~D. and {Fortney}, Jonathan J.},
        title = "{The K2 Mission: Characterization and Early Results}",
      journal = {\pasp},
         year = 2014,
        month = apr,
       volume = {126},
       number = {938},
        pages = {398},
          doi = {10.1086/676406},
archivePrefix = {arXiv},
       eprint = {1402.5163},
 primaryClass = {astro-ph.IM},
       adsurl = {https://ui.adsabs.harvard.edu/abs/2014PASP..126..398H}
}

@ARTICLE{Edenhofer...2024AA...685A..82E,
       author = {{Edenhofer}, Gordian and {Zucker}, Catherine and {Frank}, Philipp and {Saydjari}, Andrew K. and {Speagle}, Joshua S. and {Finkbeiner}, Douglas and {En{\ss}lin}, Torsten A.},
        title = "{A parsec-scale Galactic 3D dust map out to 1.25 kpc from the Sun}",
      journal = {\aap},
         year = 2024,
        month = may,
       volume = {685},
          eid = {A82},
        pages = {A82},
          doi = {10.1051/0004-6361/202347628},
archivePrefix = {arXiv},
       eprint = {2308.01295},
 primaryClass = {astro-ph.GA},
       adsurl = {https://ui.adsabs.harvard.edu/abs/2024A&A...685A..82E}
}

@ARTICLE{MOCAdb...2026arXiv260215695G,
       author = {{Gagn{\'e}}, Jonathan and {Moranta}, Leslie and {Faherty}, Jacqueline K. and {Curtis}, Jason Lee and {Bickle}, Thomas P. and {Couture}, Dominic and {Chiasson David}, Am{\'e}lie and {Christie}, Katie and {Lambier}, Samantha and {Leclerc}, Elise and {Poliquin}, Livia and {Belzile}, Danika and {Mamajek}, Eric E.},
        title = "{The Montreal Open Clusters and Associations (MOCA) Database: A Census of Nearby Associations, Open Clusters, and Young Substellar Objects within 500 pc of the Sun}",
      journal = {arXiv e-prints},
         year = 2026,
        month = feb,
          eid = {arXiv:2602.15695},
        pages = {arXiv:2602.15695},
          doi = {10.48550/arXiv.2602.15695},
archivePrefix = {arXiv},
       eprint = {2602.15695},
 primaryClass = {astro-ph.SR},
       adsurl = {https://ui.adsabs.harvard.edu/abs/2026arXiv260215695G}
}

@ARTICLE{Pass...2024ApJ...966..231P,
       author = {{Pass}, Emily K. and {Charbonneau}, David and {Latham}, David W. and {Berlind}, Perry and {Calkins}, Michael L. and {Esquerdo}, Gilbert A. and {Mink}, Jessica},
        title = "{The Mass Dependence of H{\ensuremath{\alpha}} Emission and Stellar Spindown for Fully Convective M Dwarfs}",
      journal = {\apj},
         year = 2024,
        month = may,
       volume = {966},
       number = {2},
          eid = {231},
        pages = {231},
          doi = {10.3847/1538-4357/ad3631},
archivePrefix = {arXiv},
       eprint = {2401.10167},
 primaryClass = {astro-ph.SR},
       adsurl = {https://ui.adsabs.harvard.edu/abs/2024ApJ...966..231P}
}

@ARTICLE{Mamonova...2025AA...700A..53M,
       author = {{Mamonova}, E. and {Shan}, Y. and {Kowalski}, A.~F. and {Wedemeyer}, S. and {Werner}, S.~C.},
        title = "{Flare frequency in M dwarfs belonging to young moving groups}",
      journal = {\aap},
         year = 2025,
        month = aug,
       volume = {700},
          eid = {A53},
        pages = {A53},
          doi = {10.1051/0004-6361/202554614},
archivePrefix = {arXiv},
       eprint = {2506.04465},
 primaryClass = {astro-ph.SR},
       adsurl = {https://ui.adsabs.harvard.edu/abs/2025A&A...700A..53M}
}

@ARTICLE{Kiman...2021AJ....161..277K,
       author = {{Kiman}, Rocio and {Faherty}, Jacqueline K. and {Cruz}, Kelle L. and {Gagn{\'e}}, Jonathan and {Angus}, Ruth and {Schmidt}, Sarah J. and {Mann}, Andrew W. and {Bardalez Gagliuffi}, Daniella C. and {Rice}, Emily},
        title = "{Calibration of the H{\ensuremath{\alpha}} Age-Activity Relation for M Dwarfs}",
      journal = {\aj},
         year = 2021,
        month = jun,
       volume = {161},
       number = {6},
          eid = {277},
        pages = {277},
          doi = {10.3847/1538-3881/abf561},
archivePrefix = {arXiv},
       eprint = {2104.01232},
 primaryClass = {astro-ph.SR},
       adsurl = {https://ui.adsabs.harvard.edu/abs/2021AJ....161..277K}
}

@article{Jeffries_2014,
   title={Using rotation, magnetic activity and lithium to estimate the ages of low mass stars},
   volume={65},
   ISSN={1638-1963},
   url={http://dx.doi.org/10.1051/eas/1465008},
   DOI={10.1051/eas/1465008},
   journal={EAS Publications Series},
   publisher={EDP Sciences},
   author={Jeffries, R.D.},
   editor={Lebreton, Y. and Valls-Gabaud, D. and Charbonnel, C.},
   year={2014},
   pages={289–325} }

@ARTICLE{Bayestar19...dustmap...2019ApJ...887...93G,
       author = {{Green}, Gregory M. and {Schlafly}, Edward and {Zucker}, Catherine and {Speagle}, Joshua S. and {Finkbeiner}, Douglas},
        title = "{A 3D Dust Map Based on Gaia, Pan-STARRS 1, and 2MASS}",
      journal = {\apj},
         year = 2019,
        month = dec,
       volume = {887},
       number = {1},
          eid = {93},
        pages = {93},
          doi = {10.3847/1538-4357/ab5362},
archivePrefix = {arXiv},
       eprint = {1905.02734},
 primaryClass = {astro-ph.GA},
       adsurl = {https://ui.adsabs.harvard.edu/abs/2019ApJ...887...93G}
}

@ARTICLE{Newton...nearbyMdwarfs...2016ApJ...821...93N,
       author = {{Newton}, Elisabeth R. and {Irwin}, Jonathan and {Charbonneau}, David and {Berta-Thompson}, Zachory K. and {Dittmann}, Jason A. and {West}, Andrew A.},
        title = "{The Rotation and Galactic Kinematics of Mid M Dwarfs in the Solar Neighborhood}",
      journal = {\apj},
         year = 2016,
        month = apr,
       volume = {821},
       number = {2},
          eid = {93},
        pages = {93},
          doi = {10.3847/0004-637X/821/2/93},
archivePrefix = {arXiv},
       eprint = {1511.00957},
 primaryClass = {astro-ph.SR},
       adsurl = {https://ui.adsabs.harvard.edu/abs/2016ApJ...821...93N}
}

@ARTICLE{Feinstein...2024AJ....168...60F,
       author = {{Feinstein}, Adina D. and {Seligman}, Darryl Z. and {France}, Kevin and {Gagn{\'e}}, Jonathan and {Kowalski}, Adam},
        title = "{Evolution of Flare Activity in GKM Stars Younger Than 300 Myr over Five Years of TESS Observations}",
      journal = {\aj},
         year = 2024,
        month = aug,
       volume = {168},
       number = {2},
          eid = {60},
        pages = {60},
          doi = {10.3847/1538-3881/ad4edf},
archivePrefix = {arXiv},
       eprint = {2405.00850},
 primaryClass = {astro-ph.SR},
       adsurl = {https://ui.adsabs.harvard.edu/abs/2024AJ....168...60F}
}

@ARTICLE{2023ApJ...954L..50E,
       author = {{Engle}, Scott G. and {Guinan}, Edward F.},
        title = "{Living with a Red Dwarf: The Rotation-Age Relationships of M Dwarfs}",
      journal = {\apjl},
         year = 2023,
        month = sep,
       volume = {954},
       number = {2},
          eid = {L50},
        pages = {L50},
          doi = {10.3847/2041-8213/acf472},
archivePrefix = {arXiv},
       eprint = {2307.01136},
 primaryClass = {astro-ph.SR},
       adsurl = {https://ui.adsabs.harvard.edu/abs/2023ApJ...954L..50E}
}

@misc{engle2023livingreddwarfrotationage,
      title={Living With a Red Dwarf: The Rotation-Age Relationship of {M} Dwarfs}, 
      author={Scott G. Engle and Edward F. Guinan},
      year={2023},
      eprint={2307.01136},
      archivePrefix={arXiv},
      primaryClass={astro-ph.SR},
      url={https://arxiv.org/abs/2307.01136}, 
}

@article{Pass_2022,
   title={Constraints on the Spindown of Fully Convective {M} Dwarfs Using Wide Field Binaries},
   volume={936},
   ISSN={1538-4357},
   url={http://dx.doi.org/10.3847/1538-4357/ac7da8},
   DOI={10.3847/1538-4357/ac7da8},
   number={2},
   journal={The Astrophysical Journal},
   publisher={American Astronomical Society},
   author={Pass, Emily K. and Charbonneau, David and Irwin, Jonathan M. and Winters, Jennifer G.},
   year={2022},
   month=sep, pages={109} }

@ARTICLE{Gossage2025,
       author = {{Gossage}, Seth and {Kiman}, Rocio and {Monsch}, Kristina and {Medina}, Amber A. and {Drake}, Jeremy J. and {Garraffo}, Cecilia and {Lu}, Yuxi and {Wing}, Joshua D. and {Wright}, Nicholas J.},
        title = "{On Convective Turnover Times and Dynamos in Low-mass Stars}",
      journal = {\apj},
         year = 2025,
       volume = {988},
          eid = {102},
        pages = {102},
          doi = {10.3847/1538-4357/adde4d},
archivePrefix = {arXiv},
       eprint = {2410.20000},
 primaryClass = {astro-ph.SR},
       adsurl = {https://ui.adsabs.harvard.edu/abs/2025ApJ...988..102G}
}

@ARTICLE{Skumanich1972,
       author = {{Skumanich}, A.},
        title = "{Time Scales for Ca II Emission Decay, Rotational Braking, and Lithium Depletion}",
      journal = {\apj},
         year = 1972,
       volume = {171},
        pages = {565},
          doi = {10.1086/151310}
}

@ARTICLE{Barnes2007,
       author = {{Barnes}, Sydney A.},
        title = "{Ages for Illustrative Field Stars Using Gyrochronology: Viability, Limitations, and Errors}",
      journal = {\apj},
         year = 2007,
       volume = {669},
       number = {2},
        pages = {1167--1189},
          doi = {10.1086/519295},
archivePrefix = {arXiv},
       eprint = {0704.3068},
 primaryClass = {astro-ph}
}

@ARTICLE{Angus_2015,
   title={Calibrating gyrochronology using {Kepler} asteroseismic targets},
   volume={450},
   ISSN={0035-8711},
   url={http://dx.doi.org/10.1093/mnras/stv423},
   DOI={10.1093/mnras/stv423},
   number={2},
   journal={Monthly Notices of the Royal Astronomical Society},
   publisher={Oxford University Press (OUP)},
   author={Angus, Ruth and Aigrain, Suzanne and Foreman-Mackey, Daniel and McQuillan, Amy},
   year={2015},
   month=Apr, pages={1787–1798} }

@ARTICLE{Angus_2019,
   title={Toward Precise Stellar Ages: Combining Isochrone Fitting with Empirical Gyrochronology},
   volume={158},
   ISSN={1538-3881},
   url={http://dx.doi.org/10.3847/1538-3881/ab3c53},
   DOI={10.3847/1538-3881/ab3c53},
   number={5},
   journal={The Astronomical Journal},
   publisher={American Astronomical Society},
   author={Angus, Ruth and Morton, Timothy D. and Foreman-Mackey, Daniel and van Saders, Jennifer and Curtis, Jason and Kane, Stephen R. and Bedell, Megan and Kiman, Rocio and Hogg, David W. and Brewer, John},
   year={2019},
   month=Oct, pages={173} }

@ARTICLE{McQuillan_2013,
   title={Measuring the rotation period distribution of field {M} dwarfs with {Kepler}},
   volume={432},
   ISSN={1365-2966},
   url={http://dx.doi.org/10.1093/mnras/stt536},
   DOI={10.1093/mnras/stt536},
   number={2},
   journal={Monthly Notices of the Royal Astronomical Society},
   publisher={Oxford University Press (OUP)},
   author={McQuillan, A. and Aigrain, S. and Mazeh, T.},
   year={2013},
   month=Apr, pages={1203–1216} }

@ARTICLE{Kounkel_gyro_2022AJ....164..137K,
       author = {{Kounkel}, Marina and {Stassun}, Keivan G. and {Bouma}, Luke G. and {Covey}, Kevin and {Hillenbrand}, Lynne A. and {Curtis}, Jason Lee},
        title = "{Untangling the Galaxy. IV. Empirical Constraints on Angular Momentum Evolution and Gyrochronology for Young Stars in the Field}",
      journal = {\aj},
         year = 2022,
        month = oct,
       volume = {164},
       number = {4},
          eid = {137},
        pages = {137},
          doi = {10.3847/1538-3881/ac866d},
archivePrefix = {arXiv},
       eprint = {2206.13545},
 primaryClass = {astro-ph.SR},
       adsurl = {https://ui.adsabs.harvard.edu/abs/2022AJ....164..137K}
}

@ARTICLE{Laughlin_endofMS_1997ApJ...482..420L,
       author = {{Laughlin}, Gregory and {Bodenheimer}, Peter and {Adams}, Fred C.},
        title = "{The End of the Main Sequence}",
      journal = {\apj},
         year = 1997,
        month = jun,
       volume = {482},
       number = {1},
        pages = {420-432},
          doi = {10.1086/304125},
       adsurl = {https://ui.adsabs.harvard.edu/abs/1997ApJ...482..420L}
}

@ARTICLE{Jao...2018ApJ...861L..11J,
       author = {{Jao}, Wei-Chun and {Henry}, Todd J. and {Gies}, Douglas R. and {Hambly}, Nigel C.},
        title = "{A Gap in the Lower Main Sequence Revealed by Gaia Data Release 2}",
      journal = {\apjl},
         year = 2018,
        month = jul,
       volume = {861},
       number = {1},
          eid = {L11},
        pages = {L11},
          doi = {10.3847/2041-8213/aacdf6},
archivePrefix = {arXiv},
       eprint = {1806.07792},
 primaryClass = {astro-ph.SR},
       adsurl = {https://ui.adsabs.harvard.edu/abs/2018ApJ...861L..11J}
}

@ARTICLE{Popinchalk_2021,
   title={Evaluating Rotation Periods of {M} Dwarfs across the Ages},
   volume={916},
   ISSN={1538-4357},
   url={http://dx.doi.org/10.3847/1538-4357/ac0444},
   DOI={10.3847/1538-4357/ac0444},
   number={2},
   journal={The Astrophysical Journal},
   publisher={American Astronomical Society},
   author={Popinchalk, Mark and Faherty, Jacqueline K. and Kiman, Rocio and Gagné, Jonathan and Curtis, Jason L. and Angus, Ruth and Cruz, Kelle L. and Rice, Emily L.},
   year={2021},
   month=Jul,
   pages={77} }

@ARTICLE{Adam_optimizer_2014arXiv1412.6980K,
       author = {{Kingma}, Diederik P. and {Ba}, Jimmy},
        title = "{Adam: A Method for Stochastic Optimization}",
      journal = {arXiv e-prints},
         year = 2014,
        month = dec,
          eid = {arXiv:1412.6980},
        pages = {arXiv:1412.6980},
          doi = {10.48550/arXiv.1412.6980},
archivePrefix = {arXiv},
       eprint = {1412.6980},
 primaryClass = {cs.LG},
       adsurl = {https://ui.adsabs.harvard.edu/abs/2014arXiv1412.6980K}
}

@ARTICLE{Walkowicz...Kepler_hosts...2013MNRAS.436.1883W,
       author = {{Walkowicz}, Lucianne M. and {Basri}, Gibor S.},
        title = "{Rotation periods, variability properties and ages for Kepler exoplanet candidate host stars}",
      journal = {\mnras},
         year = 2013,
        month = dec,
       volume = {436},
       number = {2},
        pages = {1883-1895},
          doi = {10.1093/mnras/stt1700},
archivePrefix = {arXiv},
       eprint = {1309.2159},
 primaryClass = {astro-ph.SR},
       adsurl = {https://ui.adsabs.harvard.edu/abs/2013MNRAS.436.1883W}
}

@ARTICLE{shan2024,
       author = {{Shan}, Y. and {Revilla}, D. and {Skrzypinski}, S.~L. and {Dreizler}, S. and {B{\'e}jar}, V.~J.~S. and {Caballero}, J.~A. and {Cardona Guill{\'e}n}, C. and {Cifuentes}, C. and {Fuhrmeister}, B. and {Reiners}, A. and {Vanaverbeke}, S. and {Ribas}, I. and {Quirrenbach}, A. and {Amado}, P.~J. and {Aceituno}, F.~J. and {Casanova}, V. and {Cort{\'e}s-Contreras}, M. and {Dubois}, F. and {Gorrini}, P. and {Henning}, Th. and {Herrero}, E. and {Jeffers}, S.~V. and {Kemmer}, J. and {Lalitha}, S. and {Lodieu}, N. and {Logie}, L. and {L{\'o}pez Gonz{\'a}lez}, M.~J. and {Mart{\'\i}n-Ruiz}, S. and {Montes}, D. and {Morales}, J.~C. and {Nagel}, E. and {Pall{\'e}}, E. and {Perdelwitz}, V. and {P{\'e}rez-Torres}, M. and {Pollacco}, D. and {Rau}, S. and {Rodr{\'\i}guez-L{\'o}pez}, C. and {Rodr{\'\i}guez}, E. and {Sch{\"o}fer}, P. and {Seifert}, W. and {Sota}, A. and {Zapatero Osorio}, M.~R. and {Zechmeister}, M.},
        title = "{CARMENES input catalog of M dwarfs. VII. New rotation periods for the survey stars and their correlations with stellar activity}",
      journal = {\aap},
         year = 2024,
        month = apr,
       volume = {684},
          eid = {A9},
        pages = {A9},
          doi = {10.1051/0004-6361/202346794},
archivePrefix = {arXiv},
       eprint = {2401.09550},
 primaryClass = {astro-ph.SR},
       adsurl = {https://ui.adsabs.harvard.edu/abs/2024A&A...684A...9S}
}

@article{Irwin_2011,
doi = {10.1088/0004-637X/727/1/56},
url = {https://doi.org/10.1088/0004-637X/727/1/56},
year = {2011},
month = {jan},
publisher = {The American Astronomical Society},
volume = {727},
number = {1},
pages = {56},
author = {Irwin, Jonathan and Berta, Zachory K. and Burke, Christopher J. and Charbonneau, David and Nutzman, Philip and West, Andrew A. and Falco, Emilio E.},
title = {ON THE ANGULAR MOMENTUM EVOLUTION OF FULLY CONVECTIVE STARS: ROTATION PERIODS FOR FIELD {M}-DWARFS FROM THE {MEarth} TRANSIT SURVEY},
journal = {The Astrophysical Journal}
}

@ARTICLE{Curtis_2020,
doi = {10.3847/1538-4357/abbf58},
url = {https://doi.org/10.3847/1538-4357/abbf58},
year = {2020},
month = {nov},
publisher = {The American Astronomical Society},
volume = {904},
number = {2},
pages = {140},
author = {Curtis, Jason Lee and Agüeros, Marcel A. and Matt, Sean P. and Covey, Kevin R. and Douglas, Stephanie T. and Angus, Ruth and Saar, Steven H. and Cody, Ann Marie and Vanderburg, Andrew and Law, Nicholas M. and Kraus, Adam L. and Latham, David W. and Baranec, Christoph and Riddle, Reed and Ziegler, Carl and Lund, Mikkel N. and Torres, Guillermo and Meibom, Søren and Aguirre, Victor Silva and Wright, Jason T.},
title = {When Do Stalled Stars Resume Spinning Down? {A}dvancing Gyrochronology with {Ruprecht} 147},
journal = {The Astrophysical Journal}
}

@ARTICLE{Lu...abruptchangespindown...2024NatAs...8..223L,
       author = {Lu, Yuxi Lucy and {See}, Victor and {Amard}, Louis and {Angus}, Ruth and {Matt}, Sean P.},
        title = "{An abrupt change in the stellar spin-down law at the fully convective boundary}",
      journal = {Nature Astronomy},
         year = 2024,
        month = feb,
       volume = {8},
        pages = {223-229},
          doi = {10.1038/s41550-023-02126-2},
archivePrefix = {arXiv},
       eprint = {2306.09119},
 primaryClass = {astro-ph.SR},
       adsurl = {https://ui.adsabs.harvard.edu/abs/2024NatAs...8..223L}
}

@ARTICLE{Mann_2019,
   title={How to Constrain Your {M} Dwarf. {II}. {T}he Mass–Luminosity–Metallicity Relation from 0.075 to 0.70 Solar Masses},
   volume={871},
   ISSN={1538-4357},
   url={http://dx.doi.org/10.3847/1538-4357/aaf3bc},
   DOI={10.3847/1538-4357/aaf3bc},
   number={1},
   journal={The Astrophysical Journal},
   publisher={American Astronomical Society},
   author={Mann, Andrew W. and Dupuy, Trent and Kraus, Adam L. and Gaidos, Eric and Ansdell, Megan and Ireland, Michael and Rizzuto, Aaron C. and Hung, Chao-Ling and Dittmann, Jason and Factor, Samuel and Feiden, Gregory and Martinez, Raquel A. and Ruíz-Rodríguez, Dary and Chia Thao, Pa},
   year={2019},
   month=Jan, pages={63} }

@ARTICLE{El_Badry_2021,
   title={A million binaries from \textit{{Gaia}} {eDR3}: sample selection and validation of \textit{{Gaia}} parallax uncertainties},
   volume={506},
   ISSN={1365-2966},
   url={http://dx.doi.org/10.1093/mnras/stab323},
   DOI={10.1093/mnras/stab323},
   number={2},
   journal={Monthly Notices of the Royal Astronomical Society},
   publisher={Oxford University Press (OUP)},
   author={El-Badry, Kareem and Rix, Hans-Walter and Heintz, Tyler M},
   year={2021},
   month=Feb, pages={2269–2295} }

@ARTICLE{Douglas_K2_Praesepe_2017ApJ...842...83D,
       author = {{Douglas}, S.~T. and {Ag{\"u}eros}, M.~A. and {Covey}, K.~R. and {Kraus}, A.},
        title = "{Poking the Beehive from Space: K2 Rotation Periods for Praesepe}",
      journal = {\apj},
         year = 2017,
        month = jun,
       volume = {842},
       number = {2},
          eid = {83},
        pages = {83},
          doi = {10.3847/1538-4357/aa6e52},
archivePrefix = {arXiv},
       eprint = {1704.04507},
 primaryClass = {astro-ph.SR},
       adsurl = {https://scixplorer.org/abs/2017ApJ...842...83D}
}

@ARTICLE{Rebull_K2_Praesepe_2017ApJ...839...92R,
       author = {{Rebull}, L.~M. and {Stauffer}, J.~R. and {Hillenbrand}, L.~A. and {Cody}, A.~M. and {Bouvier}, J. and {Soderblom}, D.~R. and {Pinsonneault}, M. and {Hebb}, L.},
        title = "{Rotation of Late-type Stars in Praesepe with K2}",
      journal = {\apj},
         year = 2017,
        month = apr,
       volume = {839},
       number = {2},
          eid = {92},
        pages = {92},
          doi = {10.3847/1538-4357/aa6aa4},
archivePrefix = {arXiv},
       eprint = {1703.07031},
 primaryClass = {astro-ph.SR},
       adsurl = {https://scixplorer.org/abs/2017ApJ...839...92R}
}

@ARTICLE{Gaidos_TIMETABLE_2023MNRAS.520.5283G,
       author = {{Gaidos}, Eric and {Claytor}, Zachary and {Dungee}, Ryan and {Ali}, Aleezah and {Feiden}, Gregory A.},
        title = "{The TIME Table: rotation and ages of cool exoplanet host stars}",
      journal = {\mnras},
         year = 2023,
        month = apr,
       volume = {520},
       number = {4},
        pages = {5283-5304},
          doi = {10.1093/mnras/stad343},
archivePrefix = {arXiv},
       eprint = {2301.12109},
 primaryClass = {astro-ph.EP},
       adsurl = {https://scixplorer.org/abs/2023MNRAS.520.5283G}
}

@ARTICLE{Dungee_M67_2022ApJ...938..118D,
       author = {{Dungee}, Ryan and {van Saders}, Jennifer and {Gaidos}, Eric and {Chun}, Mark and {Garc{\'\i}a}, Rafael A. and {Magnier}, Eugene A. and {Mathur}, Savita and {Santos}, {\^A}ngela R.~G.},
        title = "{A 4 Gyr M-dwarf Gyrochrone from CFHT/MegaPrime Monitoring of the Open Cluster M67}",
      journal = {\apj},
         year = 2022,
        month = oct,
       volume = {938},
       number = {2},
          eid = {118},
        pages = {118},
          doi = {10.3847/1538-4357/ac90be},
archivePrefix = {arXiv},
       eprint = {2211.01377},
 primaryClass = {astro-ph.SR},
       adsurl = {https://scixplorer.org/abs/2022ApJ...938..118D}
}

@ARTICLE{Lu_slowrotators_2026arXiv261027112L,
       author = {{Lu}, Yuxi and {Pinsonneault}, Marc H. and {Fern{\'a}ndez-Trincado}, Jos{\'e} G. and {Lane}, Richard R. and {Roman-Lopes}, Alexandre and {Stassun}, Keivan G. and {Pass}, Emily K. and {Stringfellow}, Guy S.},
        title = "{Slowly Rotating Fully Convective Stars at $\lesssim$ 1 Gyr: Evidence from the Hyades and Praesepe}",
      journal = {arXiv e-prints},
         year = 2026,
        month = oct,
          eid = {arXiv:2610.27112},
        pages = {arXiv:2610.27112},
          doi = {10.48550/arXiv.2610.27112},
archivePrefix = {arXiv},
       eprint = {2610.27112},
 primaryClass = {astro-ph.SR},
       adsurl = {https://scixplorer.org/abs/2026arXiv261027112L}
}

@ARTICLE{Douglas_K2_Hyades_2016ApJ...822...47D,
       author = {{Douglas}, S.~T. and {Ag{\"u}eros}, M.~A. and {Covey}, K.~R. and {Cargile}, P.~A. and {Barclay}, T. and {Cody}, A. and {Howell}, S.~B. and {Kopytova}, T.},
        title = "{K2 Rotation Periods for Low-mass Hyads and the Implications for Gyrochronology}",
      journal = {\apj},
         year = 2016,
        month = may,
       volume = {822},
       number = {1},
          eid = {47},
        pages = {47},
          doi = {10.3847/0004-637X/822/1/47},
archivePrefix = {arXiv},
       eprint = {1603.00419},
 primaryClass = {astro-ph.SR},
       adsurl = {https://scixplorer.org/abs/2016ApJ...822...47D}
}

@ARTICLE{GaiaDR3,
       author = {{Gaia Collaboration} and {Vallenari}, A. and {Brown}, A.~G.~A. and {Prusti}, T. and {de Bruijne}, J.~H.~J. and {Arenou}, F. and {Babusiaux}, C. and {Biermann}, M. and {Creevey}, O.~L. and {Ducourant}, C. and others},
        title = "{Gaia Data Release 3: Summary of the content and survey properties}",
      journal = {\aap},
         year = 2023,
       volume = {674},
        pages = {A1},
          doi = {10.1051/0004-6361/202243940},
archivePrefix = {arXiv},
       eprint = {2208.00211},
 primaryClass = {astro-ph.GA}
}

@ARTICLE{Skrutskie2006,
       author = {{Skrutskie}, M.~F. and {Cutri}, R.~M. and {Stiening}, R. and {Weinberg}, M.~D. and {Schneider}, S. and {Carpenter}, J.~M. and {Beichman}, C. and {Capps}, R. and {Chester}, T. and {Elias}, J. and others},
        title = "{The Two Micron All Sky Survey (2MASS)}",
      journal = {\aj},
         year = 2006,
       volume = {131},
        pages = {1163--1183},
          doi = {10.1086/498708}
}

@ARTICLE{Wright_2011,
   title={THE STELLAR-ACTIVITY-ROTATION RELATIONSHIP AND THE EVOLUTION OF STELLAR DYNAMOS},
   volume={743},
   ISSN={1538-4357},
   url={http://dx.doi.org/10.1088/0004-637X/743/1/48},
   DOI={10.1088/0004-637x/743/1/48},
   number={1},
   journal={The Astrophysical Journal},
   publisher={American Astronomical Society},
   author={Wright, Nicholas J. and Drake, Jeremy J. and Mamajek, Eric E. and Henry, Gregory W.},
   year={2011},
   month=Nov, pages={48} }

@ARTICLE{Wright_2018,
   title={The stellar rotation–activity relationship in fully convective {M} dwarfs},
   volume={479},
   ISSN={1365-2966},
   url={http://dx.doi.org/10.1093/mnras/sty1670},
   DOI={10.1093/mnras/sty1670},
   number={2},
   journal={Monthly Notices of the Royal Astronomical Society},
   publisher={Oxford University Press (OUP)},
   author={Wright, Nicholas J and Newton, Elisabeth R and Williams, Peter K G and Drake, Jeremy J and Yadav, Rakesh K},
   year={2018},
   month=Jun, pages={2351–2360} }

@article{Spada_2020,
   title={Competing effect of wind braking and interior coupling in the rotational evolution of solar-like stars},
   volume={636},
   ISSN={1432-0746},
   url={http://dx.doi.org/10.1051/0004-6361/201936384},
   DOI={10.1051/0004-6361/201936384},
   journal={Astronomy \& Astrophysics},
   publisher={EDP Sciences},
   author={Spada, F. and Lanzafame, A. C.},
   year={2020},
   month=Apr, pages={A76} }

@article{Garraffo_2018,
doi = {10.3847/1538-4357/aace5d},
url = {https://doi.org/10.3847/1538-4357/aace5d},
year = {2018},
month = {jul},
publisher = {The American Astronomical Society},
volume = {862},
number = {1},
pages = {90},
author = {Garraffo, C. and Drake, J. J. and Dotter, A. and Choi, J. and Burke, D. J. and Moschou, S. P. and Alvarado-Gómez, J. D. and Kashyap, V. L. and Cohen, O.},
title = {The Revolution Revolution: Magnetic Morphology Driven Spin-down∗},
journal = {The Astrophysical Journal}
}

@article{Baraffe_2015,
   title={New evolutionary models for pre-main sequence and main sequence low-mass stars down to the hydrogen-burning limit},
   volume={577},
   ISSN={1432-0746},
   url={http://dx.doi.org/10.1051/0004-6361/201425481},
   DOI={10.1051/0004-6361/201425481},
   journal={Astronomy \& Astrophysics},
   publisher={EDP Sciences},
   author={Baraffe, Isabelle and Homeier, Derek and Allard, France and Chabrier, Gilles},
   year={2015},
   month=Apr, pages={A42} }

@ARTICLE{Bailer_Jones_2021,
   title={Estimating Distances from Parallaxes. {V}. {G}eometric and Photogeometric Distances to 1.47 Billion Stars in {Gaia Early Data Release} 3},
   volume={161},
   ISSN={1538-3881},
   url={http://dx.doi.org/10.3847/1538-3881/abd806},
   DOI={10.3847/1538-3881/abd806},
   number={3},
   journal={The Astronomical Journal},
   publisher={American Astronomical Society},
   author={Bailer-Jones, C. A. L. and Rybizki, J. and Fouesneau, M. and Demleitner, M. and Andrae, R.},
   year={2021},
   month=Feb, pages={147} }

@ARTICLE{Wenger_2000,
   title={The {SIMBAD} astronomical database: The {CDS} reference database for astronomical objects},
   volume={143},
   ISSN={1286-4846},
   url={http://dx.doi.org/10.1051/aas:2000332},
   DOI={10.1051/aas:2000332},
   number={1},
   journal={Astronomy and Astrophysics Supplement Series},
   publisher={EDP Sciences},
   author={Wenger, M. and Ochsenbein, F. and Egret, D. and Dubois, P. and Bonnarel, F. and Borde, S. and Genova, F. and Jasniewicz, G. and Laloë, S. and Lesteven, S. and Monier, R.},
   year={2000},
   month=Apr, pages={9–22} }

@ARTICLE{2007AcA....57..149K,
       author = {{Kiraga}, M. and {Stepien}, K.},
        title = "{Age-Rotation-Activity Relations for M Dwarf Stars}",
      journal = {\actaa},
         year = 2007,
        month = jun,
       volume = {57},
        pages = {149-172},
          doi = {10.48550/arXiv.0707.2577},
archivePrefix = {arXiv},
       eprint = {0707.2577},
 primaryClass = {astro-ph},
       adsurl = {https://ui.adsabs.harvard.edu/abs/2007AcA....57..149K}
}

@ARTICLE{Chiti2024,
   title={Rotation at the Fully Convective Boundary: Insights from Wide {WD} + {MS} Binary Systems},
   volume={977},
   ISSN={1538-4357},
   url={http://dx.doi.org/10.3847/1538-4357/ad856c},
   DOI={10.3847/1538-4357/ad856c},
   number={1},
   journal={The Astrophysical Journal},
   publisher={American Astronomical Society},
   author={Chiti, Federica and van Saders, Jennifer L. and Heintz, Tyler M. and Hermes, J. J. and Ong 王, J. M. Joel {\relax 加冕} and Hey, Daniel R. and Ramirez-Weinhouse, Michele M. and Dugas, Alison},
   year={2024},
   month=Nov, pages={15} }

@article{Wang_2019,
doi = {10.3847/1538-4357/ab1c61},
url = {https://doi.org/10.3847/1538-4357/ab1c61},
year = {2019},
month = {jun},
publisher = {The American Astronomical Society},
volume = {877},
number = {2},
pages = {116},
author = {Wang, Shu and Chen, Xiaodian},
title = {The Optical to Mid-infrared Extinction Law Based on the {APOGEE}, {Gaia} {DR2}, {Pan-STARRS1}, {SDSS}, {APASS}, {2MASS}, and {WISE} Surveys},
journal = {The Astrophysical Journal}
}

@article{Gagn__2018,
   title={{BANYAN}. {XI}. {T}he {BANYAN} Σ Multivariate {Bayesian} Algorithm to Identify Members of Young Associations with 150 pc},
   volume={856},
   ISSN={1538-4357},
   url={http://dx.doi.org/10.3847/1538-4357/aaae09},
   DOI={10.3847/1538-4357/aaae09},
   number={1},
   journal={The Astrophysical Journal},
   publisher={American Astronomical Society},
   author={Gagné, Jonathan and Mamajek, Eric E. and Malo, Lison and Riedel, Adric and Rodriguez, David and Lafrenière, David and Faherty, Jacqueline K. and Roy-Loubier, Olivier and Pueyo, Laurent and Robin, Annie C. and Doyon, René},
   year={2018},
   month=Mar, pages={23} }

@article{Soderblom_2010,
   title={The Ages of Stars},
   volume={48},
   ISSN={1545-4282},
   url={http://dx.doi.org/10.1146/annurev-astro-081309-130806},
   DOI={10.1146/annurev-astro-081309-130806},
   number={1},
   journal={Annual Review of Astronomy and Astrophysics},
   publisher={Annual Reviews},
   author={Soderblom, David R.},
   year={2010},
   month=Aug, pages={581–629} }

@article{Dressing_2015,
doi = {10.1088/0004-637X/807/1/45},
url = {https://doi.org/10.1088/0004-637X/807/1/45},
year = {2015},
month = {jun},
publisher = {The American Astronomical Society},
volume = {807},
number = {1},
pages = {45},
author = {Dressing, Courtney D. and Charbonneau, David},
title = {THE OCCURRENCE OF POTENTIALLY HABITABLE PLANETS ORBITING {M} DWARFS ESTIMATED FROM THE FULL {KEPLER} DATASET AND AN EMPIRICAL MEASUREMENT OF THE DETECTION SENSITIVITY},
journal = {The Astrophysical Journal}
}

@ARTICLE{Gillis_2026,
       author = {{Gillis}, Erik Diego and {Cloutier}, Ryan and {Pass}, Emily K.},
        title = "{TESS Planet Occurrence Rates Reveal the Disappearance of the Radius Valley around Mid-to-late M Dwarfs}",
      journal = {\aj},
         year = 2026,
        month = may,
       volume = {171},
       number = {5},
          eid = {317},
        pages = {317},
          doi = {10.3847/1538-3881/ae5810},
archivePrefix = {arXiv},
       eprint = {2602.23364},
 primaryClass = {astro-ph.EP},
       adsurl = {https://ui.adsabs.harvard.edu/abs/2026AJ....171..317G}
}

@article{Lu_2024,
doi = {10.3847/1538-3881/ad28b9},
url = {https://doi.org/10.3847/1538-3881/ad28b9},
year = {2024},
month = {mar},
publisher = {The American Astronomical Society},
volume = {167},
number = {4},
pages = {159},
author = {Lu, Yuxi(Lucy) and Angus, Ruth and Foreman-Mackey, Daniel and Hattori, Soichiro},
title = {In This Day and Age: An Empirical Gyrochronology Relation for Partially and Fully Convective Single Field Stars},
journal = {The Astronomical Journal}
}

@ARTICLE{HenryJao2024,
  author  = {{Henry}, T.~J. and {Jao}, W.-C.},
  title   = "{The Character of M Dwarfs}",
  journal = {\araa},
  year    = {2024},
  volume  = {62},
  pages   = {593--633},
  doi     = {10.1146/annurev-astro-052722-102740}
}

@ARTICLE{2022ApJ...940..145J,
       author = {{Jao}, Wei-Chun and {Couperus}, Andrew A. and {Vrijmoet}, Eliot H. and {Wright}, Nicholas J. and {Henry}, Todd J.},
        title = "{Estimating the Convective Turnover Time}",
      journal = {\apj},
         year = 2022,
        month = dec,
       volume = {940},
       number = {2},
          eid = {145},
        pages = {145},
          doi = {10.3847/1538-4357/ac9cd8},
archivePrefix = {arXiv},
       eprint = {2210.11329},
 primaryClass = {astro-ph.SR},
       adsurl = {https://ui.adsabs.harvard.edu/abs/2022ApJ...940..145J}
}

@misc{smith2018superconvergencefasttrainingneural,
      title={Super-Convergence: Very Fast Training of Neural Networks Using Large Learning Rates}, 
      author={Leslie N. Smith and Nicholay Topin},
      year={2018},
      eprint={1708.07120},
      archivePrefix={arXiv},
      primaryClass={cs.LG},
      url={https://arxiv.org/abs/1708.07120}, 
}

@article{Bochanski_2010,
   title={THE LUMINOSITY AND MASS FUNCTIONS OF LOW-MASS STARS IN THE GALACTIC DISK. {II}. {T}HE FIELD},
   volume={139},
   ISSN={1538-3881},
   url={http://dx.doi.org/10.1088/0004-6256/139/6/2679},
   DOI={10.1088/0004-6256/139/6/2679},
   number={6},
   journal={The Astronomical Journal},
   publisher={American Astronomical Society},
   author={Bochanski, John J. and Hawley, Suzanne L. and Covey, Kevin R. and West, Andrew A. and Reid, I. Neill and Golimowski, David A. and Ivezić, Željko},
   year={2010},
   month=May, pages={2679–2699} }

@article{Nutzman_2008,
   title={Design Considerations for a Ground-Based Transit Search for Habitable Planets Orbiting {M} Dwarfs},
   volume={120},
   ISSN={1538-3873},
   url={http://dx.doi.org/10.1086/533420},
   DOI={10.1086/533420},
   number={865},
   journal={Publications of the Astronomical Society of the Pacific},
   publisher={IOP Publishing},
   author={Nutzman, Philip and Charbonneau, David},
   year={2008},
   month=Mar, pages={317–327} }

@inbook{Bouvier_2014,
   title={Angular Momentum Evolution of Young Low-Mass Stars and Brown Dwarfs: Observations and Theory},
   ISBN={9780816531240},
   url={http://dx.doi.org/10.2458/azu_uapress_9780816531240-ch019},
   DOI={10.2458/azu_uapress_9780816531240-ch019},
   booktitle={Protostars and Planets VI},
   publisher={University of Arizona Press},
   author={Bouvier, J. and Matt, S. P. and Mohanty, S. and Scholz, A. and Stassun, K. G. and Zanni, C.},
   year={2014} }

@article{Belokurov_2020,
   title={Unresolved stellar companions with \textit{{Gaia}} {DR2} astrometry},
   volume={496},
   ISSN={1365-2966},
   url={http://dx.doi.org/10.1093/mnras/staa1522},
   DOI={10.1093/mnras/staa1522},
   number={2},
   journal={Monthly Notices of the Royal Astronomical Society},
   publisher={Oxford University Press (OUP)},
   author={Belokurov, Vasily and Penoyre, Zephyr and Oh, Semyeong and Iorio, Giuliano and Hodgkin, Simon and Evans, N Wyn and Everall, Andrew and Koposov, Sergey E and Tout, Christopher A and Izzard, Robert and Clarke, Cathie J and Brown, Anthony G A},
   year={2020},
   month=Jun,
   pages={1922–1940} }

@article{Simonian_2019,
   title={Rapid Rotation in the {Kepler} Field: Not a Single Star Phenomenon},
   volume={871},
   ISSN={1538-4357},
   url={http://dx.doi.org/10.3847/1538-4357/aaf97c},
   DOI={10.3847/1538-4357/aaf97c},
   number={2},
   journal={The Astrophysical Journal},
   publisher={American Astronomical Society},
   author={Simonian, Gregory V. A. and Pinsonneault, Marc H. and Terndrup, Donald M.},
   year={2019},
   month=Jan, pages={174} }

@article{Penoyre_2022,
   title={Astrometric identification of nearby binary stars – {I}. {P}redicted astrometric signals},
   volume={513},
   ISSN={1365-2966},
   url={http://dx.doi.org/10.1093/mnras/stac959},
   DOI={10.1093/mnras/stac959},
   number={2},
   journal={Monthly Notices of the Royal Astronomical Society},
   publisher={Oxford University Press (OUP)},
   author={Penoyre, Zephyr and Belokurov, Vasily and Evans, N Wyn},
   year={2022},
   month=Apr, pages={2437–2456} }

@ARTICLE{2025AJ....169...29S,
       author = {{Sullivan}, Kendall and {Kraus}, Adam L. and {Berger}, Travis A. and {Huber}, Daniel},
        title = "{Quantifying the Contamination from nearby Stellar Companions in Gaia DR3 Photometry}",
      journal = {\aj},
         year = 2025,
        month = jan,
       volume = {169},
       number = {1},
          eid = {29},
        pages = {29},
          doi = {10.3847/1538-3881/ad9330},
archivePrefix = {arXiv},
       eprint = {2411.04196},
 primaryClass = {astro-ph.IM},
       adsurl = {https://ui.adsabs.harvard.edu/abs/2025AJ....169...29S}
}

@software{astropy_21262391,
  author       = {Astropy Collaboration},
  title        = {Astropy},
  month        = jul,
  year         = 2026,
  publisher    = {Zenodo},
  version      = {v8.0.1},
  doi          = {10.5281/zenodo.21262391},
  url          = {https://doi.org/10.5281/zenodo.21262391},
}

@article{astropy:2013,
  adsurl        = {http://adsabs.harvard.edu/abs/2013A\%26A...558A..33A},
  archiveprefix = {arXiv},
  author        = {{Astropy Collaboration} and {Robitaille}, T.~P. and {Tollerud}, E.~J. and {Greenfield}, P. and {Droettboom}, M. and {Bray}, E. and {Aldcroft}, T. and {Davis}, M. and {Ginsburg}, A. and {Price-Whelan}, A.~M. and {Kerzendorf}, W.~E. and {Conley}, A. and {Crighton}, N. and {Barbary}, K. and {Muna}, D. and {Ferguson}, H. and {Grollier}, F. and {Parikh}, M.~M. and {Nair}, P.~H. and {Unther}, H.~M. and {Deil}, C. and {Woillez}, J. and {Conseil}, S. and {Kramer}, R. and {Turner}, J.~E.~H. and {Singer}, L. and {Fox}, R. and {Weaver}, B.~A. and {Zabalza}, V. and {Edwards}, Z.~I. and {Azalee Bostroem}, K. and {Burke}, D.~J. and {Casey}, A.~R. and {Crawford}, S.~M. and {Dencheva}, N. and {Ely}, J. and {Jenness}, T. and {Labrie}, K. and {Lim}, P.~L. and {Pierfederici}, F. and {Pontzen}, A. and {Ptak}, A. and {Refsdal}, B. and {Servillat}, M. and {Streicher}, O.},
  doi           = {10.1051/0004-6361/201322068},
  eid           = {A33},
  eprint        = {1307.6212},
  journal       = {\aap},
  month         = oct,
  pages         = {A33},
  primaryclass  = {astro-ph.IM},
  title         = {{Astropy: A community Python package for astronomy}},
  volume        = 558,
  year          = 2013
}

@article{astropy:2018,
  author        = {{Astropy Collaboration} and {Price-Whelan}, A.~M. and {Sip{\H{o}}cz}, B.~M. and {G{\"u}nther}, H.~M. and {Lim}, P.~L. and {Crawford}, S.~M. and {Conseil}, S. and {Shupe}, D.~L. and {Craig}, M.~W. and {Dencheva}, N. and {Ginsburg}, A. and {Vand erPlas}, J.~T. and {Bradley}, L.~D. and {P{\'e}rez-Su{\'a}rez}, D. and {de Val-Borro}, M. and {Aldcroft}, T.~L. and {Cruz}, K.~L. and {Robitaille}, T.~P. and {Tollerud}, E.~J. and {Ardelean}, C. and {Babej}, T. and {Bach}, Y.~P. and {Bachetti}, M. and {Bakanov}, A.~V. and {Bamford}, S.~P. and {Barentsen}, G. and {Barmby}, P. and {Baumbach}, A. and {Berry}, K.~L. and {Biscani}, F. and {Boquien}, M. and {Bostroem}, K.~A. and {Bouma}, L.~G. and {Brammer}, G.~B. and {Bray}, E.~M. and {Breytenbach}, H. and {Buddelmeijer}, H. and {Burke}, D.~J. and {Calderone}, G. and {Cano Rodr{\'\i}guez}, J.~L. and {Cara}, M. and {Cardoso}, J.~V.~M. and {Cheedella}, S. and {Copin}, Y. and {Corrales}, L. and {Crichton}, D. and {D'Avella}, D. and {Deil}, C. and {Depagne}, {\'E}. and {Dietrich}, J.~P. and {Donath}, A. and {Droettboom}, M. and {Earl}, N. and {Erben}, T. and {Fabbro}, S. and {Ferreira}, L.~A. and {Finethy}, T. and {Fox}, R.~T. and {Garrison}, L.~H. and {Gibbons}, S.~L.~J. and {Goldstein}, D.~A. and {Gommers}, R. and {Greco}, J.~P. and {Greenfield}, P. and {Groener}, A.~M. and {Grollier}, F. and {Hagen}, A. and {Hirst}, P. and {Homeier}, D. and {Horton}, A.~J. and {Hosseinzadeh}, G. and {Hu}, L. and {Hunkeler}, J.~S. and {Ivezi{\'c}}, {\v{Z}}. and {Jain}, A. and {Jenness}, T. and {Kanarek}, G. and {Kendrew}, S. and {Kern}, N.~S. and {Kerzendorf}, W.~E. and {Khvalko}, A. and {King}, J. and {Kirkby}, D. and {Kulkarni}, A.~M. and {Kumar}, A. and {Lee}, A. and {Lenz}, D. and {Littlefair}, S.~P. and {Ma}, Z. and {Macleod}, D.~M. and {Mastropietro}, M. and {McCully}, C. and {Montagnac}, S. and {Morris}, B.~M. and {Mueller}, M. and {Mumford}, S.~J. and {Muna}, D. and {Murphy}, N.~A. and {Nelson}, S. and {Nguyen}, G.~H. and {Ninan}, J.~P. and {N{\"o}the}, M. and {Ogaz}, S. and {Oh}, S. and {Parejko}, J.~K. and {Parley}, N. and {Pascual}, S. and {Patil}, R. and {Patil}, A.~A. and {Plunkett}, A.~L. and {Prochaska}, J.~X. and {Rastogi}, T. and {Reddy Janga}, V. and {Sabater}, J. and {Sakurikar}, P. and {Seifert}, M. and {Sherbert}, L.~E. and {Sherwood-Taylor}, H. and {Shih}, A.~Y. and {Sick}, J. and {Silbiger}, M.~T. and {Singanamalla}, S. and {Singer}, L.~P. and {Sladen}, P.~H. and {Sooley}, K.~A. and {Sornarajah}, S. and {Streicher}, O. and {Teuben}, P. and {Thomas}, S.~W. and {Tremblay}, G.~R. and {Turner}, J.~E.~H. and {Terr{\'o}n}, V. and {van Kerkwijk}, M.~H. and {de la Vega}, A. and {Watkins}, L.~L. and {Weaver}, B.~A. and {Whitmore}, J.~B. and {Woillez}, J. and {Zabalza}, V. and {Astropy Contributors}},
  title         = "{The Astropy Project: Building an Open-science Project and Status of the v2.0 Core Package}",
  journal       = {\aj},
  year          = 2018,
  month         = sep,
  volume        = {156},
  number        = {3},
  eid           = {123},
  pages         = {123},
  doi           = {10.3847/1538-3881/aabc4f},
  archiveprefix = {arXiv},
  eprint        = {1801.02634},
  primaryclass  = {astro-ph.IM},
  adsurl        = {https://ui.adsabs.harvard.edu/abs/2018AJ....156..123A}
}

@article{astropy:2022,
  author        = {{Astropy Collaboration} and {Price-Whelan}, Adrian M. and {Lim}, Pey Lian and {Earl}, Nicholas and {Starkman}, Nathaniel and {Bradley}, Larry and {Shupe}, David L. and {Patil}, Aarya A. and {Corrales}, Lia and {Brasseur}, C.~E. and {N{"o}the}, Maximilian and {Donath}, Axel and {Tollerud}, Erik and {Morris}, Brett M. and {Ginsburg}, Adam and {Vaher}, Eero and {Weaver}, Benjamin A. and {Tocknell}, James and {Jamieson}, William and {van Kerkwijk}, Marten H. and {Robitaille}, Thomas P. and {Merry}, Bruce and {Bachetti}, Matteo and {G{"u}nther}, H. Moritz and {Aldcroft}, Thomas L. and {Alvarado-Montes}, Jaime A. and {Archibald}, Anne M. and {B{'o}di}, Attila and {Bapat}, Shreyas and {Barentsen}, Geert and {Baz{'a}n}, Juanjo and {Biswas}, Manish and {Boquien}, M{'e}d{'e}ric and {Burke}, D.~J. and {Cara}, Daria and {Cara}, Mihai and {Conroy}, Kyle E. and {Conseil}, Simon and {Craig}, Matthew W. and {Cross}, Robert M. and {Cruz}, Kelle L. and {D'Eugenio}, Francesco and {Dencheva}, Nadia and {Devillepoix}, Hadrien A.~R. and {Dietrich}, J{"o}rg P. and {Eigenbrot}, Arthur Davis and {Erben}, Thomas and {Ferreira}, Leonardo and {Foreman-Mackey}, Daniel and {Fox}, Ryan and {Freij}, Nabil and {Garg}, Suyog and {Geda}, Robel and {Glattly}, Lauren and {Gondhalekar}, Yash and {Gordon}, Karl D. and {Grant}, David and {Greenfield}, Perry and {Groener}, Austen M. and {Guest}, Steve and {Gurovich}, Sebastian and {Handberg}, Rasmus and {Hart}, Akeem and {Hatfield-Dodds}, Zac and {Homeier}, Derek and {Hosseinzadeh}, Griffin and {Jenness}, Tim and {Jones}, Craig K. and {Joseph}, Prajwel and {Kalmbach}, J. Bryce and {Karamehmetoglu}, Emir and {Ka{l}uszy{'n}ski}, Miko{l}aj and {Kelley}, Michael S.~P. and {Kern}, Nicholas and {Kerzendorf}, Wolfgang E. and {Koch}, Eric W. and {Kulumani}, Shankar and {Lee}, Antony and {Ly}, Chun and {Ma}, Zhiyuan and {MacBride}, Conor and {Maljaars}, Jakob M. and {Muna}, Demitri and {Murphy}, N.~A. and {Norman}, Henrik and {O'Steen}, Richard and {Oman}, Kyle A. and {Pacifici}, Camilla and {Pascual}, Sergio and {Pascual-Granado}, J. and {Patil}, Rohit R. and {Perren}, Gabriel I. and {Pickering}, Timothy E. and {Rastogi}, Tanuj and {Roulston}, Benjamin R. and {Ryan}, Daniel F. and {Rykoff}, Eli S. and {Sabater}, Jose and {Sakurikar}, Parikshit and {Salgado}, Jes{'u}s and {Sanghi}, Aniket and {Saunders}, Nicholas and {Savchenko}, Volodymyr and {Schwardt}, Ludwig and {Seifert-Eckert}, Michael and {Shih}, Albert Y. and {Jain}, Anany Shrey and {Shukla}, Gyanendra and {Sick}, Jonathan and {Simpson}, Chris and {Singanamalla}, Sudheesh and {Singer}, Leo P. and {Singhal}, Jaladh and {Sinha}, Manodeep and {Sip{H{o}}cz}, Brigitta M. and {Spitler}, Lee R. and {Stansby}, David and {Streicher}, Ole and {{{S}}umak}, Jani and {Swinbank}, John D. and {Taranu}, Dan S. and {Tewary}, Nikita and {Tremblay}, Grant R. and {Val-Borro}, Miguel de and {Van Kooten}, Samuel J. and {Vasovi{'c}}, Zlatan and {Verma}, Shresth and {de Miranda Cardoso}, Jos{'e} Vin{'i}cius and {Williams}, Peter K.~G. and {Wilson}, Tom J. and {Winkel}, Benjamin and {Wood-Vasey}, W.~M. and {Xue}, Rui and {Yoachim}, Peter and {Zhang}, Chen and {Zonca}, Andrea and {Astropy Project Contributors}},
  title         = "{The Astropy Project: Sustaining and Growing a Community-oriented Open-source Project and the Latest Major Release (v5.0) of the Core Package}",
  journal       = {\apj},
  year          = 2022,
  month         = aug,
  volume        = {935},
  number        = {2},
  eid           = {167},
  pages         = {167},
  doi           = {10.3847/1538-4357/ac7c74},
  archiveprefix = {arXiv},
  eprint        = {2206.14220},
  primaryclass  = {astro-ph.IM},
  adsurl        = {https://ui.adsabs.harvard.edu/abs/2022ApJ...935..167A}
}

@article{Hunter:2007,
  author        = {Hunter, J. D.},
  title         = {Matplotlib: A {2D} graphics environment},
  journal       = {Computing in Science \& Engineering},
  volume        = {9},
  number        = {3},
  pages         = {90--95},
  publisher     = {IEEE COMPUTER SOC},
  doi           = {10.1109/MCSE.2007.55},
  year          = 2007
}

@article{numpy,
  title         = {Array programming with {NumPy}},
  author        = {Charles R. Harris and K. Jarrod Millman and St{\'{e}}fan J. van der Walt and Ralf Gommers and Pauli Virtanen and David Cournapeau and Eric Wieser and Julian Taylor and Sebastian Berg and Nathaniel J. Smith and Robert Kern and Matti Picus and Stephan Hoyer and Marten H. van Kerkwijk and Matthew Brett and Allan Haldane and Jaime Fern{\'{a}}ndez del R{\'{i}}o and Mark Wiebe and Pearu Peterson and Pierre G{\'{e}}rard-Marchant and Kevin Sheppard and Tyler Reddy and Warren Weckesser and Hameer Abbasi and Christoph Gohlke and Travis E. Oliphant},
  year          = {2020},
  month         = sep,
  journal       = {Nature},
  volume        = {585},
  number        = {7825},
  pages         = {357--362},
  doi           = {10.1038/s41586-020-2649-2},
  publisher     = {Springer Science and Business Media {LLC}},
  url           = {https://doi.org/10.1038/s41586-020-2649-2}
}

@software{pandas_21500199,
  author       = {The pandas development team},
  title        = {pandas-dev/pandas: Pandas},
  month        = jul,
  year         = 2026,
  publisher    = {Zenodo},
  version      = {v3.0.5},
  doi          = {10.5281/zenodo.21500199},
  url          = {https://doi.org/10.5281/zenodo.21500199},
  swhid        = {swh:1:dir:a75ac691629a1ec7d0041a7494f7f8eb5cecd1d8
                   ;origin=https://doi.org/10.5281/zenodo.3509134;vis
                   it=swh:1:snp:a7bf1db8481e15029e684739114926e7f64cf
                   cc1;anchor=swh:1:rel:d31edb7498ccdce1d693b68d2b696
                   9e3b3d55cb1;path=pandas-dev-pandas-f2d56f3
                  },
}

@inproceedings{mckinney-proc-scipy-2010,
  author        = {{W}es {M}c{K}inney},
  title         = {{D}ata {S}tructures for {S}tatistical {C}omputing in {P}ython},
  booktitle     = {{P}roceedings of the 9th {P}ython in {S}cience {C}onference},
  pages         = {56--61},
  year          = {2010},
  editor        = {{S}t\'efan van der {W}alt and {J}arrod {M}illman},
  doi           = {10.25080/Majora-92bf1922-00a}
}

@book{python,
  author        = {Van Rossum, Guido and Drake, Fred L.},
  title         = {Python 3 Reference Manual},
  year          = {2009},
  isbn          = {1441412697},
  publisher     = {CreateSpace},
  address       = {Scotts Valley, CA}
}

@software{scipy_22051554,
  author       = {Ralf Gommers and
                  Pauli Virtanen and
                  Matt Haberland and
                  Evgeni Burovski and
                  Tyler Reddy and
                  Warren Weckesser and
                  Andrew Nelson and
                  Travis E. Oliphant and
                  David Cournapeau and
                  Ilhan Polat and
                  alexbrc and
                  Lucas Colley and
                  Pamphile Roy and
                  Pearu Peterson and
                  Jake Bowhay and
                  Josh Wilson and
                  endolith and
                  Nikolay Mayorov and
                  Albert Steppi and
                  Stefan van der Walt and
                  Matthew Brett and
                  Denis Laxalde and
                  Eric Larson and
                  Atsushi Sakai and
                  Jarrod Millman and
                  Lars and
                  peterbell10 and
                  CJ Carey and
                  Paul van Mulbregt and
                  Daniel Schmitz},
  title        = {scipy/scipy: {SciPy} 1.18.1},
  month        = aug,
  year         = 2026,
  publisher    = {Zenodo},
  version      = {v1.18.1},
  doi          = {10.5281/zenodo.22051554},
  url          = {https://doi.org/10.5281/zenodo.22051554},
  swhid        = {swh:1:dir:8fdbb1dcd4b987826bb26d75683f82301049990f
                   ;origin=https://doi.org/10.5281/zenodo.595738;visi
                   t=swh:1:snp:db9c289760efc4c9759248bd3e143d9d750177
                   52;anchor=swh:1:rel:109b0ee932559daf612f204df3e2af
                   422b399f11;path=scipy-scipy-c2df8ac
                  },
}

@article{2020SciPy-NMeth,
  author        = {Virtanen, Pauli and Gommers, Ralf and Oliphant, Travis E. and Haberland, Matt and Reddy, Tyler and Cournapeau, David and Burovski, Evgeni and Peterson, Pearu and Weckesser, Warren and Bright, Jonathan and {van der Walt}, St{\'e}fan J. and Brett, Matthew and Wilson, Joshua and Millman, K. Jarrod and Mayorov, Nikolay and Nelson, Andrew R. J. and Jones, Eric and Kern, Robert and Larson, Eric and Carey, C J and Polat, {\.I}lhan and Feng, Yu and Moore, Eric W. and {VanderPlas}, Jake and Laxalde, Denis and Perktold, Josef and Cimrman, Robert and Henriksen, Ian and Quintero, E. A. and Harris, Charles R. and Archibald, Anne M. and Ribeiro, Ant{\^o}nio H. and Pedregosa, Fabian and {van Mulbregt}, Paul and {SciPy 1.0 Contributors}},
  title         = {{{SciPy} 1.0: Fundamental Algorithms for Scientific Computing in Python}},
  journal       = {Nature Methods},
  year          = {2020},
  volume        = {17},
  pages         = {261--272},
  adsurl        = {https://rdcu.be/b08Wh},
  doi           = {10.1038/s41592-019-0686-2}
}

@software{astroquery_17163526,
  author       = {Adam Ginsburg and
                  Brigitta Sipőcz and
                  C. E. Brasseur and
                  Madhura Parikh and
                  jcsegovia and
                  Austen Groener and
                  Henrik Norman and
                  derdon and
                  Manon Marchand and
                  Michael Kelley and
                  Sam Bianco and
                  Thomas Robitaille and
                  P. L. Lim and
                  Eero Vaher and
                  Christoph Deil and
                  Michael Mommert and
                  Jenny V Medina and
                  Ricky Nilsson and
                  Erik Tollerud and
                  Matthieu Baumann and
                  Matt Craig and
                  Miguel de Val-Borro and
                  Benjamin Alan Weaver and
                  Nick Space Cowboy and
                  Tinuade Adeleke and
                  James Davies and
                  James Dempsey and
                  Magnus Vilhelm Persson and
                  syed-gilani and
                  Christian Mesh},
  title        = {astropy/astroquery: v0.4.11},
  month        = sep,
  year         = 2025,
  publisher    = {Zenodo},
  version      = {v0.4.11},
  doi          = {10.5281/zenodo.17163526},
  url          = {https://doi.org/10.5281/zenodo.17163526},
  swhid        = {swh:1:dir:b196685f0b0feea8a90cacd1a0cfefedea537aae
                   ;origin=https://doi.org/10.5281/zenodo.591669;visi
                   t=swh:1:snp:b321047a628b8d480ca6410c8f1361978474d3
                   76;anchor=swh:1:rel:47481eb286d1f2a46410ae9ebd0bd6
                   202ac3000f;path=astropy-astroquery-73fafcd
                  },
}

@article{2019AJ....157...98G,
  author        = {{Ginsburg}, A. and {Sip{\H o}cz}, B.~M. and {Brasseur}, C.~E. and {Cowperthwaite}, P.~S. and {Craig}, M.~W. and {Deil}, C. and {Guillochon}, J. and {Guzman}, G. and {Liedtke}, S. and {Lian Lim}, P. and {Lockhart}, K.~E. and {Mommert}, M. and {Morris}, B.~M. and {Norman}, H. and {Parikh}, M. and {Persson}, M.~V. and {Robitaille}, T.~P. and {Segovia}, J.-C. and {Singer}, L.~P. and {Tollerud}, E.~J. and {de Val-Borro}, M. and {Valtchanov}, I. and {Woillez}, J. and {The Astroquery collaboration} and {a subset of the astropy collaboration}},
  title         = "{astroquery: An Astronomical Web-querying Package in Python}",
  journal       = {\aj},
  archiveprefix = "arXiv",
  eprint        = {1901.04520},
  primaryclass  = "astro-ph.IM",
  year          = 2019,
  month         = mar,
  volume        = 157,
  eid           = {98},
  pages         = {98},
  doi           = {10.3847/1538-3881/aafc33},
  adsurl        = {https://adsabs.harvard.edu/abs/2019AJ....157...98G}
}

@article{cython:2011,
  author        = {S. Behnel and R. Bradshaw and C. Citro and L. Dalcin and D. S. Seljebotn and K. Smith},
  journal       = {Computing in Science Engineering},
  title         = {Cython: The Best of Both Worlds},
  year          = {2011},
  volume        = {13},
  number        = {2},
  pages         = {31--39},
  doi           = {10.1109/MCSE.2010.118},
  issn          = {1521-9615},
  month         = {March}
}

@software{dustmaps_10517733,
  author       = {Gregory Green and
                  Gordian Edenhofer and
                  Simon Krughoff and
                  Arfon Smith and
                  Daniel Lenz and
                  Konstantin Malanchev and
                  conornally},
  title        = {gregreen/dustmaps: v1.0.13},
  month        = jan,
  year         = 2024,
  publisher    = {Zenodo},
  version      = {v1.0.13},
  doi          = {10.5281/zenodo.10517733},
  url          = {https://doi.org/10.5281/zenodo.10517733},
}

@article{2018JOSS....3..695M,
  author        = {{Green}, {Gregory M.}},
  title         = "{dustmaps: A Python interface for maps of interstellar dust}",
  journal       = {The Journal of Open Source Software},
  year          = "2018",
  month         = "Jun",
  volume        = {3},
  number        = {26},
  pages         = {695},
  doi           = {10.21105/joss.00695},
  adsurl        = {https://ui.adsabs.harvard.edu/abs/2018JOSS....3..695G}
}

@software{h5py_7560547,
  author       = {Andrew Collette and
                  Thomas Kluyver and
                  Thomas A Caswell and
                  James Tocknell and
                  Jerome Kieffer and
                  Aleksandar Jelenak and
                  Anthony Scopatz and
                  Darren Dale and
                  Chen and
                  Thomas VINCENT and
                  Matt Einhorn and
                  payno and
                  juliagarriga and
                  Pierlauro Sciarelli and
                  Valentin Valls and
                  Satrajit Ghosh and
                  Ulrik Kofoed Pedersen and
                  Mark Kittisopikul and
                  jakirkham and
                  Martin Raspaud and
                  Cyril Danilevski and
                  Hameer Abbasi and
                  John Readey and
                  Kai Mühlbauer and
                  Andrey Paramonov and
                  Lawrence Chan and
                  Robin De Schepper and
                  V. Armando Solé and
                  jialin and
                  Daniel Hay Guest},
  title        = {h5py/h5py: 3.8.0},
  month        = jan,
  year         = 2023,
  publisher    = {Zenodo},
  version      = {3.8.0},
  doi          = {10.5281/zenodo.7560547},
  url          = {https://doi.org/10.5281/zenodo.7560547},
}

@book{collette_python_hdf5_2014,
  year          = {2013},
  publisher     = {O'Reilly},
  title         = {Python and {HDF5}},
  author        = {Andrew Collette}
}

@software{healpy_21515745,
  author       = {Andrea Zonca and
                  Leo Singer and
                  crosset and
                  mreineck and
                  Trygve Leithe Svalheim and
                  Daniel Lenz and
                  Reijo Keskitalo and
                  Walt Ogburn and
                  Alex Drlica-Wagner and
                  Xavier Garrido and
                  Matthew Petroff and
                  Paul Price and
                  Pierre Chanial and
                  Nicolas Tessore and
                  joezuntz and
                  Tim Molteno and
                  Samuel Wyatt and
                  mlejeune and
                  Duncan Watts and
                  Andrew Pontzen and
                  Eirik Gjerløw and
                  Thomas Robitaille and
                  dreamthreebs and
                  j-erler and
                  jvavrek and
                  Yu Feng and
                  Duncan Macleod and
                  Craig J Copi},
  title        = {healpy/healpy: 1.20.0},
  month        = jul,
  year         = 2026,
  publisher    = {Zenodo},
  version      = {1.20.0},
  doi          = {10.5281/zenodo.21515745},
  url          = {https://doi.org/10.5281/zenodo.21515745},
}

@article{Zonca2019,
  doi           = {10.21105/joss.01298},
  url           = {https://doi.org/10.21105/joss.01298},
  year          = {2019},
  month         = mar,
  publisher     = {The Open Journal},
  volume        = {4},
  number        = {35},
  pages         = {1298},
  author        = {Andrea Zonca and Leo Singer and Daniel Lenz and Martin Reinecke and Cyrille Rosset and Eric Hivon and Krzysztof Gorski},
  title         = {healpy: equal area pixelization and spherical harmonics transforms for data on the sphere in {Python}},
  journal       = {Journal of Open Source Software}
}

@article{2005ApJ...622..759G,
  author        = {{G{\'o}rski}, K.~M. and {Hivon}, E. and {Banday}, A.~J. and {Wandelt}, B.~D. and {Hansen}, F.~K. and {Reinecke}, M. and {Bartelmann}, M.},
  title         = "{HEALPix: A Framework for High-Resolution Discretization and Fast Analysis of Data Distributed on the Sphere}",
  journal       = {\apj},
  eprint        = {arXiv:astro-ph/0409513},
  year          = 2005,
  month         = apr,
  volume        = 622,
  pages         = {759--771},
  doi           = {10.1086/427976},
  adsurl        = {http://adsabs.harvard.edu/abs/2005ApJ...622..759G}
}

@software{scikit-learn_20510517,
  author       = {The scikit-learn developers},
  title        = {scikit-learn},
  month        = jun,
  year         = 2026,
  publisher    = {Zenodo},
  version      = {1.9.0},
  doi          = {10.5281/zenodo.20510517},
  url          = {https://doi.org/10.5281/zenodo.20510517},
  swhid        = {swh:1:dir:27624f9805262ace0b4d2d4af8007bbdd1fdbe79
                   ;origin=https://doi.org/10.5281/zenodo.591564;visi
                   t=swh:1:snp:edef75ff45ee0c19787dbe7a318192207c291e
                   93;anchor=swh:1:rel:300432497ceb3b9b8ddce6d9b9a300
                   d9fb462f9a;path=scikit-learn-scikit-learn-e5c209c
                  },
}

@article{scikit-learn,
  title         = {Scikit-learn: Machine Learning in {P}ython},
  author        = {Pedregosa, F. and Varoquaux, G. and Gramfort, A. and Michel, V. and Thirion, B. and Grisel, O. and Blondel, M. and Prettenhofer, P. and Weiss, R. and Dubourg, V. and Vanderplas, J. and Passos, A. and Cournapeau, D. and Brucher, M. and Perrot, M. and Duchesnay, E.},
  journal       = {Journal of Machine Learning Research},
  volume        = {12},
  pages         = {2825--2830},
  year          = {2011}
}

@inproceedings{sklearn_api,
  author        = {Lars Buitinck and Gilles Louppe and Mathieu Blondel and Fabian Pedregosa and Andreas Mueller and Olivier Grisel and Vlad Niculae and Peter Prettenhofer and Alexandre Gramfort and Jaques Grobler and Robert Layton and Jake VanderPlas and Arnaud Joly and Brian Holt and Ga{\"{e}}l Varoquaux},
  title         = {{API} design for machine learning software: experiences from the scikit-learn project},
  booktitle     = {ECML PKDD Workshop: Languages for Data Mining and Machine Learning},
  year          = {2013},
  pages         = {108--122}
}

@software{Zuko_10571785,
  author       = {François Rozet and
                  Felix Divo and
                  Simon Schnake},
  title        = {probabilists/zuko: Zuko 1.1.0},
  month        = jan,
  year         = 2024,
  publisher    = {Zenodo},
  version      = {1.1.0},
  doi          = {10.5281/zenodo.10571785},
  url          = {https://doi.org/10.5281/zenodo.10571785},
}

@software{rozet2022zuko,
  title         = {{Zuko}: Normalizing flows in {PyTorch}},
  author        = {Rozet, Fran\c{c}ois and others},
  year          = {2022},
  doi           = {10.5281/zenodo.7625672},
  license       = {MIT},
  url           = {https://pypi.org/project/zuko}
}

@article{software-citation-station-paper,
  author        = {{Wagg}, Tom and {Broekgaarden}, Floor S.},
  title         = "{Streamlining and standardizing software citations with The Software Citation Station}",
  journal       = {arXiv e-prints},
  year          = 2024,
  month         = jun,
  eid           = {arXiv:2406.04405},
  pages         = {arXiv:2406.04405},
  archiveprefix = {arXiv},
  eprint        = {2406.04405},
  primaryclass  = {astro-ph.IM},
  adsurl        = {https://ui.adsabs.harvard.edu/abs/2024arXiv240604405W}
}

@software{software-citation-station-zenodo,
  author       = {Tom Wagg and
                  Floor Broekgaarden and
                  Phil Van-Lane and
                  Kai Wu and
                  Kayhan Gültekin},
  title        = {{TomWagg}/software-citation-station: v1.4},
  month        = nov,
  year         = 2025,
  publisher    = {Zenodo},
  version      = {v1.4},
  doi          = {10.5281/zenodo.17654855},
  url          = {https://doi.org/10.5281/zenodo.17654855},
  swhid        = {swh:1:dir:9a009430037c791424a572f542e9a5d5c1fb44ff
                   ;origin=https://doi.org/10.5281/zenodo.13225526;vi
                   sit=swh:1:snp:ef11f058d718d691f0661c9445c2251328cb
                   ac95;anchor=swh:1:rel:84cde4e532032537b7f014c4467c
                   102430a53fa2;path=TomWagg-software-citation-
                   station-61a588a
                  },
}

@misc{paszke2019pytorchimperativestylehighperformance,
      title={{PyTorch}: An Imperative Style, High-Performance Deep Learning Library}, 
      author={Adam Paszke and Sam Gross and Francisco Massa and Adam Lerer and James Bradbury and Gregory Chanan and Trevor Killeen and Zeming Lin and Natalia Gimelshein and Luca Antiga and Alban Desmaison and Andreas Köpf and Edward Yang and Zach DeVito and Martin Raison and Alykhan Tejani and Sasank Chilamkurthy and Benoit Steiner and Lu Fang and Junjie Bai and Soumith Chintala},
      year={2019},
      eprint={1912.01703},
      archivePrefix={arXiv},
      primaryClass={cs.LG},
      url={https://arxiv.org/abs/1912.01703}, 
}

@software{ChronoFlow_15482095,
  author       = {Phil Van-Lane},
  title        = {philvanlane/chronoflow: v1.0.0 - Basic code and
                   tutorials
                  },
  month        = may,
  year         = 2025,
  publisher    = {Zenodo},
  version      = {v1.0.0},
  doi          = {10.5281/zenodo.15482095},
  url          = {https://doi.org/10.5281/zenodo.15482095},
  swhid        = {swh:1:dir:40dd30a6388ab9f31fc8aca80217d443cf8a2b6b
                   ;origin=https://doi.org/10.5281/zenodo.15482094;vi
                   sit=swh:1:snp:1673b7105a349f2415847b73dc1df1a4bb90
                   3b37;anchor=swh:1:rel:b4fac533b7e1ab4c927a407b36d2
                   2b07f7df0c93;path=philvanlane-chronoflow-50bd585
                  },
}

% Frontiers: "Tables should be inserted at the end of the manuscript in an editable format",
% with "an empty line" before and after each table and the caption "immediately before the table".
\clearpage
\section*{Tables}

\begin{table*}[h!]
\centering
\caption{Summary of the sources and age calibration methods of the M dwarfs in our final catalog. WD, white dwarf.
\label{tab:data_sources}}
\small
\makebox[\linewidth][l]{\hspace*{-0.010\linewidth}%
\resizebox{0.96\linewidth}{!}{%
\begin{tabular}{lllr}
\hline
\hline
Data source & Population & Age calibration & $N_\star$ \\
\hline
MOCAdb \citep{MOCAdb...2026arXiv260215695G} &
Open clusters and associations &
Group ages &
2263 \\
ChronoFlow \citepalias{VanLane2025ChronoFlow} &
Open clusters and associations &
Group ages &
2108 \\
\citet{Feinstein...2024AJ....168...60F} &
Young moving groups, clusters, and associations &
Group ages &
468 \\
\citet{Mamonova...2025AA...700A..53M} &
Young moving groups and clusters &
Group ages &
190 \\
\citet{2023ApJ...954L..50E} &
Age-benchmarked M dwarfs &
Companion, kinematic, or system ages &
37 \\
\citet{Pass_2022} &
Wide FGK--M and WD--M binaries &
Ages from FGK or white-dwarf companions &
9 \\
\citet{2007AcA....57..149K} &
Thick disk M dwarfs &
Approximate thick disk age (10 Gyr) &
4 \\
\citet{Chiti2024} &
Wide WD--M binaries &
White-dwarf total ages &
4 \\
\hline
Total & & & 5083
\end{tabular}
}
}
\parbox{0.90\textwidth}{\vspace{2pt}\footnotesize
}
\end{table*}

\begin{table}[h!]
\centering
\caption{Comparison of different model variants. The comparison is restricted to stars with
$M_\star\ge0.18\,M_\odot$, where the $\tau_{\rm ce}$ interpolation is valid (excluding 138 stars, 2.7\% of the
catalog). Log-likelihoods are averaged over the 10\% held-out test set across the five folds. Residuals are defined as predicted ($p_{50}$) minus literature $\log_{10}$
age. A caveat is that the $p_{50}$ estimate may not fully capture multimodal posteriors 
as it can fall between modes.
Coverage is the fraction of stars
where the literature age falls within the 16th--84th percentile interval of their posterior.
$\tau$ refers to stellar age, while $\tau_{\rm ce}$ refers to convective turnover timescale.
The mass-based model has the highest percentage of ages recovered within 0.3 dex, while the Rossby model has the median residual closest to zero. }
\label{tab:model_variants}
\small
\begin{tabular}{lllcccc}
\hline
\hline
Variant & Observable & Conditioning & $\log{(L_\mathrm{test}})$ & Median & Within & 68\% \\
 & & & & residual (dex) & 0.3 dex & coverage \\
\hline
Mass & $\log P_{\rm rot}$ & $\tau$, $M_\star$, $\sigma_M$ & $-0.303\pm0.012$ & $-0.182$ & 38.6\% & 75.8\% \\
$\tau_{\rm ce}$ & $\log P_{\rm rot}$ & $\tau$, $\log\tau_{\rm ce}$, $\sigma_{\tau_{\rm ce}}$ & $-0.322\pm0.008$ & $-0.182$ & 37.6\% & 75.2\% \\
Rossby & $\log {\rm Ro}$ & $\tau$, $\log\tau_{\rm ce}$, $\sigma_{\tau_{\rm ce}}$ & $-0.315\pm0.009$ & $-0.168$ & 37.7\% & 77.4\% \\
\hline
\end{tabular}
\end{table}

\begin{table}[tbp]
    \centering
    \caption{
        Comparison of age recovery and log-likelihoods between \ef and \cf for the 1814 stars shared by both catalogs. The $1\sigma$ coverage is the percent of literature ages within the 16th-84th percentile interval of the age posterior, and the width is the median $p_{84}-p_{16}$ in log age. Log-likelihoods are averaged across all stars. \ef shows slightly less biased age residuals and narrower posteriors on average. Both models have similar age log-likelihoods, while \cf models the observed rotation periods better.
    }
    \label{tab:ef_cf_metrics}
    \begin{tabular}{lcc}
        \hline
        \hline
        Metric & \ef{} & \cf{} \\
        \hline
        Median residual (dex) & $-0.10$ & $-0.12$ \\
        Median absolute residual (dex) & 0.36 & 0.41 \\
        Within 0.3 dex & 44.9\% & 43.9\% \\
        $1\sigma$ coverage & 68.7\% & 74.5\% \\
        Median $1\sigma$ width (dex) & 1.51 & 1.95 \\
        Skewness & $-0.31$ & $+0.31$ \\
        Mean age log-likelihood & $-0.76$ & $-0.79$ \\
        Mean period log-likelihood & $-0.12$ & $-0.01$ \\
        \hline
    \end{tabular}
\end{table}

\begin{table}[h!]
\centering
\caption{A closer look at the 16 wide M+M systems displayed in Figure~\ref{fig:wide_binary_coeval} in the same order that they appear, from top to bottom.
The distance $d$ is from \textit{Gaia} DR3 parallaxes ($d = 1/\varpi$), and $\rho$ is the angular separation from \citet{Pass_2022}.
The mass ratio is $q = M_{\rm small}/M_{\rm big}$.
Inferred ages are the median of each posterior with uncertainties from the $1\sigma$ intervals.
Pairs with similar masses and rotation periods often have similar inferred ages.
\label{tab:wide_binaries}}
\scriptsize
\begin{tabular}{rlcccccccc}
\hline
\# & Name & $G$ & $K_s$ & $M_\star$ & $d$ & $\rho$ & $P_{\rm rot}$ & $q$ & Inferred age \\
 & & (mag) & (mag) & ($M_\odot$) & (pc) & (arcsec) & (days) & & (Myr) \\
\hline
16 & LHS 3808 & 12.46 & 8.71 & 0.308 & 23.5 & 12 & 94 & 0.45 & $7{,}130^{+3{,}414}_{-2{,}548}$ \\
 & LHS 3809 & 14.76 & 10.37 & 0.140 & 23.5 &  & 1.57 &  & $6^{+1{,}257}_{-5}$ \\
\hline
15 & LP 167-64 & 11.96 & 8.34 & 0.375 & 24.2 & 47 & 57.66 & 0.39 & $6{,}222^{+3{,}410}_{-2{,}502}$ \\
 & LP 167-63 & 14.58 & 10.32 & 0.148 & 24.3 &  & 0.99 &  & $14^{+504}_{-11}$ \\
\hline
14 & GJ 49 & 8.67 & 5.37 & 0.541 & 9.9 & 294 & 19 & 0.37 & $962^{+357}_{-278}$ \\
 & GJ 51 & 11.93 & 7.72 & 0.201 & 9.9 &  & 1.02 &  & $17^{+506}_{-14}$ \\
\hline
13 & GJ 669 A & 10.15 & 6.42 & 0.401 & 10.8 & 17 & 20.51 & 0.66 & $1{,}005^{+1{,}278}_{-395}$ \\
 & GJ 669 B & 11.46 & 7.35 & 0.263 & 10.8 &  & 1.46 &  & $9^{+464}_{-7}$ \\
\hline
12 & J21005492-4131438 & 12.40 & 8.60 & 0.258 & 18.7 & 1036 & 8.95 & 0.79 & $1{,}030^{+1{,}952}_{-1{,}023}$ \\
 & J21010380-4114331 & 13 & 9.09 & 0.203 & 18.8 &  & 1.06 &  & $15^{+509}_{-13}$ \\
\hline
11 & LP 613-49 & 11.97 & 8.10 & 0.328 & 18.8 & 25 & 11.76 & 0.37 & $810^{+1{,}252}_{-611}$ \\
 & LP 613-50 & 14.81 & 10.23 & 0.122 & 18.9 &  & 1.66 &  & $8^{+1{,}649}_{-7}$ \\
\hline
10 & TIC 43734215 & 12.40 & 8.69 & 0.448 & 35.0 & 606 & 1.20 & 0.55 & $24^{+109}_{-20}$ \\
 & TIC 43789224 & 14.09 & 10.03 & 0.247 & 34.7 &  & 0.29 &  & $55^{+168}_{-42}$ \\
\hline
9 & LP 68-239 & 12.99 & 9.28 & 0.391 & 38.9 & 233 & 2.21 & 0.96 & $16^{+302}_{-14}$ \\
 & J15421300+6537051 & 13.23 & 9.37 & 0.377 & 38.9 &  & 0.62 &  & $29^{+66}_{-25}$ \\
\hline
8 & TIC 206617113 & 14.14 & 10.27 & 0.219 & 34.7 & 531 & 0.49 & 0.92 & $68^{+221}_{-60}$ \\
 & TIC 206617096 & 14.34 & 10.45 & 0.201 & 34.8 &  & 1.04 &  & $16^{+516}_{-14}$ \\
\hline
7 & TIC 84731806 & 13.30 & 9.59 & 0.290 & 33.0 & 173 & 1.99 & 0.98 & $13^{+555}_{-11}$ \\
 & TIC 84731362 & 13.41 & 9.62 & 0.285 & 33.1 &  & 3.03 &  & $283^{+837}_{-278}$ \\
\hline
6 & TIC 197569385 & 15.08 & 11.15 & 0.175 & 42.1 & 359 & 0.44 & 0.88 & $75^{+358}_{-65}$ \\
 & TIC 197570145 & 15.45 & 11.42 & 0.155 & 42.3 &  & 0.58 &  & $54^{+393}_{-49}$ \\
\hline
5 & TIC 450297524 & 12.09 & 8.78 & 0.473 & 39.1 & 133 & 22 & 0.95 & $981^{+529}_{-310}$ \\
 & TIC 416857959 & 12.35 & 8.93 & 0.449 & 39.0 &  & 17 &  & $721^{+947}_{-273}$ \\
\hline
4 & G 116-72 & 12.58 & 8.86 & 0.334 & 27.2 & 23 & 0.76 & 0.91 & $38^{+91}_{-32}$ \\
 & G 116-73 & 12.85 & 9.07 & 0.304 & 27.2 &  & 0.97 &  & $36^{+196}_{-31}$ \\
\hline
3 & TIC 22819180 & 13.90 & 9.82 & 0.181 & 23.6 & 146 & 0.62 & 0.80 & $58^{+363}_{-53}$ \\
 & TIC 22819191 & 14.63 & 10.30 & 0.145 & 23.6 &  & 0.79 &  & $34^{+459}_{-31}$ \\
\hline
2 & G 115-68 & 13.05 & 9.06 & 0.213 & 19.3 & 7 & 0.75 & 0.96 & $53^{+359}_{-49}$ \\
 & G 115-69 & 13.17 & 9.15 & 0.203 & 19.3 &  & 0.85 &  & $35^{+448}_{-31}$ \\
\hline
1 & TIC 37664980 & 13.86 & 9.98 & 0.258 & 35.3 & 256 & 1.73 & 0.87 & $8^{+612}_{-7}$ \\
 & TIC 37664990 & 14.32 & 10.28 & 0.223 & 35.4 &  & 1.56 &  & $7^{+661}_{-5}$ \\
\hline

\end{tabular}
\end{table}

\end{document}